\pdfoutput=1
\documentclass[aps,pra,twocolumn,superscriptaddress,amsmath,amssymb,floatfix]{revtex4-2}

\usepackage{graphicx}
\usepackage{dcolumn}
\usepackage{bm}
\usepackage{amsthm}
\usepackage{physics}
\usepackage{booktabs}
\usepackage{xcolor}
\usepackage{hyperref}
\usepackage[utf8]{inputenc}
\usepackage[T1]{fontenc}
\hypersetup{
    colorlinks=true,
    linkcolor=blue,
    filecolor=magenta,
    urlcolor=blue,
    citecolor=blue
}

\newtheorem{theorem}{Theorem}
\newtheorem{proposition}{Proposition}
\newtheorem{lemma}{Lemma}

\begin{document}

\title{Multiphoton classical shadow tomography in noisy linear-optical networks: Adjoint-tower inversion and coherent crosstalk}

\author{Attila Baumann}
\affiliation{Institute for Physics and Astronomy, E\"otv\"os Lor\'and University, P\'azm\'any P\'eter s\'et\'any 1/A, Budapest 1117, Hungary}

\author{Zsolt Kis}
\affiliation{Institute for Solid State Physics and Optics, HUN-REN Wigner Research Centre for Physics, Konkoly-Thege Mikl\'os \'ut 29-33, Budapest 1121, Hungary}

\author{J\'anos Koltai}
\affiliation{Institute for Physics and Astronomy, E\"otv\"os Lor\'and University, P\'azm\'any P\'eter s\'et\'any 1/A, Budapest 1117, Hungary}

\author{G\'abor Vattay}
\email[Contact author: ]{gabor.vattay@ttk.elte.hu}
\affiliation{Institute for Physics and Astronomy, E\"otv\"os Lor\'and University, P\'azm\'any P\'eter s\'et\'any 1/A, Budapest 1117, Hungary}

\date{\today}

\begin{abstract}
We formulate a Clebsch--Gordan-free theory of $n$-photon classical shadow tomography in $M$-mode linear-optical interferometers under ideal Haar-random operation and per-shot Gaussian Unitary Ensemble ($\mathrm{GUE}(M)$) crosstalk $\tilde{U} = U\exp(i\sigma H)$. Expanding the shadow channel and its inverse in the $(n+1)$-dimensional adjoint-tower basis $Q_r = \Phi_r^\dagger \circ \Phi_r$ of $r$-photon partial traces yields closed-form Fock matrix elements via overlap contractions $C_r$, rational photon-number-resolving (PNR) inverse coefficients from Dougall's ${}_5F_4$ identity with odd-mode structural zeros at $M \in \{3,5,\dots,2(n-r)-1\}$, and a one-pass Horner inversion faster by $\Theta(\min(n,M))$ than Casimir--Lagrange interpolation for dense operators. For direct collision-free click-threshold detection, the channel is invertible if and only if $M \ge n+1$, with kernel $V_1$ of dimension $n^2-1$ at $M=n \ge 2$, a depolarizing collapse at $(n,M)=(3,4)$, and sample efficiency relative to PNR restricted to $M = \Omega(n^2)$ alongside a loss-canceling ratio estimator; we also derive direct inversion and variance bounds for pseudo-PNR optical fan-out. Under $\mathrm{GUE}(M)$ crosstalk, unitary invariance makes the noise channel $\mathcal{E}_\sigma$ $\mathcal{U}(M)$-equivariant to all orders in $\sigma$, with $n$-independent eigenvalues $\varepsilon_k(M;\sigma)$ given by a finite Hermite--Gaussian sum that converges to $\mathbf{S}_n^{\mathrm{PNR}}$ as $\sigma \to \infty$ and remains positive for all $\sigma$ at $M=2$. Through $\mathcal{O}(\sigma^6)$, $\mathcal{E}_\sigma$ matches a Markovian semigroup $\exp[-\tau(\sigma)\mathcal{D}_n]$ at the renormalized time $\tau(\sigma)$, while at $\mathcal{O}(\sigma^2)$ the mode-hopping Lindblad generator $\mathcal{D}_n$ acts bidiagonally on $Q_r$ and permits one-pass Horner calibration (whereas a frozen generator $H$ leaves an $\mathcal{O}(\sigma^2)$ error floor). We derive a parameter-free finite-$N$ mean-squared-error law for raw and calibrated estimators, link shot noise and crosstalk floors to the same mode-overlap invariants via $U(1)^M$ superselection and Glauber coherence exclusion, and show that bunched coherences with photon overlap $I_{11} \ge n$ dominate coincidence populations in both error metrics, with the protected fraction decaying as $\mathcal{C}_n M^{-(\lceil 2\sqrt{n}\rceil - 1)}$ at large $M$.
\end{abstract}

\maketitle

\section{Introduction}
\label{sec:introduction}

Programmable multiport Mach--Zehnder interferometer meshes~\cite{Reck1994,Clements2016} on integrated silicon nitride, silica, and thin-film lithium niobate chips underpin Boson Sampling~\cite{Aaronson2013,Brod2019}, dual-rail linear-optical quantum computing~\cite{Knill2001,Kok2007,Flamini2018}, and multiphoton interferometry~\cite{Boto2000,Tichy2014}. Full maximum-likelihood tomography of an $n$-photon state in $M$ spatial modes quickly becomes demanding because the symmetric Fock space $\mathcal{H}_{\text{sym}}^{(n)}$ has dimension $D_n(M) = \binom{M+n-1}{n}$, leaving $D_n(M)^2 - 1$ real parameters~\cite{Banchi2018,Preskill2018}. Classical shadow tomography~\cite{Huang2020,Struchalin2021,Elben2023} estimates many observables from randomized measurements without reconstructing the entire density matrix.

Unlike multiqubit Clifford circuits, which form a unitary $2$-design with a single depolarizing rate, passive linear-optical networks implement non-interacting transformations $a_i^\dagger \to \sum_{p=1}^M U_{pi} a_p^\dagger$~\cite{Oszmaniec2017,Hearth2024,Gandhari2024,Conrad2026}. On $\mathcal{H}_{\text{sym}}^{(n)}$, an interferometer unitary $U \in \mathcal{U}(M)$ induces the symmetric tensor representation $V(U) = \mathrm{Sym}^n(U)$~\cite{Harrow2013}, whose matrix elements are normalized submatrix permanents~\cite{Aaronson2013}. Sampling $U$ from the Haar measure on $\mathcal{U}(M)$, which can be programmed via Beta-distributed beam splitters~\cite{Russell2017}, does not yield a $2$-design on $\mathcal{H}_{\text{sym}}^{(n)}$ for $n \ge 2$ and $M \ge 2$; instead, correlations arise from single-particle interference and Hong--Ou--Mandel bunching~\cite{Hong1987}.

Inverting the resulting Haar-averaged shadow superoperator $\mathbf{S}_n^{(0), K}$ for arbitrary $(n,M)$ and outcome set $K$ is algebraically nontrivial. Two-copy Haar averages in $(\mathbb{C}^M)^{\otimes n}$ involve unitary Weingarten calculus~\cite{Weingarten1978,Collins2003,Collins2006,Mele2024} and the walled Brauer algebra $B_{n,n}(M)$~\cite{Grinko2023,Studzinski2025}, whose dimension grows factorially with $n$. On $\mathcal{H}_{\text{sym}}^{(n)}$, Arienzo \textit{et al.}~\cite{Arienzo2025} and Wilkens \textit{et al.}~\cite{Wilkens2024} showed that the adjoint representation decomposes multiplicity-free into $n+1$ irreps, $\mathcal{L}(\mathcal{H}_{\text{sym}}^{(n)}) \cong \bigoplus_{k=0}^n V_k$ with Weyl dimensions $d_k(M)$, and constructed passive bosonic randomized benchmarking filters (simplified via Kostant's relation in Ref.~\cite{AmaroAlcala2026}). Thomas, Chabaud, and Emeriau~\cite{Thomas2026} developed Haar-$\mathcal{U}(M)$ photonic classical shadows, proved sample-efficiency bounds for low-degree ladder and permanent observables, demonstrated the scheme on 12- and 24-mode processors~\cite{Maring2024,Taballione2023}, and proposed pseudo-PNR Fourier fan-out for click-threshold detectors. Their irrep projectors, however, use numerical $\mathrm{SU}(M)$ Gelfand--Tsetlin Clebsch--Gordan coefficients~\cite{Alex2011} or recursive degree-$k$ monomials rather than an explicit Fock-space formula. Related studies of symmetry-constrained shadows~\cite{Sauvage2024,West2026}, randomized benchmarking and gate-set shadow estimation~\cite{Helsen2022,Helsen2023}, bosonic anticoncentration~\cite{Kolarovszki2026}, and second-quantized ladders~\cite{Mhiri2026,Monbroussou2026} left open three problems: eliminating Clebsch--Gordan overhead in a closed second-quantized basis, evaluating Fock matrix elements directly, and establishing when collision-free click-threshold detection succeeds without optical fan-out.

Experimental photonic meshes also suffer from hardware imperfections that differ from qubit depolarizing noise and pure photon loss~\cite{HardwareHorizon2026,Teofilovic2024,Kondratyev2026,Koh2022,Chen2021,Liao2022,Turkeshi2024,Brieger2025}. Fixed directional-coupler splitting tolerances, thermo-optic phase crosstalk, and calibration drift produce setting-dependent coherent errors $\tilde{U} = U \exp(i\sigma H)$~\cite{Leverrier2015,Singh2026}, where $\sigma$ sets the perturbation scale and $H$ is a Hermitian generator modeled as independent of $U$ and frozen within each shot. In earlier two-photon work ($n=2$)~\cite{Baumann2026TwoPhoton}, we found that per-shot coherent crosstalk arrests the $1/N$ shot-noise convergence of uncalibrated shadows at an $\mathcal{O}(\sigma^4)$ bias floor, that Gaussian Unitary Ensemble ($\mathrm{GUE}(M)$) averaging generates a mode-hopping Lindblad dissipator within $U(1)^M$ superselection sectors, and that two-photon bunched coherences exhibit lower error than unbunched coincidence populations.

Here we extend this analysis to arbitrary photon number $n$, mode count $M \ge 2$, outcome set $K$, and per-shot $\mathrm{GUE}(M)$ crosstalk. First, expanding $\mathbf{S}_n^{(0), K}$ and its inverse in the $(n+1)$-dimensional adjoint-tower basis $Q_r = \Phi_r^\dagger \circ \Phi_r$ of symmetric $r$-photon partial traces (building on Ref.~\cite{Mhiri2026}, whose triangular eigenvalue matrix $A_{r,k}(n,M)$, inverse $(A^{-1})_{k,r}$, and irrep purities we re-derive via highest-weight commutation relations and an Euler Beta integral), we obtain Fock matrix elements in terms of binomial overlap contractions $C_r$. For photon-number-resolving (PNR) detectors, Dougall's terminating ${}_5F_4$ sum yields factored rational inverse weights $\tilde{\beta}_r^{\mathrm{PNR}}(n,M)$ that vanish along the odd-mode locus $M \in \{3,5,\dots,2(n-r)-1\}$. For direct collision-free threshold detection, we prove tomographic completeness for $M \ge n+1$, identify the kernel $\ker(\mathbf{S}_n^{\mathrm{thr}}) = V_1$ of dimension $n^2-1$ at $M = n \ge 2$ and an accidental depolarizing collapse at $(n,M) = (3,4)$, recover the bosonic birthday efficiency boundary $M = \Omega(n^2)$~\cite{Arkhipov2012} alongside a loss-canceling ratio estimator, and compare direct click detection with pseudo-PNR fan-out~\cite{Thomas2026}.

Second, we solve the $\mathrm{GUE}(M)$ crosstalk channel $\mathcal{E}_\sigma(\rho) = \mathbb{E}_H[e^{i\sigma\mathcal{H}}\rho e^{-i\sigma\mathcal{H}}]$ both perturbatively and to all orders in $\sigma$. Unitary invariance of $\mathrm{GUE}(M)$ keeps $\mathcal{E}_\sigma$ $\mathcal{U}(M)$-equivariant to every order, with $n$-independent eigenvalues $\varepsilon_k(M;\sigma) = \mathbb{E}_H[((e^{i\sigma H})_{11})^k ((e^{-i\sigma H})_{MM})^k]$ that admit a finite Hermite--Gaussian sum via Mehta's eigenvalue density~\cite{Mehta2004}, converge to $\mu_k^{\mathrm{PNR}}(M)$ as $\sigma \to \infty$, and remain positive for all $\sigma$ at $M=2$. Through $\mathcal{O}(\sigma^6)$, a single GUE kick matches a Markovian semigroup $\exp[-\tau(\sigma)\mathcal{D}_n]$ at the renormalized time $\tau(\sigma) = \sigma^2 + \frac{M}{12}\sigma^4 + \frac{M^2}{72}\sigma^6 + \cdots$, departing at $\mathcal{O}(\sigma^8)$ and as $\sigma \to \infty$. At leading order, the Gorini--Kossakowski--Sudarshan--Lindblad (GKSL) dissipator $\mathcal{D}_n$~\cite{GKS1976,Lindblad1976} acts bidiagonally on $Q_r$, giving a two-term formula for $\mathbf{S}_n^{(2), K} = -\mathbf{S}_n^{(0), K}\mathcal{D}_n$ and single-pass Horner calibration filters. We also obtain a parameter-free finite-$N$ MSE law, the $\delta\sigma < \sigma/2$ mis-calibration bound, model-free calibration via $\ket{1^n,0^{M-n}}$, and the $\mathcal{O}(\sigma^2)$ floor induced by a frozen generator $H$.

Third, using $U(1)^M$ superselection and Glauber coherence orders $G^{(0)}, \dots, G^{(n)}$, we show that any transition $\ket{\alpha}\bra{\beta}$ with imbalance rank $r_\Delta$ has $n - r_\Delta$ shared spectator photons acting as an internal phase reference and vanishes below $G^{(r_\Delta)}$. By relating the $\mathcal{O}(\sigma^4)$ plateau $\Pi(\vec{\alpha},\vec{\beta};\sigma,M)$ and the top three overlap contractions $C_n$, $C_{n-1}$, $C_{n-2}$ to the invariants $(I_{11}, J)$, we prove that bunched coherences with $I_{11} \ge n$ dominate unbunched coincidence populations in both shot noise and crosstalk (by a $4\sigma^4$ margin at equal overlap and $\mathcal{O}(M)$ for $n \ge 3$), establish the large-$M$ power-law dilution $F_n(M) \simeq \mathcal{C}_n M^{-(\lceil 2\sqrt{n}\rceil - 1)}$ of the protected matrix-unit fraction, derive an affine plateau law in $\|\mathcal{D}_3\rho\|_F^2$ for pure three-photon states, and catalog all 12 three-photon families. Table~\ref{tab:prior_art} summarizes how these results compare with prior work.

\begin{table*}[tbp]
\centering
\caption{Comparison of prior literature with the present work. Abbreviations: CG, Clebsch--Gordan; GT, Gelfand--Tsetlin; RB, randomized benchmarking; PNR, photon-number resolving.}
\label{tab:prior_art}
\footnotesize
\setlength{\tabcolsep}{3.0pt}
\renewcommand{\arraystretch}{1.18}
\resizebox{\textwidth}{!}{%
\begin{tabular}{@{}l l l l l@{}}
\hline\hline
Work & Formalism & Inverse channel & Threshold / Fan-out & Coherent crosstalk \\
\hline
\cite{Arienzo2025,Wilkens2024,AmaroAlcala2026} & $\mathrm{Ad}$ irreps $V_k$, $d_k$, RB filters & Spectral; scalar RB & $\ket{1^n} \perp V_1$ noted & RB decay only \\
\cite{Thomas2026} & $\mathrm{SU}(M)$ GT CG; recursive proj. & Spectral; obs.\ side & Pseudo-PNR fan-out & None \\
\cite{Mhiri2026,Kolarovszki2026,Monbroussou2026} & 2nd-quant.\ $L,R$; $A^{\pm 1}$ & No shadow inverse & Beta moments $w_k^{\mathrm{thr}}$ only & None \\
\cite{West2026,Sauvage2024} & Symmetry-adapted / Cartan basis & Abstract; num.\ inversion & Not click-threshold & None \\
\cite{Chen2021,Koh2022,Brieger2025} & Robust noisy shadows (qubits) & Calibrated inverse & Non-photonic & Abstract / gate-dep. \\
\cite{Baumann2026TwoPhoton,HardwareHorizon2026} & $n=2$ Fock superselection blocks & $n=2$ explicit & --- & $n=2$, leading $\mathcal{O}(\sigma^2)$ \\
\hline
\textbf{This work} & \textbf{$Q_r$ tower, Dougall ${}_5F_4$, $C_r$} & \textbf{Any $(n,M,K)$; Horner} & \textbf{Direct complete $M{\ge}n{+}1$; vs.\ fan-out} & \textbf{All-orders $\varepsilon_k$; MSE law; dominance} \\
\hline\hline
\end{tabular}%
}
\end{table*}

Section~\ref{sec:shadow_protocol} develops the adjoint-tower formalism, Dougall's ${}_5F_4$ PNR inverse, collision-free threshold tomography, and the fan-out comparison. Section~\ref{sec:superselection} derives $U(1)^M$ superselection, canonical block compression, and internal phase references. Section~\ref{sec:exact_inversion} establishes the Glauber coherence hierarchy, swap-symmetry properties, and odd-mode zeros. Section~\ref{sec:coherent_noise} solves the GUE crosstalk model, constructs single-pass Horner calibration filters, and analyzes mis-calibration and static noise. Section~\ref{sec:duality_catalog} establishes the overlap duality, arbitrary-$n$ bunching protection, large-$M$ dilution, and the three-photon catalog. Section~\ref{sec:numerical_verification} presents algebraic cross-checks, Monte Carlo benchmarks, and the pure three-photon affine plateau law, and Section~\ref{sec:conclusion} discusses model scope and experimental implications. Proofs appear in Appendices~\ref{app:adjoint_tower}--\ref{app:duality_proofs}, with extended tables and heatmaps in the Supplemental Material~\cite{SuppMatNM}.

\section{Arbitrary-Photon Bosonic Shadow Protocol and Adjoint-Tower Formalism}
\label{sec:shadow_protocol}

\subsection{Symmetric Fock Space and Induced Unitary Representation}
\label{subsec:fock_space}

Consider an $M$-mode passive linear-optical interferometer ($M \ge 2$) injected with $n \ge 1$ indistinguishable photons. Throughout this work, we reserve $n$ exclusively for the total photon number and $N$ exclusively for the number of experimental measurement shots. Let $a_m^\dagger$ and $a_m$ ($m \in \{1, \dots, M\}$) denote the bosonic creation and annihilation operators of spatial mode $m$, satisfying $[a_l, a_m^\dagger] = \delta_{lm}$ and $[a_l, a_m] = [a_l^\dagger, a_m^\dagger] = 0$, and let $E_{pq} \equiv a_p^\dagger a_q$ denote the $\mathfrak{u}(M)$ mode-bilinear generators with $[E_{pq}, E_{rs}] = \delta_{qr} E_{ps} - \delta_{ps} E_{rq}$. The $n$-photon symmetric Fock space $\mathcal{H}_{\text{sym}}^{(n)} \equiv \mathrm{Sym}^n(\mathbb{C}^M)$ has dimension
\begin{equation}
    D_n(M) = \binom{M + n - 1}{n}
    \label{eq:hilbert_dim_n}
\end{equation}
and an orthonormal Fock basis $\{\ket{\vec{\alpha}} : \vec{\alpha} \in \mathcal{B}_n(M)\}$ indexed by the finite occupation set $\mathcal{B}_n(M) \equiv \{\vec{\alpha} \in \mathbb{Z}_{\ge 0}^M : |\vec{\alpha}| \equiv \sum_{m=1}^M \alpha_m = n\}$, where
\begin{equation}
    \ket{\vec{\alpha}} = \frac{1}{\sqrt{\vec{\alpha}!}} \prod_{m=1}^M (a_m^\dagger)^{\alpha_m} \ket{\mathrm{vac}}, \qquad \vec{\alpha}! \equiv \prod_{m=1}^M \alpha_m!.
    \label{eq:fock_state_n}
\end{equation}
Whenever convenient, we use Greek letters $\alpha, \beta, \kappa, \mu, \nu \in \{1, \dots, D_n(M)\}$ interchangeably with their occupation vectors $\vec{n}(\alpha) \equiv \vec{\alpha} \in \mathcal{B}_n(M)$, writing $\vec{x} \le \vec{y}$ for componentwise inequality and $\binom{\vec{x}}{\vec{y}} \equiv \prod_{m=1}^M \binom{x_m}{y_m}$. For $n=2$, Eq.~\eqref{eq:hilbert_dim_n} reduces to $D_2(M) = M(M+1)/2$, splitting into $M$ collision states $\ket{i,i}$ ($n_i = 2$) and $\binom{M}{2}$ coincidence states $\ket{i,j}$ ($n_i = n_j = 1$).

A passive linear-optical circuit implementing a single-particle unitary $U \in \mathcal{U}(M)$ transforms the bosonic ladder operators according to $V(U) a_q^\dagger V(U)^\dagger = \sum_{p=1}^M U_{pq} a_p^\dagger$, where $V(U) \equiv \mathrm{Sym}^n(U) \in \mathcal{U}(D_n)$ is the induced representation on $\mathcal{H}_{\text{sym}}^{(n)}$. Its Fock-basis matrix elements are given by the normalized permanent~\cite{Aaronson2013}
\begin{equation}
    V_{\vec{\kappa},\vec{\alpha}}(U) = \bra{\vec{\kappa}} V(U) \ket{\vec{\alpha}} = \frac{\mathrm{perm}(U_{\vec{\kappa},\vec{\alpha}})}{\sqrt{\vec{\kappa}! \, \vec{\alpha}!}},
    \label{eq:V_permanent}
\end{equation}
where $U_{\vec{\kappa},\vec{\alpha}}$ is the $n \times n$ matrix obtained by repeating row $p$ of $U$ with multiplicity $\kappa_p$ and column $q$ with multiplicity $\alpha_q$. The map $V: \mathcal{U}(M) \to \mathcal{U}(D_n)$ is a Lie group homomorphism satisfying $V(U_1 U_2) = V(U_1)V(U_2)$ and $V(U^\dagger) = V(U)^\dagger$. Because the adjoint action of $V(\mathcal{U}(M))$ on $\mathcal{L}(\mathcal{H}_{\text{sym}}^{(n)})$ splits into $n+1 \ge 3$ irreducible sectors for all $n \ge 2$ and $M \ge 2$ [Eq.~\eqref{eq:adjoint_decomp} below]---whereas a unitary 2-design requires exactly two (the identity and its traceless complement)---Haar-random interferometry on $\mathcal{U}(M)$ does not scramble all $D_n^2 - 1$ traceless operators uniformly.

\subsection{Projective Measurement, Outcome Sets \texorpdfstring{$K$}{K}, and Forward Shadow Superoperator}
\label{subsec:shadow_snapshots}

In each experimental shot $s \in \{1, \dots, N\}$, a Haar-random interferometer $U_s \sim \mathrm{Haar}(\mathcal{U}(M))$ rotates an unknown $n$-photon density matrix $\rho \in \mathcal{L}(\mathcal{H}_{\text{sym}}^{(n)})$ to $V(U_s)\rho V(U_s)^\dagger$, followed by projective Fock detection yielding an outcome $\vec{\kappa}_s \in \mathcal{B}_n(M)$ with Born probability $p(\vec{\kappa}_s \mid U_s) = \bra{\vec{\kappa}_s} V(U_s) \rho V(U_s)^\dagger \ket{\vec{\kappa}_s}$. Let $K \subseteq \mathcal{B}_n(M)$ be an arbitrary accepted outcome subset. Forming the post-selected single-shot snapshot $\sigma_{\kappa}(U) \equiv V(U)^\dagger \ket{\kappa}\bra{\kappa} V(U)$ whenever $\kappa \in K$ and setting rejected outcomes ($\kappa \notin K$) to zero, the expected pre-inversion shadow signal $\overline{I}^K = \mathbf{S}_n^{(0), K}(\rho)$ defines the linear forward shadow superoperator on $\mathcal{L}(\mathcal{H}_{\text{sym}}^{(n)})$:
\begin{equation}
\begin{split}
    \mathbf{S}_n^{(0), K}(\rho) &= \mathbb{E}_{U \sim \mathrm{Haar}(\mathcal{U}(M))} \bigg[ \sum_{\kappa \in K} \bra{\kappa} V(U) \rho V(U)^\dagger \ket{\kappa} \\
    &\qquad \times V(U)^\dagger \ket{\kappa}\bra{\kappa} V(U) \bigg].
\end{split}
\label{eq:S0_K_def}
\end{equation}
We analyze two canonical photonic detection models throughout this work:
\begin{enumerate}
    \item \textbf{Full PNR detection} ($K = \mathcal{B}_n(M)$, $|K| = D_n(M)$, $M \ge 2$), in which photon-number-resolving detectors register every $n$-photon Fock pattern including multi-photon collisions.
    \item \textbf{Direct collision-free click-threshold detection} ($K = K_{\mathrm{cf}} \equiv \{\vec{\kappa} \in \{0,1\}^M : |\vec{\kappa}| = n\}$, $|K_{\mathrm{cf}}| = \binom{M}{n}$, $M \ge n$), in which standard on/off click detectors operate directly without pseudo-PNR optical fan-out; assuming exact $n$-photon inputs with negligible higher-photon contamination and negligible dark counts, an $n$-click event identifies $\kappa \in K_{\mathrm{cf}}$ uniquely while all events with fewer than $n$ clicks are discarded.
\end{enumerate}

Equipping $\mathcal{L}(\mathcal{H}_{\text{sym}}^{(n)})$ with the Hilbert--Schmidt inner product $\langle A, B \rangle_{\mathrm{HS}} \equiv \mathrm{Tr}(A^\dagger B)$ and the orthonormal Fock matrix-unit basis $\{\ket{\alpha}\bra{\beta}\}_{\alpha,\beta=1}^{D_n}$, the Liouville matrix elements of Eq.~\eqref{eq:S0_K_def} read
\begin{equation}
\begin{split}
    \left[\mathbf{S}_n^{(0), K}\right]_{\mu\nu, \alpha\beta} &\equiv \big\langle \ket{\mu}\bra{\nu}, \mathbf{S}_n^{(0), K}(\ket{\alpha}\bra{\beta}) \big\rangle_{\mathrm{HS}} \\
    &= \sum_{\kappa \in K} \mathbb{E}_U \!\left[ V_{\kappa\alpha}(U) V_{\kappa\nu}(U) V^*_{\kappa\mu}(U) V^*_{\kappa\beta}(U) \right],
\end{split}
\label{eq:S0_K_matrix_elem}
\end{equation}
which directly generalizes the two-photon degree-8 Weingarten integral of Ref.~\cite{Baumann2026TwoPhoton} to degree-$4n$ Haar integrals over $\mathcal{U}(M)$.

\subsection{Adjoint-Tower Basis \texorpdfstring{$Q_r = \Phi_r^\dagger \circ \Phi_r$}{Qr = Phir+ o Phir} and Triangular Inversion}
\label{subsec:adjoint_tower}

For every $M \ge 2$ and $n \ge 0$, the adjoint representation $\mathrm{Ad}_{V(U)}(X) = V(U) X V(U)^\dagger$ of $\mathcal{U}(M)$ on $\mathcal{L}(\mathcal{H}_{\text{sym}}^{(n)})$ decomposes multiplicity-freely into $n+1$ irreducible representations~\cite{Arienzo2025,Wilkens2024,Fulton1991,Goodman2009}:
\begin{equation}
    \mathcal{L}\big(\mathcal{H}_{\text{sym}}^{(n)}\big) \cong \bigoplus_{k=0}^n V_k, \qquad V_k \equiv V_{(k, 0, \dots, 0, -k)},
    \label{eq:adjoint_decomp}
\end{equation}
with Weyl dimensions $d_0(M) = 1$ and
\begin{equation}
    d_k(M) = \frac{M + 2k - 1}{M - 1} \binom{M + k - 2}{k}^2 \qquad (k \ge 1).
    \label{eq:weyl_dim}
\end{equation}
Let $\Pi_k$ denote the orthogonal Hilbert--Schmidt projector onto $V_k \subset \mathcal{L}(\mathcal{H}_{\text{sym}}^{(n)})$. Right-invariance of the Haar measure $d\mu(UW) = d\mu(U)$ implies $\mathcal{U}(M)$-equivariance of $\mathbf{S}_n^{(0), K}$ for \emph{any} outcome set $K \subseteq \mathcal{B}_n(M)$, with no $S_M$-invariance assumption required on $K$:
\begin{lemma}[$\mathcal{U}(M)$-equivariance for arbitrary $K$]
\label{lem:UM_equivariance}
For every $K \subseteq \mathcal{B}_n(M)$, $W \in \mathcal{U}(M)$, and $X \in \mathcal{L}(\mathcal{H}_{\text{sym}}^{(n)})$, $\mathbf{S}_n^{(0), K}(V(W) X V(W)^\dagger) = V(W) \mathbf{S}_n^{(0), K}(X) V(W)^\dagger$. By Schur's lemma on Eq.~\eqref{eq:adjoint_decomp},
\begin{equation}
\begin{split}
    \mathbf{S}_n^{(0), K} &= \sum_{k=0}^n \mu_k^K(n, M) \, \Pi_k, \\
    \mu_k^K(n, M) &= \frac{1}{d_k(M)} \sum_{\kappa \in K} \big\| \Pi_k(\ket{\kappa}\bra{\kappa}) \big\|_F^2,
\end{split}
\label{eq:schur_spectral}
\end{equation}
where $\|A\|_F^2 = \mathrm{Tr}(A^\dagger A)$, $\mu_0^K = |K|/D_n(M)$, $\sum_{k=0}^n d_k(M)\mu_k^K = |K|$, and $\mathbf{S}_n^{(0), K}$ is invertible if and only if $\mu_k^K(n,M) \neq 0$ for all $0 \le k \le n$.
\end{lemma}

To evaluate $\Pi_k$ without numerical $\mathrm{SU}(M)$ Clebsch--Gordan coefficients~\cite{Alex2011,Thomas2026} or recursive monomial projections, we introduce the one-photon bosonic partial trace $T_m : \mathcal{L}(\mathcal{H}_{\text{sym}}^{(m)}) \to \mathcal{L}(\mathcal{H}_{\text{sym}}^{(m-1)})$,
\begin{equation}
    T_m(X) \equiv \frac{1}{m} \sum_{p=1}^M a_p X a_p^\dagger,
    \label{eq:Tm_def}
\end{equation}
and the symmetric $r$-photon partial trace $\Phi_r \equiv T_{r+1} \circ \cdots \circ T_n : \mathcal{L}(\mathcal{H}_{\text{sym}}^{(n)}) \to \mathcal{L}(\mathcal{H}_{\text{sym}}^{(r)})$ for $0 \le r \le n$ (with $\Phi_n = \mathcal{I}$). Each $\Phi_r$ is completely positive, trace-preserving, and $\mathcal{U}(M)$-equivariant, with Hilbert--Schmidt adjoint $\Phi_r^\dagger = T_n^\dagger \circ \cdots \circ T_{r+1}^\dagger$, where $T_m^\dagger(Y) = \frac{1}{m}\sum_{p=1}^M a_p^\dagger Y a_p$. Up to factorial normalization, the $(n+1)$ positive semidefinite, self-adjoint, $\mathcal{U}(M)$-equivariant superoperators
\begin{equation}
    Q_r \equiv \Phi_r^\dagger \circ \Phi_r : \mathcal{L}\big(\mathcal{H}_{\text{sym}}^{(n)}\big) \to \mathcal{L}\big(\mathcal{H}_{\text{sym}}^{(n)}\big) \qquad (0 \le r \le n)
    \label{eq:Qr_def}
\end{equation}
coincide with the $\mathcal{U}(M)$--$\mathfrak{sl}_2(\mathbb{C})$ Howe-duality ladder operators of Ref.~\cite{Mhiri2026}, satisfying $Q_n(\rho) = \rho$, $Q_0(\rho) = \mathrm{Tr}(\rho) I_{D_n}$, and $Q_{n-1}(\rho) = n^{-2}\sum_{p,q=1}^M E_{pq}\rho E_{qp}$. Because $\Phi_r$ maps $\mathcal{L}(\mathcal{H}_{\text{sym}}^{(n)})$ equivariantly into $\mathcal{L}(\mathcal{H}_{\text{sym}}^{(r)}) \cong \bigoplus_{k=0}^r V_k$, Schur's lemma forces $Q_r$ to annihilate every irrep $V_k$ with $k > r$, rendering the change of basis between $\{Q_r\}_{r=0}^n$ and $\{\Pi_k\}_{k=0}^n$ lower-triangular:
\begin{equation}
    \binom{n}{r}^2 Q_r = \sum_{k=0}^r A_{r,k}(n, M)\, \Pi_k.
    \label{eq:Qr_triangular}
\end{equation}

Evaluating $Q_r$ on the unique highest-weight operator $X_k^{(n)} \equiv (a_1^\dagger)^k (a_M)^k|_{\mathcal{H}_{\text{sym}}^{(n)}} \in V_k$ via bosonic commutation relations (Appendix~\ref{app:adjoint_tower}) and inverting $A$ via an Euler Beta-integral total derivative yields the closed-form arbitrary-$(n,M)$ superoperator representation:
\begin{theorem}[CG-free arbitrary-$(n,M)$ superoperators]
\label{thm:main_superoperators}
For all $M \ge 2$ and $n \ge 1$:
\begin{enumerate}
    \item The lower-triangular eigenvalue matrix $A_{r,k}(n,M)$ ($0 \le k \le r \le n$) and its exact inverse $(A^{-1})_{k,r}$ ($0 \le r \le k \le n$) are
    \begin{align}
        A_{r,k}(n,M) &= \binom{n-k}{n-r} \binom{M+n+k-1}{n-r}, \label{eq:Ark_formula} \\
        (A^{-1})_{k,r} &= (-1)^{k-r} \frac{M+2k-1}{M+k+r-1} \nonumber \\
        &\quad \times \binom{n-r}{k-r} \binom{M+n+k-1}{n-r}^{-1}, \label{eq:Ainv_formula}
    \end{align}
    giving exact CG-free irrep projectors $\Pi_k = \sum_{r=0}^k \binom{n}{r}^2 (A^{-1})_{k,r} Q_r$ and irrep weights $w_k(X) \equiv \|\Pi_k(X)\|_F^2 = \sum_{r=0}^k \binom{n}{r}^2 (A^{-1})_{k,r} \mathrm{Tr}(\Phi_r(X)^\dagger \Phi_r(X))$ for every $X \in \mathcal{L}(\mathcal{H}_{\text{sym}}^{(n)})$.
    \item For every outcome set $K \subseteq \mathcal{B}_n(M)$, the forward shadow superoperator and (whenever $\mu_k^K > 0$ for all $k$) its inverse expand in the adjoint tower as
    \begin{align}
        \mathbf{S}_n^{(0), K} &= \sum_{r=0}^n \tilde{\gamma}_r^K(n,M) \binom{n}{r}^2 Q_r, \label{eq:S0_Qr_expansion} \\
        \tilde{\gamma}_r^K &= \sum_{k=r}^n (A^{-1})_{k,r}\,\mu_k^K, \nonumber \\
        \big(\mathbf{S}_n^{(0), K}\big)^{-1} &= \sum_{r=0}^n \tilde{\beta}_r^K(n,M) \binom{n}{r}^2 Q_r, \label{eq:S0inv_Qr_expansion} \\
        \tilde{\beta}_r^K &= \sum_{k=r}^n \frac{(A^{-1})_{k,r}}{\mu_k^K}. \nonumber
    \end{align}
    \item In the orthonormal Fock matrix-unit basis, letting $\vec{\Delta}(\alpha, \beta) \equiv \vec{n}(\alpha) - \vec{n}(\beta)$, $(\vec{\Delta}_+)_m \equiv \max(0, \Delta_m)$, $r_\Delta \equiv |\vec{\Delta}_+|$, and $r_{\max}(\alpha,\mu) \equiv \sum_{m=1}^M \min(\alpha_m, \mu_m)$, the exact Liouville matrix elements are
    \begin{align}
        \left[\mathbf{S}_n^{(0), K}\right]_{\mu\nu, \alpha\beta} &= \delta_{\vec{\Delta}(\mu,\nu), \vec{\Delta}(\alpha,\beta)} \nonumber \\
        &\quad \times \sum_{r=r_\Delta}^{r_{\max}(\alpha,\mu)} \tilde{\gamma}_r^K \, C_r(\vec{\mu}, \vec{\nu}; \vec{\alpha}, \vec{\beta}), \label{eq:S0_fock_elements} \\
        \left[\big(\mathbf{S}_n^{(0), K}\big)^{-1}\right]_{\mu\nu, \alpha\beta} &= \delta_{\vec{\Delta}(\mu,\nu), \vec{\Delta}(\alpha,\beta)} \nonumber \\
        &\quad \times \sum_{r=r_\Delta}^{r_{\max}(\alpha,\mu)} \tilde{\beta}_r^K \, C_r(\vec{\mu}, \vec{\nu}; \vec{\alpha}, \vec{\beta}), \label{eq:S0inv_fock_elements}
    \end{align}
    where $C_r(\vec{\mu}, \vec{\nu}; \vec{\alpha}, \vec{\beta}) \equiv \binom{n}{r}^2 [Q_r]_{\mu\nu, \alpha\beta}$ is the exact binomial overlap contraction over $\mathcal{U}_r \equiv \{\vec{u} \in \mathbb{Z}_{\ge 0}^M : |\vec{u}| = r,\, \vec{\Delta}_+ \le \vec{u} \le \min(\vec{\alpha}, \vec{\mu})\}$ with $\vec{v} \equiv \vec{u} - \vec{\Delta}$:
    \begin{equation}
        C_r(\vec{\mu}, \vec{\nu}; \vec{\alpha}, \vec{\beta}) = \sum_{\vec{u} \in \mathcal{U}_r} \prod_{m=1}^M \sqrt{\binom{\alpha_m}{u_m} \binom{\beta_m}{v_m} \binom{\mu_m}{u_m} \binom{\nu_m}{v_m}}.
        \label{eq:Cr_def}
    \end{equation}
\end{enumerate}
\end{theorem}

Theorem~\ref{thm:main_superoperators} recovers the algebraic structure of Ref.~\cite{Mhiri2026} (where $A_{r,k}$ and $(A^{-1})_{k,r}$ correspond to their triangular eigenvalue matrix and unit-diagonal inverse up to factorial factors, and $w_k$ matches their scalar irrep purity) while elevating it to closed-form forward and inverse shadow superoperators with explicit off-diagonal Fock matrix elements~\eqref{eq:S0_fock_elements}--\eqref{eq:Cr_def}. Notice that in contrast to the Casimir--Lagrange spectral interpolation polynomial~\cite{Lowdin1964}
\begin{equation}
    \big(\mathbf{S}_n^{(0), K}\big)^{\pm 1} = \sum_{k=0}^n \big(\mu_k^K\big)^{\pm 1} \prod_{\substack{j=0 \\ j \neq k}}^n \frac{\mathcal{D}_n - \Lambda_j(M)\mathcal{I}}{\Lambda_k(M) - \Lambda_j(M)},
    \label{eq:casimir_lagrange}
\end{equation}
where $\mathcal{D}_n$ is the bosonic Casimir dissipator of Sec.~\ref{sec:coherent_noise} with eigenvalues $\Lambda_k(M) = k(M+k-1)$, evaluating Eq.~\eqref{eq:S0inv_Qr_expansion} via a single fused downward--upward Horner sweep along the ladder $T_n \to \cdots \to T_1$ and $T_1^\dagger \to \cdots \to T_n^\dagger$ achieves a factor $\Theta(\min(n, M))$ speedup on dense $D_n \times D_n$ inputs and directly provides the Fock-basis elements~\eqref{eq:Cr_def} (Section~\ref{subsec:horner_mitigation} and Supplemental Material~\cite{SuppMatNM}).

\subsection{PNR Recovery, Dougall's \texorpdfstring{${}_5F_4$}{5F4} Closed Form, and Direct Click-Threshold Tomography}
\label{subsec:pnr_and_threshold}

Combining Eqs.~\eqref{eq:schur_spectral} and~\eqref{eq:Qr_triangular} yields the universal trace identity
\begin{equation}
\begin{split}
    d_k(M)\,\mu_k^K(n,M) &= \sum_{r=0}^k (A^{-1})_{k,r} \, P_r^K(n,M), \\
    P_r^K(n,M) &\equiv \sum_{\vec{\kappa} \in K} \sum_{\substack{|\vec{u}| = r \\ \vec{u} \le \vec{\kappa}}} \prod_{m=1}^M \binom{\kappa_m}{u_m}^2,
\end{split}
\label{eq:universal_trace_id}
\end{equation}
valid for every outcome set $K \subseteq \mathcal{B}_n(M)$. For full PNR detection ($K = \mathcal{B}_n(M)$), evaluating Eq.~\eqref{eq:universal_trace_id} identifies the numerator with the zero-weight dimension of $V_k$ (Appendix~\ref{app:spectra}):
\begin{proposition}[PNR trace identity and $n$-independent spectrum]
\label{prop:pnr_spectrum}
For all $n \ge 1$, $M \ge 2$, and $0 \le k \le n$,
\begin{equation}
    \sum_{r=0}^k (A^{-1})_{k,r}\, P_r^{\mathrm{PNR}}(n,M) = \dim V_k[\vec{0}] = \binom{M+k-2}{k},
    \label{eq:pnr_zero_weight}
\end{equation}
reproducing the $n$-independent PNR frame eigenvalues of Refs.~\cite{Arienzo2025,Thomas2026}:
\begin{equation}
\begin{split}
    \mu_0^{\mathrm{PNR}} &= 1, \\
    \mu_k^{\mathrm{PNR}}(M) &= \frac{M+k-1}{(M+2k-1)\binom{M+k-1}{k}} \quad (1 \le k \le n),
\end{split}
\label{eq:mu_pnr}
\end{equation}
which are strictly positive for all $M \ge 2$.
\end{proposition}

Although Eq.~\eqref{eq:S0inv_Qr_expansion} defines $\tilde{\beta}_r^{\mathrm{PNR}}(n,M)$ as an alternating sum, substituting Eq.~\eqref{eq:mu_pnr} converts the sum into a terminating very-well-poised ${}_5F_4$ hypergeometric series evaluated in closed form by Dougall's theorem~\cite{Bailey1935,Andrews1999} (Appendix~\ref{app:spectra}):
\begin{proposition}[Closed-form PNR inverse coefficients]
\label{prop:pnr_dougall}
For all $n \ge 1$, $M \ge 2$, and $0 \le r \le n$,
\begin{equation}
\begin{split}
    \tilde{\beta}_r^{\mathrm{PNR}}(n,M) &= (-1)^{n-r} \frac{(n-r)!}{n!} (M+2r-1)(M)_{r-1} \\
    &\quad \times \prod_{i=0}^{n-r-1} \frac{M - 2i - 1}{M + 2r + 2i - 1},
\end{split}
\label{eq:beta_pnr_closed}
\end{equation}
with $(M)_{-1} \equiv (M-1)^{-1}$ and rising factorial $(x)_m \equiv \prod_{j=0}^{m-1}(x+j)$. Every $\tilde{\beta}_r^{\mathrm{PNR}}(n,M)$ factors completely into linear polynomials in $M$ and, for integer $M \ge 2$, satisfies the exact zero set
\begin{equation}
    \tilde{\beta}_r^{\mathrm{PNR}}(n,M) = 0 \iff M \in \{3, 5, \dots, 2(n-r)-1\}.
    \label{eq:pnr_zero_set}
\end{equation}
In particular, $\tilde{\beta}_n^{\mathrm{PNR}} = (\mu_n^{\mathrm{PNR}})^{-1} = \frac{(M+2n-1)(M)_{n-1}}{n!}$, whereas $\tilde{\beta}_0^{\mathrm{PNR}}(n,M) = (-1)^n \prod_{j=1}^{n-1} \frac{M-2j-1}{M+2j-1}$ vanishes identically at odd mode counts $M \in \{3, 5, \dots, 2n-1\}$.
\end{proposition}

Turning to direct collision-free click-threshold detection ($K = K_{\mathrm{cf}}$), every accepted outcome is an $S_M$-permutation of $\ket{1^n, 0^{M-n}}$, so its $r$-photon partial-trace purity is $\binom{n}{r}^{-1}$ and $P_r^{\mathrm{thr}}(n,M) = \binom{M}{n}\binom{n}{r}$. Substituting into Eq.~\eqref{eq:universal_trace_id} yields the exact click-threshold spectrum (Appendix~\ref{app:spectra}):
\begin{proposition}[Collision-free threshold spectrum, $M=n$ kernel, and $(3,4)$ collapse]
\label{prop:thr_spectrum}
For all $M \ge 2$, $1 \le n \le M$, and $0 \le k \le n$, the direct collision-free threshold shadow eigenvalues are
\begin{equation}
\begin{split}
    \mu_k^{\mathrm{thr}}(n,M) &= \frac{\binom{M}{n}}{d_k(M)}\, w_k^{\mathrm{thr}}(n,M), \\
    w_k^{\mathrm{thr}}(n,M) &= (M+2k-1)\binom{n}{k} \\
    &\quad \times \sum_{r=0}^k \frac{(-1)^{k-r}\binom{k}{r}}{(M+k+r-1)\binom{M+n+k-1}{n-r}},
\end{split}
\label{eq:mu_thr}
\end{equation}
with $k=0$ acceptance probability and $k=1$ dipole eigenvalue
\begin{equation}
\begin{split}
    \mu_0^{\mathrm{thr}}(n,M) &= \frac{\binom{M}{n}}{\binom{M+n-1}{n}}, \\
    \mu_1^{\mathrm{thr}}(n,M) &= \frac{(M-n)\, M!\, (M-2)!}{(M-n)!\, (M+n)!}.
\end{split}
\label{eq:mu_thr_01}
\end{equation}
Furthermore:
\begin{enumerate}
    \item $\mu_k^{\mathrm{thr}}(n,M) > 0$ for every $(n,M,k)$ except the unique zero $\mu_1^{\mathrm{thr}}(n,n) = 0$ at $M = n \ge 2$. Hence $\ker(\mathbf{S}_n^{\mathrm{thr}}) = V_1$ with exact nullity $n^2 - 1$ at $M = n \ge 2$, and $\mathbf{S}_n^{\mathrm{thr}}$ is tomographically complete if and only if $M \ge n + 1$.
    \item At $(n,M) = (3,4)$, all non-trivial threshold eigenvalues coincide, $\mu_0^{\mathrm{thr}}(3,4) = \frac{1}{5}$ and $\mu_1^{\mathrm{thr}} = \mu_2^{\mathrm{thr}} = \mu_3^{\mathrm{thr}} = \frac{1}{105}$, producing an accidental depolarizing collapse $\mathbf{S}_3^{\mathrm{thr}}(\rho) = \frac{1}{105}[\rho + \mathrm{Tr}(\rho)I_{20}]$ and $(\mathbf{S}_3^{\mathrm{thr}})^{-1}(\rho) = 105\rho - 5\mathrm{Tr}(\rho)I_{20}$ with $\tilde{\gamma}_{1,2}^{\mathrm{thr}} = \tilde{\beta}_{1,2}^{\mathrm{thr}} = 0$.
    \item For fixed $(n,k)$, $\lim_{M\to\infty} \mu_k^{\mathrm{thr}}(n,M)/\mu_k^{\mathrm{PNR}}(M) = 1$.
\end{enumerate}
\end{proposition}

Because $\mathbf{S}_n^{\mathrm{thr}}$ is trace-non-preserving ($\mu_0^{\mathrm{thr}} < 1$ for $n \ge 2$), the zero-padded single-shot estimator $\hat{\rho}_s \equiv \mathbf{1}[\kappa_s \in K]\,(\mathbf{S}_n^{(0), K})^{-1}(V(U_s)^\dagger\ket{\kappa_s}\bra{\kappa_s}V(U_s))$ gives an unbiased average $\bar{\rho}_N = N^{-1}\sum_{s=1}^N \hat{\rho}_s$ across all $N$ shots whenever $M \ge n+1$, with state-independent Haar acceptance probability $p_{\mathrm{acc}} = \mu_0^{\mathrm{thr}}(n,M)$. Under uniform mode-independent photon transmission $\eta \in (0,1)$ (with exact $n$-photon inputs and negligible dark counts), $p_{\mathrm{acc}}^{\mathrm{loss}} = \eta^n \mu_0^{\mathrm{thr}}$ biases $\bar{\rho}_N$ as $\mathbb{E}[\bar{\rho}_N] = \eta^n \rho$, whereas the accepted-shot ratio estimator
\begin{equation}
    \bar{\rho}'_N \equiv \frac{\mu_0^K}{N_{\mathrm{acc}}} \sum_{s \text{ accepted}} \big(\mathbf{S}_n^{(0), K}\big)^{-1}\!\big(V(U_s)^\dagger \ket{\kappa_s}\bra{\kappa_s} V(U_s)\big)
    \label{eq:ratio_estimator}
\end{equation}
(defined conditional on $N_{\mathrm{acc}} \ge 1$) cancels $\eta^n$ identically, remains strictly unbiased, and eliminates binomial shot-count variance on $\mathrm{Tr}(\rho)$. Nevertheless, across $2 \le n \le M$, the acceptance probability equals the bosonic birthday product~\cite{Arkhipov2012,Aaronson2013},
\begin{equation}
    \mu_0^{\mathrm{thr}}(n,M) = \prod_{j=0}^{n-1} \frac{M-j}{M+j} = \exp\!\big(-\Theta(n^2/M)\big),
    \label{eq:birthday_bound}
\end{equation}
which decays exponentially along every linear scaling $M = \alpha n$ ($\alpha > 1$, e.g.\ $\sim \sqrt{3}(16/27)^n$ at $M = 2n$). Together with the pole $1/\mu_1^{\mathrm{thr}}(n, n+1) = \frac{n(2n+1)}{n+1}\binom{2n}{n} \sim 2\sqrt{n/\pi}\, 4^n$, direct click-threshold shadows are algebraically complete for $M \ge n+1$ but sample-efficient relative to PNR only in the dilute regime $M = \Omega(n^2)$.

\paragraph*{Direct threshold detection versus pseudo-PNR Fourier fan-out.}
In the ideal lossless model with exact $n$-photon inputs and negligible dark counts, direct collision-free click detection on the $M$ system modes [protocol $(\mathrm{T}')$] is the zero-overhead $p=1$ limit of the balanced $1 \to p$ splitter fan-out protocol $(\mathrm{P})$ of Thomas \textit{et al.}~\cite{Thomas2026}. With fan-out factor $p \ge 1$, an $n$-photon Fock vector $\vec{\kappa} \in \mathcal{B}_n(M)$ splits into $n$ distinct threshold clicks on the $Mp$ output detectors with survival probability $g_{p,\vec{\kappa}} \equiv \prod_{m=1}^M p^{\underline{\kappa_m}} / p^{\kappa_m}$, where $p^{\underline{r}} \equiv p(p-1)\cdots(p-r+1)$, so $g_{p,\vec{\kappa}} = 0$ outside the accepted set $K_p \equiv \{\vec{\kappa} : \max_m \kappa_m \le p\}$ (for $p \ge n$, $K_p = \mathcal{B}_n(M)$ and $\mathbf{S}_n^{(0), K_p} = \mathbf{S}_n^{\mathrm{PNR}}$; for $p=1$, $K_1 = K_{\mathrm{cf}}$ and $g_{1,\vec{\kappa}} = 1$ on $K_{\mathrm{cf}}$). Reweighting each accepted event by $g_{p,\vec{\kappa}}^{-1}$ gives the single-shot estimator $\hat{\rho}_s^{\mathrm{P}} = \mathbf{1}[\vec{\kappa}_s \in K_p]\, g_{p,\vec{\kappa}_s}^{-1}(\mathbf{S}_n^{(0), K_p})^{-1}\sigma_{\vec{\kappa}_s}(U_s)$~\cite{Thomas2026} (excluding resampling refinements). Quantifying sample cost by the per-irrep state-averaged second-moment prefactor $W_k \equiv D_n\,\mathbb{E}_{I/D_n}[\hat{o}^2]/\|O\|_F^2$ for $O \in V_k$ [which equals the Haar-pure average; Eq.~\eqref{eq:shadow_norm_exact}], direct detection obeys $W_k^{\mathrm{T}'} = 1/\mu_k^{\mathrm{thr}}(n,M)$ whereas reweighted fan-out obeys $W_k^{\mathrm{P}} = \Gamma_k/\mu_k^{K_p}$ with $\Gamma_k \equiv \mathbb{E}_{\vec{\kappa}\sim w_k}[g_{p,\vec{\kappa}}^{-1}] \in [1, p^n/p^{\underline{n}}]$ (evaluated over $\vec{\kappa}\in K_p$ with probability proportional to $w_k(\ket{\vec{\kappa}}\bra{\vec{\kappa}}) = \|\Pi_k(\ket{\vec{\kappa}}\bra{\vec{\kappa}})\|_F^2$).
\begin{proposition}[Direct inversion of the fan-out channel]
\label{prop:fanout_direct}
Let $\mathbf{S}_n^{\mathrm{P}}(\rho) = \mathbb{E}_U \sum_{\vec{\kappa}\in K_p} g_{p,\vec{\kappa}}\bra{\vec{\kappa}}V(U)\rho V(U)^\dagger\ket{\vec{\kappa}}\,\sigma_{\vec{\kappa}}(U)$ denote the true $(n,M,p)$ fan-out measurement channel, with irrep eigenvalues $\mu_k^{\mathrm{P,dir}} = d_k(M)^{-1}\sum_{\vec{\kappa}\in K_p} g_{p,\vec{\kappa}}\,w_k(\ket{\vec{\kappa}}\bra{\vec{\kappa}})$. The directly inverted estimator $\hat{\rho}_s^{\mathrm{P,dir}} \equiv \mathbf{1}[\vec{\kappa}_s \in K_p]\,(\mathbf{S}_n^{\mathrm{P}})^{-1}\sigma_{\vec{\kappa}_s}(U_s)$ is unbiased, has acceptance probability $p_{\mathrm{acc}}^{\mathrm{P}} = D_n(M)^{-1}\sum_{\vec{\kappa}} g_{p,\vec{\kappa}} = 1 - \frac{n(n-1)}{pM} + \mathcal{O}(M^{-2})$, and achieves a per-irrep cost $W_k^{\mathrm{P,dir}} = 1/\mu_k^{\mathrm{P,dir}}$ obeying
\begin{equation}
    \frac{1}{\mu_k^{K_p}} \le W_k^{\mathrm{P,dir}} \le W_k^{\mathrm{P}}
    \label{eq:fanout_inequality}
\end{equation}
for every $0 \le k \le n$, with equality in the second bound if and only if $g_{p,\vec{\kappa}}$ is constant on $\mathrm{supp}\,w_k$.
\end{proposition}
At $(n,M,p)=(4,4,4)$ and $k=1$, for instance, direct inversion lowers the dipole cost from $W_1^{\mathrm{P}} = \frac{1460}{63} \approx 23.17$ to $W_1^{\mathrm{P,dir}} = \frac{40}{3} \approx 13.33$ (above the PNR floor $1/\mu_1^{\mathrm{PNR}} = M+1 = 5$). Crucially, in the dilute regime $M = \Omega(n^2)$ where direct click-threshold shadows are sample-efficient, $g_{p,\vec{\kappa}} = 1 - \mathcal{O}(n^2/(pM))$ on typical outcomes and Eq.~\eqref{eq:birthday_bound} gives $W_k^{\mathrm{P}}/W_k^{\mathrm{T}'} = 1 - \mathcal{O}(n^2/M)$: fan-out yields only a $1 + \mathcal{O}(n^2/M)$ variance improvement there, so plain click detectors are near-optimal, whereas PNR or fan-out detection is indispensable near $M \sim n$. (Proof in Appendix~\ref{app:spectra}.)

\section{Local Phase Superselection and Multiphoton Internal Phase References}
\label{sec:superselection}

\subsection{Maximal Torus Phase Rotations and Arbitrary-\texorpdfstring{$n$}{n} Dynamical Superselection}
\label{subsec:maximal_torus_n}

Even though Theorem~\ref{thm:main_superoperators} bypasses degree-$4n$ Weingarten summations, evaluating or storing a dense $D_n^2 \times D_n^2$ Liouville superoperator scales as $D_n^4 = \mathcal{O}(M^{4n})$, which reaches $1.186 \times 10^{10}$ entries already at $(n,M) = (4,8)$. Just as in the two-photon case, almost all entries of $\mathbf{S}_n^{(0), K}$ and $(\mathbf{S}_n^{(0), K})^{-1}$ vanish identically because the Haar measure on $\mathcal{U}(M)$ is invariant under the maximal Cartan torus $U(1)^{\otimes M} \subset \mathcal{U}(M)$ of single-mode phase shifts $D(\vec{\theta}) = \mathrm{diag}(e^{i\theta_1}, \dots, e^{i\theta_M})$.

On $\mathcal{H}_{\text{sym}}^{(n)}$, $D(\vec{\theta})$ induces the diagonal unitary operator $U_{\vec{\theta}} \equiv V(D(\vec{\theta})) = \exp(i\sum_{m=1}^M \theta_m \hat{n}_m)$, where $\hat{n}_m = a_m^\dagger a_m$. Under the adjoint action $\mathrm{Ad}_{U_{\vec{\theta}}}(\rho) = U_{\vec{\theta}}\rho U_{\vec{\theta}}^\dagger$, every Fock transition operator $\ket{\alpha}\bra{\beta}$ is an eigenoperator:
\begin{equation}
    \mathrm{Ad}_{U_{\vec{\theta}}}\big(\ket{\alpha}\bra{\beta}\big) = e^{i\vec{\theta}\cdot\vec{\Delta}(\alpha,\beta)} \ket{\alpha}\bra{\beta},
    \label{eq:adjoint_eigenvalue_n}
\end{equation}
where the integer \emph{photon imbalance vector} $\vec{\Delta}(\alpha,\beta) \in \mathbb{Z}^M$ has components $\Delta_m(\alpha,\beta) = n_m(\alpha) - n_m(\beta) = \alpha_m - \beta_m$. Because both $\ket{\alpha}$ and $\ket{\beta}$ carry total photon number $n$, $\vec{\Delta}$ satisfies the conservation laws $\sum_{m=1}^M \Delta_m(\alpha,\beta) = 0$ and $\|\vec{\Delta}(\alpha,\beta)\|_1 \le 2n$. Decomposing $\vec{\Delta} = \vec{\Delta}_+ - \vec{\Delta}_-$ into positive and negative parts with disjoint supports ($(\vec{\Delta}_+)_m = \max(0,\Delta_m)$ and $(\vec{\Delta}_-)_m = \max(0,-\Delta_m)$), we define the \emph{imbalance rank} $r_\Delta \equiv |\vec{\Delta}_+| = |\vec{\Delta}_-| = \frac{1}{2}\|\vec{\Delta}\|_1 \in \{0, 1, \dots, n\}$.

Under right-multiplication $U \mapsto U D(\vec{\theta})$, the Haar measure satisfies $d\mu(U D(\vec{\theta})) = d\mu(U)$ and $V(U D(\vec{\theta})) = V(U) U_{\vec{\theta}}$. Substituting this shift into Eq.~\eqref{eq:S0_K_matrix_elem} multiplies the integrand by $\exp(i\vec{\theta}\cdot[\vec{\Delta}(\alpha,\beta) - \vec{\Delta}(\mu,\nu)])$. Averaging over $\vec{\theta} \in [0, 2\pi)^M$ proves that $[\mathbf{S}_n^{(0), K}, \mathrm{Ad}_{U_{\vec{\theta}}}] = 0$ for every outcome set $K \subseteq \mathcal{B}_n(M)$, establishing the arbitrary-$n$ \emph{Dynamical Superselection Rule}:
\begin{equation}
    \left[\mathbf{S}_n^{(0), K}\right]_{\mu\nu, \alpha\beta} = 0 \quad \text{whenever} \quad \vec{\Delta}(\mu, \nu) \neq \vec{\Delta}(\alpha, \beta).
    \label{eq:superselection_n}
\end{equation}
In agreement with the Cartan-torus non-degenerate commuting subgroup eigenbasis (NDCSE) classification of $\mathrm{Sym}^n(\mathbb{C}^M)$~\cite{West2026}, Eq.~\eqref{eq:superselection_n} partitions the Liouville space $\mathcal{L}(\mathcal{H}_{\text{sym}}^{(n)}) = \bigoplus_{\vec{\Delta}} \mathcal{L}_{\vec{\Delta}}$ into decoupled superselection blocks:
\begin{equation}
    \mathbf{S}_n^{(0), K} = \bigoplus_{\vec{\Delta}} \mathbf{S}_{n,\vec{\Delta}}^{(0), K}, \qquad \big(\mathbf{S}_n^{(0), K}\big)^{-1} = \bigoplus_{\vec{\Delta}} \big(\mathbf{S}_{n,\vec{\Delta}}^{(0), K}\big)^{-1}.
    \label{eq:direct_sum_n}
\end{equation}
Within each sector $\mathcal{L}_{\vec{\Delta}}$, Theorem~\ref{thm:main_superoperators}(3) provides the explicit real-symmetric matrix elements without assembling the global Liouville matrix.

\subsection{Spectator Bijection, Sector Counting, and \texorpdfstring{$S_M \times \mathbb{Z}_2$}{SM x Z2} Canonical Compression}
\label{subsec:sector_counting}

For any imbalance vector $\vec{\Delta}$ of rank $r_\Delta = r \in \{0, 1, \dots, n\}$, every pair $(\vec{\alpha}, \vec{\beta}) \in \mathcal{B}_n(M)^2$ satisfying $\vec{\alpha} - \vec{\beta} = \vec{\Delta}$ admits a unique \emph{spectator bijection}
\begin{equation}
    \vec{\alpha} = \vec{\Delta}_+ + \vec{s}, \qquad \vec{\beta} = \vec{\Delta}_- + \vec{s}, \qquad \vec{s} \in \mathcal{B}_{n-r}(M),
    \label{eq:spectator_bijection}
\end{equation}
where $\vec{s} = \min(\vec{\alpha}, \vec{\beta})$ records the mode occupations of the $n - r$ photons shared identically between ket and bra. Consequently, the dimension $d(r) \equiv \dim(\mathcal{L}_{\vec{\Delta}})$ of every imbalance sector of rank $r$ equals the Fock dimension of $n - r$ spectator photons in $M$ modes:
\begin{equation}
    d(r) = D_{n-r}(M) = \binom{M + n - r - 1}{n - r}.
    \label{eq:block_dim_r}
\end{equation}
For $n=2$, Eq.~\eqref{eq:block_dim_r} recovers $d(0) = D_2(M) = M(M+1)/2$ (Population block), $d(1) = D_1(M) = M$ (Social Coherence blocks), and $d(2) = D_0(M) = 1$ (Lonely Coherence blocks). For $n=3$, four sector ranks appear: $d(0) = D_3(M)$, $d(1) = D_2(M)$, $d(2) = M$, and $d(3) = 1$.

Counting the number $N_{\mathrm{sec}}(r, M)$ of distinct imbalance vectors $\vec{\Delta}$ of rank $r$ yields $N_{\mathrm{sec}}(0, M) = 1$ and, for $1 \le r \le n$, the bivariate coefficient
\begin{equation}
    N_{\mathrm{sec}}(r, M) = [x^r y^r] \left( 1 + \frac{x}{1-x} + \frac{y}{1-y} \right)^M,
    \label{eq:N_sec_genfn}
\end{equation}
because each spatial mode $m \in \{1, \dots, M\}$ independently carries $\Delta_m = 0$ ($1$), $\Delta_m > 0$ ($x/(1-x)$), or $\Delta_m < 0$ ($y/(1-y)$) (Appendix~\ref{app:spectra}). At $M=2$, Eq.~\eqref{eq:N_sec_genfn} reproduces the $2n+1$ weight-difference blocks observed in symmetric qubit shadows~\cite{Sauvage2024}. Summing over all ranks satisfies the exact Liouville completeness identity $\sum_{r=0}^n N_{\mathrm{sec}}(r, M) d(r) = D_n(M)^2$, while the total number of structurally non-zero entries in $\mathbf{S}_n^{(0), K}$ collapses from $D_n^4$ to $N_{\mathrm{nz}}(n, M) = \sum_{r=0}^n N_{\mathrm{sec}}(r, M) d(r)^2$.

\begin{table*}[htbp]
\centering
\caption{Exact superselection block decomposition and $S_M$-canonical symmetry compression across representative $(n,M)$ configurations. Listed are the Fock dimension $D_n(M)$, dense Liouville entry count $D_n^4$, total $U(1)^M$ block count $\sum_r N_{\mathrm{sec}}(r,M)$, non-zero block entries $N_{\mathrm{nz}}(n,M)$ (with sparsity compression $D_n^4/N_{\mathrm{nz}}$), number of distinct ordered $S_M$ canonical orbits (and $S_M \times \mathbb{Z}_2$ orbits), and total canonical storage entries $\sum_{\text{orbits}} d(r)^2$ for ordered $S_M$ orbits (yielding $129{,}085$ at $(4,8)$, versus $127{,}587$ for $S_M \times \mathbb{Z}_2$ orbits).}
\label{tab:compression_scaling}
\renewcommand{\arraystretch}{1.25}
\begin{ruledtabular}
\begin{tabular}{cccccccc}
$(n,M)$ & $D_n(M)$ & Dense $D_n^4$ & $U(1)^M$ Blocks & Non-zero $N_{\mathrm{nz}}$ & Block Comp. & $S_M$ ($S_M{\times}\mathbb{Z}_2$) Orbits & Canonical Entries (Comp.) \\
\hline
$(2,4)$ & $10$  & $10{,}000$             & $55$     & $334$         & $29.9\times$    & $6$ ($5$)    & $120$ ($83.3\times$) \\
$(3,4)$ & $20$  & $160{,}000$            & $147$    & $2{,}364$     & $67.7\times$    & $12$ ($9$)   & $570$ ($280.7\times$) \\
$(3,5)$ & $35$  & $1{,}500{,}625$        & $471$    & $8{,}815$     & $170.2\times$   & $14$ ($10$)  & $1{,}558$ ($963.2\times$) \\
$(3,6)$ & $56$  & $9{,}834{,}496$        & $1{,}281$& $26{,}016$    & $378.0\times$   & $15$ ($11$)  & $3{,}730$ ($2{,}636.6\times$) \\
$(4,5)$ & $70$  & $24{,}010{,}000$       & $1{,}251$& $63{,}430$    & $378.5\times$   & $31$ ($20$)  & $7{,}242$ ($3{,}315.4\times$) \\
$(4,8)$ & $330$ & $11{,}859{,}210{,}000$ & $33{,}111$ & $2{,}363{,}278$ & $5{,}018.1\times$ & $40$ ($26$) & $129{,}085$ ($91{,}871\times$) \\
\end{tabular}
\end{ruledtabular}
\end{table*}

\begin{figure*}[tbp]
    \centering
    \includegraphics[width=\textwidth]{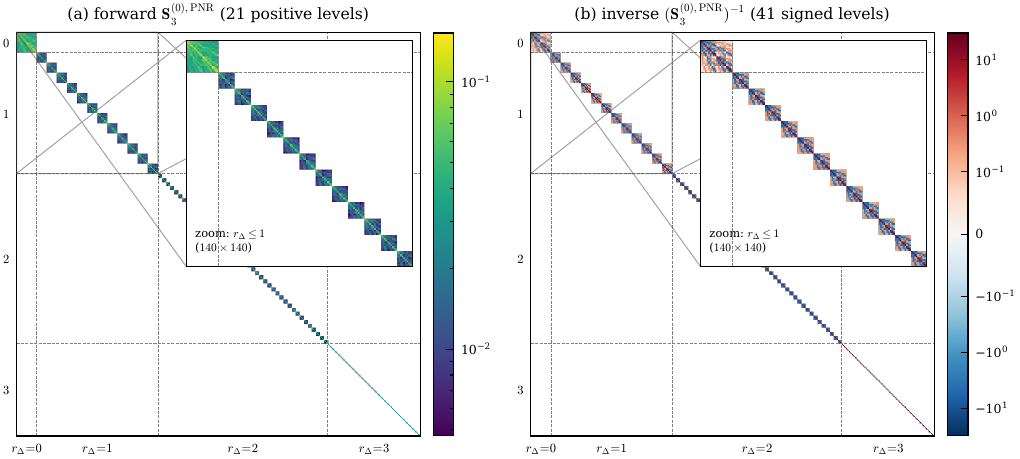}
    \caption{\textbf{Block-diagonal decomposition of the three-photon shadow superoperator for $M=4$ ($D_3 = 20$).} (a) Forward PNR superoperator $\mathbf{S}_3^{(0),\mathrm{PNR}}$ (21 distinct strictly positive levels; logarithmic color scale) and (b) its exact inverse $(\mathbf{S}_3^{(0),\mathrm{PNR}})^{-1}$ (41 distinct signed levels; symmetric-logarithmic scale), with all $400$ ket--bra transitions ordered by imbalance rank $r_\Delta \in \{0,1,2,3\}$ (dashed lines) and by sector within each rank. Only the $147$ superselection blocks ($1\times 20^2 + 12\times 10^2 + 42\times 4^2 + 92\times 1^2 = 2{,}364$ entries, $98.52\%$ sparsity) are non-zero; white entries vanish identically. Insets magnify the $r_\Delta \le 1$ region. Palindromic forward weights $\tilde{\gamma}_r^{\mathrm{PNR}} = (\frac{1}{30}, \frac{1}{210}, \frac{1}{210}, \frac{1}{30})$; inverse weights $\tilde{\beta}_r^{\mathrm{PNR}} = (\frac{1}{35}, \frac{1}{7}, -2, 30)$.}
    \label{fig:global_inverse_matrix}
\end{figure*}

Even greater compression follows from mode-permutation covariance ($S_M \subset \mathcal{U}(M)$) and Hermitian conjugation ($\mathbb{Z}_2 : \vec{\Delta} \mapsto -\vec{\Delta}$). By Lemma~\ref{lem:UM_equivariance}, every $\pi \in S_M$ induces an orthogonal permutation matrix $P_\pi : \mathcal{L}_{\vec{\Delta}} \to \mathcal{L}_{\pi\cdot\vec{\Delta}}$, and Hermitian conjugation induces $J_{\vec{\Delta}} : \mathcal{L}_{\vec{\Delta}} \to \mathcal{L}_{-\vec{\Delta}}$, conjugating both forward and inverse blocks identically for arbitrary $K$:
\begin{equation}
\begin{split}
    \big(\mathbf{S}_{n, \pi\cdot\vec{\Delta}}^{(0), K}\big)^{\pm 1} &= P_\pi \big(\mathbf{S}_{n, \vec{\Delta}}^{(0), K}\big)^{\pm 1} P_\pi^\top, \\
    \big(\mathbf{S}_{n, -\vec{\Delta}}^{(0), K}\big)^{\pm 1} &= J_{\vec{\Delta}} \big(\mathbf{S}_{n, \vec{\Delta}}^{(0), K}\big)^{\pm 1} J_{\vec{\Delta}}^\top.
\end{split}
\label{eq:SM_Z2_covariance}
\end{equation}
Every sector $\vec{\Delta}$ of rank $r$ is therefore $S_M$-conjugate to a unique canonical representative $(\lambda_+, -\lambda_-, 0^z)$ indexed by an ordered pair of integer partitions $\lambda_+, \lambda_- \vdash r$ with $z = M - \ell(\lambda_+) - \ell(\lambda_-) \ge 0$ zero modes, occurring with orbit multiplicity $\mathrm{mult}_{S_M}(\lambda_+, \lambda_-; M) = M! / [z!\prod_{j\ge 1} c_j(\lambda_+)!\,c_j(\lambda_-)!]$ (where $c_j(\lambda)$ counts parts of size $j$). Table~\ref{tab:compression_scaling} shows that at $(n,M) = (4,8)$, $S_M$-canonical reduction shrinks the $1.186 \times 10^{10}$ entries of the dense superoperator down to $129{,}085$ numbers (a $91{,}871\times$ reduction; $127{,}587$ under $S_M \times \mathbb{Z}_2$), while Fig.~\ref{fig:global_inverse_matrix} illustrates the block-diagonal superselection anatomy for $(n,M) = (3,4)$.

\subsection{Co-Propagating Spectator References and Lower-Order Coherence Exclusion}
\label{subsec:phase_references_n}

The spectator bijection~\eqref{eq:spectator_bijection} generalizes the internal optical phase-reference mechanism from $n=2$ to arbitrary photon number $n$. At the detector plane, Fock projection $\ket{\kappa}\bra{\kappa}$ commutes with $U_{\vec{\theta}}$ and erases all optical phases; phase information survives only because the interferometer $U$ interferes input modes prior to detection and back-projection $V(U)^\dagger \ket{\kappa}\bra{\kappa} V(U)$ restores the spatial phase charge $\vec{\Delta}$.

Whenever $r_\Delta < n$, ket and bra share $n - r_\Delta \ge 1$ spectator photons occupying $\vec{s} = \min(\vec{\alpha},\vec{\beta})$, which co-propagate through the same random interferometer $U$ as the $r_\Delta$ transitioning photons and serve as an internal multiphoton local oscillator. Crucially, the binomial contraction $C_r(\vec{\mu},\vec{\nu};\vec{\alpha},\vec{\beta})$ in Eq.~\eqref{eq:S0_fock_elements} vanishes identically for all $r < r_\Delta$, because the feasibility condition $\vec{\Delta}_+ \le \vec{u}$ requires $|\vec{u}| \ge |\vec{\Delta}_+| = r_\Delta$. Equivalently, applying any $r$-photon partial trace $\Phi_r$ with $r < r_\Delta$ annihilates every operator in $\mathcal{L}_{\vec{\Delta}}$ ($\Phi_r(\ket{\alpha}\bra{\beta}) = 0$ for all $r < r_\Delta$), because annihilating $n - r > n - r_\Delta$ shared modes cannot bridge the $r_\Delta$ mismatched photons between $\ket{\alpha}$ and $\ket{\beta}$. By Eq.~\eqref{eq:Qr_triangular} and Theorem~\ref{thm:main_superoperators}(1), $\Pi_k(\mathcal{L}_{\vec{\Delta}}) = 0$ for all $k < r_\Delta$, yielding the exact spectral inclusion
\begin{equation}
    \mathcal{L}_{\vec{\Delta}} \subset \bigoplus_{k=r_\Delta}^n V_k.
    \label{eq:coherence_exclusion}
\end{equation}
Physically, a transition of imbalance rank $r_\Delta$ carries zero Glauber optical coherence of every order $k < r_\Delta$: $G^{(0)} = G^{(1)} = \cdots = G^{(r_\Delta - 1)} = 0$. In particular:
\begin{itemize}
    \item \textbf{Populations ($r_\Delta = 0$, $d = D_n(M)$):} $\vec{\Delta} = \vec{0}$ spans the single $D_n \times D_n$ population block, which overlaps every irrep $V_0, \dots, V_n$ and tracks photon-number redistribution.
    \item \textbf{Partially Referenced Coherences ($1 \le r_\Delta \le n-1$, $d = D_{n-r_\Delta}(M)$):} Ket and bra retain $n - r_\Delta$ shared spectator photons. At $r_\Delta = 1$, a single transitioning photon interferes against $n-1$ co-propagating reference photons inside a $D_{n-1}(M)$-dimensional block; at $r_\Delta = n-1$, a single shared spectator photon couples $M$ transitions in an $M \times M$ block regardless of $n$.
    \item \textbf{Reference-Free Multiphoton Coherences ($r_\Delta = n$, $d = 1$):} Ket and bra share zero occupied modes ($\vec{\alpha} \cap \vec{\beta} = \emptyset$), isolating every such transition in a $1 \times 1$ scalar block residing purely in the top $G^{(n)}$ subspace $V_n$. This class encompasses $n$-photon NOON coherences $\ket{n,0,\dots}\bra{0,n,\dots}$~\cite{Boto2000} and $n$-qubit dual-rail entangling coherences $\ket{1,\dots,1,0,\dots,0}\bra{0,\dots,0,1,\dots,1}$~\cite{Knill2001}.
\end{itemize}

\section{Glauber Optical Coherence Hierarchy and Swap-Symmetry Breaking}
\label{sec:exact_inversion}

\subsection{Glauber Coherence Orders \texorpdfstring{$G^{(0)}, G^{(1)}, \dots, G^{(n)}$}{G(0), G(1), ..., G(n)}}
\label{subsec:glauber_n}

Under passive $\mathcal{U}(M)$ interferometry, the operator space $\mathcal{L}(\mathcal{H}_{\text{sym}}^{(n)})$ splits into $n+1$ irreducible Glauber coherence sectors~\cite{Glauber1963} $V_0, V_1, \dots, V_n$ with total dimension $D_n(M)^2 = \sum_{k=0}^n d_k(M)$. The $k$-th sector $V_k$ is generated by normal-ordered $k$-body traceless bosonic monomials orthogonal to all $(k-1)$-body operators, with $V_0 = \mathrm{span}\{I_{D_n}\}$ ($d_0 = 1$) representing conserved total photon flux ($G^{(0)}$), $V_1 = \mathrm{span}\{a_i^\dagger a_j - \frac{\delta_{ij}}{M}\hat{n}\}$ ($d_1 = M^2 - 1$) representing single-photon first-order optical coherence ($G^{(1)}$), and $V_k$ ($2 \le k \le n$) representing irreducible $k$-photon interference ($G^{(k)}$). For $n=2$, Eq.~\eqref{eq:weyl_dim} gives $D_2^2 = 1 + (M^2 - 1) + \frac{M^2(M-1)(M+3)}{4}$, while Eq.~\eqref{eq:mu_pnr} reproduces the three two-photon PNR eigenvalues $\{1, \frac{1}{M+1}, \frac{2}{M(M+3)}\}$.

For arbitrary $n$, Eq.~\eqref{eq:mu_pnr} reveals that the PNR shadow visibility of Glauber order $G^{(k)}$ is strictly independent of the total photon number $n$ and decays asymptotically as
\begin{equation}
    \mu_k^{\mathrm{PNR}}(M) \sim \frac{k!}{M^k} \qquad (M \gg k),
    \label{eq:mu_pnr_asymptotics}
\end{equation}
confirming that $k$-body optical coherences attenuate as $\mathcal{O}(M^{-k})$ under Haar-random linear optics. By Eq.~\eqref{eq:coherence_exclusion}, an operator in $\mathcal{L}_{\vec{\Delta}}$ has support solely on $V_k$ with $k \ge r_\Delta$; consequently, $n$-photon NOON and dual-rail coherences ($r_\Delta = n$) reside strictly inside $V_n$ and suffer the full $\mathcal{O}(M^{-n})$ visibility suppression.

\subsection{Forward Palindromic Symmetry and Universal Inversion Swap-Symmetry Breaking}
\label{subsec:swap_breaking}

In the Liouville definition~\eqref{eq:S0_K_matrix_elem}, commuting the complex scalars $V^*_{\kappa\mu}(U)$ and $V^*_{\kappa\beta}(U)$ enforces an exact $\beta \leftrightarrow \mu$ swap symmetry on the forward channel for every $(n,M)$ and every $K \subseteq \mathcal{B}_n(M)$:
\begin{equation}
    \left[\mathbf{S}_n^{(0), K}\right]_{\mu\nu, \alpha\beta} = \left[\mathbf{S}_n^{(0), K}\right]_{\beta\nu, \alpha\mu}.
    \label{eq:forward_swap_sym}
\end{equation}
When expressed in the adjoint-tower basis~\eqref{eq:S0_Qr_expansion}, Eq.~\eqref{eq:forward_swap_sym} manifests as an exact palindromic symmetry of the forward coefficients (Appendix~\ref{app:spectra}), whereas inverting the coupled blocks $\mathbf{S}_{n,\vec{\Delta}}^{(0), K}$ universally shatters swap symmetry for every invertible $\mathbf{S}_n^{(0), K}$---even when the spectrum $\{\mu_k^K\}_{k=1}^n$ is degenerate, in which case the lower bound below is attained:
\begin{proposition}[Forward palindromic symmetry and universal inversion breaking]
\label{prop:swap_breaking}
For all $n \ge 1$, $M \ge 2$, and every $K \subseteq \mathcal{B}_n(M)$:
\begin{enumerate}
    \item The forward adjoint-tower coefficients obey exact palindromic symmetry:
    \begin{equation}
        \tilde{\gamma}_r^K(n,M) = \tilde{\gamma}_{n-r}^K(n,M) \qquad (0 \le r \le n).
        \label{eq:palindromic_gamma}
    \end{equation}
    \item Whenever $\mathbf{S}_n^{(0), K}$ is invertible ($\mu_k^K > 0$ for all $0 \le k \le n$), its inverse universally breaks $\beta \leftrightarrow \mu$ swap symmetry according to the exact Liouville-trace asymmetry lower bound
    \begin{equation}
    \begin{split}
        \mathrm{Tr}_L\!\left[\big(\mathbf{S}_n^{(0), K}\big)^{-1}\right] &- \mathrm{Tr}_L\!\left[\Big(\big(\mathbf{S}_n^{(0), K}\big)^{-1}\Big)^{\mathrm{swap}}\right] \\
        &\ge \frac{D_n(D_n-1)(D_n+2)}{\mu_0^K(n,M)} > 0,
    \end{split}
    \label{eq:trace_asymmetry}
    \end{equation}
    where $[T^{\mathrm{swap}}]_{\mu\nu,\alpha\beta} \equiv [T]_{\beta\nu,\alpha\mu}$ and equality holds if and only if $\mu_1^K = \cdots = \mu_n^K$ (such as $n=1$ or the accidental $(3,4)$ threshold collapse). In particular, there exists $r \in \{0, \dots, \lfloor (n-1)/2 \rfloor\}$ such that $\tilde{\beta}_r^K \neq \tilde{\beta}_{n-r}^K$.
\end{enumerate}
\end{proposition}

The physical origin of Eq.~\eqref{eq:trace_asymmetry} is transparent on the maximal-imbalance witness pair: the $r_\Delta = n$ coherence $\ket{n,0,\dots}\bra{0,n,\dots}$ occupies an isolated $1 \times 1$ block with $C_n = 1$ that inverts trivially to $\tilde{\beta}_n^K = (\mu_n^K)^{-1} > 0$, whereas its $\beta \leftrightarrow \mu$ swap partner $\ket{n,0,\dots}\bra{n,0,\dots} \leftrightarrow \ket{0,n,\dots}\bra{0,n,\dots}$ is a disjoint off-diagonal entry ($r_\Delta = 0$, $r_{\max} = 0$) inside the coupled $D_n \times D_n$ population block, inverting to $\tilde{\beta}_0^K = \sum_{k=0}^n (A^{-1})_{k,0}/\mu_k^K \neq \tilde{\beta}_n^K$.

Even more strikingly, Proposition~\ref{prop:pnr_dougall} implies that for PNR detection the disjoint population inverse coefficient $\tilde{\beta}_0^{\mathrm{PNR}}(n,M)$ vanishes identically at odd mode numbers $M \in \{3, 5, \dots, 2n-1\}$, in particular along the structural zero locus $\tilde{\beta}_0^{\mathrm{PNR}}(n, 2n-1) = 0$ ($n \ge 2$). More generally, at any odd mode count $M = 2s + 1 < 2n$ ($1 \le s \le n-1$), Eq.~\eqref{eq:pnr_zero_set} forces $\tilde{\beta}_r^{\mathrm{PNR}} = 0$ for all $0 \le r \le n - s - 1$, truncating the inverse superoperator to
\begin{equation}
    \big(\mathbf{S}_n^{(0), \mathrm{PNR}}\big)^{-1} = \sum_{r=n-s}^n \tilde{\beta}_r^{\mathrm{PNR}}(n, 2s+1) \binom{n}{r}^2 Q_r.
    \label{eq:odd_M_truncation}
\end{equation}
Thus, for $n=2$ photons in $M=3$ modes, $\tilde{\beta}_0^{\mathrm{PNR}}(2,3) = \frac{3-3}{3+1} = 0$ decouples all disjoint population pairs (e.g., $\ket{i,i}\bra{i,i} \leftrightarrow \ket{j,j}\bra{j,j}$ and $\ket{i,i}\bra{i,i} \leftrightarrow \ket{j,k}\bra{j,k}$ with $j,k \neq i$); for $n=4$ photons in $M=5$ modes, $\tilde{\beta}_0^{\mathrm{PNR}}(4,5) = \tilde{\beta}_1^{\mathrm{PNR}}(4,5) = 0$ decouples all population pairs sharing at most one photon. By contrast, direct click-threshold detection breaks this linear factorization (Table~\ref{tab:gamma_beta_catalog}) and exhibits no odd-mode structural zeros at $(3,5)$.

\subsection{Exact Adjoint-Tower Catalog for \texorpdfstring{$n = 2, 3, 4$}{n = 2, 3, 4}}
\label{subsec:catalog_n234}

\begin{table*}[htbp]
\centering
\caption{Exact factored normalized forward coefficients $\tilde{\gamma}_r^K(n,M)$ and inverse coefficients $\tilde{\beta}_r^K(n,M)$ for $n=2,3,4$ (PNR) and $n=2,3$ (direct collision-free click-threshold, THR) from Eqs.~\eqref{eq:S0_Qr_expansion}--\eqref{eq:S0inv_Qr_expansion}. Unnormalized $Q_r$ weights are $\gamma_r^K = \binom{n}{r}^2 \tilde{\gamma}_r^K$ and $\beta_r^K = \binom{n}{r}^2 \tilde{\beta}_r^K$. Here $(x)_m \equiv \prod_{j=0}^{m-1}(x+j)$ denotes the rising factorial (subscripts), while superscripts denote ordinary powers, $Q_-(M) \equiv M^2 - M + 4$, $Q_+(M) \equiv M^2 + 5M + 12$, and $P_5(M) \equiv M^5 - 11M^4 - M^3 + 131M^2 + 168M - 144$. Forward weights obey $\tilde{\gamma}_r^K = \tilde{\gamma}_{n-r}^K$, while $\tilde{\beta}_r^{\mathrm{PNR}}$ factors into linear polynomials with exact zeros at $M \in \{3,5,\dots,2(n-r)-1\}$.}
\label{tab:gamma_beta_catalog}
\renewcommand{\arraystretch}{1.55}
\begin{ruledtabular}
\begin{tabular}{cccll}
$n$ & Det. & $r$ & Forward $\tilde{\gamma}_r^K(n,M)$ & Inverse $\tilde{\beta}_r^K(n,M)$ \\
\hline
$2$ & PNR & $0$ & $\displaystyle \frac{2}{M(M+3)}$ & $\displaystyle \frac{M-3}{M+1}$ \\
$2$ & PNR & $1$ & $\displaystyle \frac{M-1}{M(M+1)(M+3)}$ & $\displaystyle -\frac{M-1}{2}$ \\
$2$ & PNR & $2$ & $\displaystyle \frac{2}{M(M+3)}$ & $\displaystyle \frac{M(M+3)}{2}$ \\
\hline
$2$ & THR & $0$ & $\displaystyle \frac{2(M^2+M+2)}{M(M+1)_3}$ & $\displaystyle \frac{(M+1)(M^3-5M^2-4M+4)}{(M-2)(M-1)(M^2+M+2)}$ \\
$2$ & THR & $1$ & $\displaystyle \frac{M^2-3M-2}{M(M+1)_3}$ & $\displaystyle -\frac{(M+1)(M+2)(M^2-3M-2)}{2(M-2)(M^2+M+2)}$ \\
$2$ & THR & $2$ & $\displaystyle \frac{2(M^2+M+2)}{M(M+1)_3}$ & $\displaystyle \frac{M(M+1)_3}{2(M^2+M+2)}$ \\
\hline
$3$ & PNR & $0$ & $\displaystyle \frac{6}{M(M+1)(M+5)}$ & $\displaystyle -\frac{(M-5)(M-3)}{(M+1)(M+3)}$ \\
$3$ & PNR & $1$ & $\displaystyle \frac{2(M-1)}{M(M+1)(M+3)(M+5)}$ & $\displaystyle \frac{(M-3)(M-1)}{3(M+3)}$ \\
$3$ & PNR & $2$ & $\displaystyle \frac{2(M-1)}{M(M+1)(M+3)(M+5)}$ & $\displaystyle -\frac{M(M-1)}{6}$ \\
$3$ & PNR & $3$ & $\displaystyle \frac{6}{M(M+1)(M+5)}$ & $\displaystyle \frac{M(M+1)(M+5)}{6}$ \\
\hline
$3$ & THR & $0$ & $\displaystyle \frac{6(M-2)Q_+(M)}{M(M+1)_5}$ & $\displaystyle -\frac{(M+1)(M+2) P_5(M)}{(M-3)(M-2)(M-1)\, Q_-(M)Q_+(M)}$ \\
$3$ & THR & $1$ & $\displaystyle \frac{2(M-4)(M-2)}{M(M+2)_4}$ & $\displaystyle \frac{(M-4)(M+1)^2(M+2)(M+3)(M^2-5M-12)}{3(M-3)(M-2)\, Q_-(M)Q_+(M)}$ \\
$3$ & THR & $2$ & $\displaystyle \frac{2(M-4)(M-2)}{M(M+2)_4}$ & $\displaystyle -\frac{M(M-4)(M+1)^2(M+2)_3}{6(M-2)Q_-(M)Q_+(M)}$ \\
$3$ & THR & $3$ & $\displaystyle \frac{6(M-2)Q_+(M)}{M(M+1)_5}$ & $\displaystyle \frac{M(M+1)_5}{6(M-2)Q_+(M)}$ \\
\hline
$4$ & PNR & $0$ & $\displaystyle \frac{24}{M(M+1)(M+2)(M+7)}$ & $\displaystyle \frac{(M-7)(M-5)(M-3)}{(M+1)(M+3)(M+5)}$ \\
$4$ & PNR & $1$ & $\displaystyle \frac{6(M-1)}{M(M+1)(M+2)(M+5)(M+7)}$ & $\displaystyle -\frac{(M-5)(M-3)(M-1)}{4(M+3)(M+5)}$ \\
$4$ & PNR & $2$ & $\displaystyle \frac{4(M-1)}{M(M+2)(M+3)(M+5)(M+7)}$ & $\displaystyle \frac{M(M-3)(M-1)}{12(M+5)}$ \\
$4$ & PNR & $3$ & $\displaystyle \frac{6(M-1)}{M(M+1)(M+2)(M+5)(M+7)}$ & $\displaystyle -\frac{M(M-1)(M+1)}{24}$ \\
$4$ & PNR & $4$ & $\displaystyle \frac{24}{M(M+1)(M+2)(M+7)}$ & $\displaystyle \frac{M(M+1)(M+2)(M+7)}{24}$ \\
\end{tabular}
\end{ruledtabular}
\end{table*}

Table~\ref{tab:gamma_beta_catalog} compiles the exact factored forward and inverse adjoint-tower weights for $n=2, 3, 4$ (PNR) and $n=2, 3$ (THR) obtained from Eqs.~\eqref{eq:S0_Qr_expansion}--\eqref{eq:S0inv_Qr_expansion}; the $n=5$ PNR expressions and the complete recovery of all 26 two-photon equivalence classes from Eq.~\eqref{eq:Cr_def} are tabulated in the Supplemental Material~\cite{SuppMatNM}. Notice how Eq.~\eqref{eq:S0inv_fock_elements} unifies the entire two-photon inverse catalog of our earlier work~\cite{Baumann2026TwoPhoton}: for $n=2$, $C_0 = 1$, $C_1 = [\mathbf{N}\mathbf{N}^\top]_{\mu\alpha} = \sum_{m=1}^M \mu_m \alpha_m$ in the Population block (where $\mathbf{N}$ is the $D_2 \times M$ occupation matrix with entries $\mathbf{N}_{\alpha m} = \alpha_m$) and $C_1 = v_a v_b$ in the Social blocks (where $\mathbf{v} \in \mathbb{R}^M$ has entries $v_a = \sqrt{2}$ on the two imbalanced modes and $v_a = 1$ on the remaining $M-2$ spectator modes), and $C_2 = \delta_{\mu\alpha}\delta_{\nu\beta}$, immediately reproducing the Bose--Mesner inverse $(\mathbf{S}_{2,\vec{0}}^{(0)})^{-1} = \tilde{\beta}_2 I_{D_2} + \tilde{\beta}_1 \mathbf{N}\mathbf{N}^\top + \tilde{\beta}_0 \mathbf{J}_{D_2} = \frac{M(M+3)}{2}I_{D_2} - \frac{M-1}{2}\mathbf{N}\mathbf{N}^\top + \frac{M-3}{M+1}\mathbf{J}_{D_2}$ (with $\mathbf{J}_{D_2}$ the $D_2 \times D_2$ all-ones matrix) and the Sherman--Morrison rank-1 Social inverse $(\mathbf{S}_{2,\mathrm{soc}}^{(0)})^{-1} = \frac{M(M+3)}{2}I_M - \frac{M-1}{2}\mathbf{v}\mathbf{v}^\top$. For $n \ge 3$, where the Population block leaves the rank-3 Bose--Mesner algebra, Eq.~\eqref{eq:S0inv_fock_elements} provides every matrix element across all $n+1$ superselection ranks directly in closed rational form.

\section{Coherent Interferometer Crosstalk as Bosonic Mode-Hopping Diffusion}
\label{sec:coherent_noise}

\subsection{Gaussian Unitary Ensemble Perturbation Model on \texorpdfstring{$\mathcal{H}_{\text{sym}}^{(n)}$}{H\_sym\^(n)}}
\label{subsec:gue_model_n}

In integrated multiport interferometers~\cite{Reck1994,Clements2016,HardwareHorizon2026}, thermo-optic phase crosstalk, directional-coupler splitting errors, and quasistatic calibration drift perturb the physically implemented single-particle unitary $\tilde{U}$ away from the target unitary $U$ assumed in classical post-processing. We model this coherent circuit noise as a multiplicative unitary error
\begin{equation}
    \tilde{U} = U \exp(i\sigma H),
    \label{eq:perturbed_single_U_n}
\end{equation}
where $\sigma \ll 1$ is a dimensionless error amplitude and $H = H^\dagger \sim \mathrm{GUE}(M)$ is drawn from the Gaussian Unitary Ensemble with zero mean and unit variance:
\begin{equation}
\begin{split}
    \mathbb{E}_H[H_{pq}] &= 0, \qquad \mathbb{E}_H[H_{ab} H_{cd}] = \delta_{ad}\delta_{bc}, \\
    \mathbb{E}_H[(H^2)_{ab}] &= M\delta_{ab}.
\end{split}
\label{eq:gue_moments_n}
\end{equation}
Because $V: \mathcal{U}(M) \to \mathcal{U}(D_n)$ is a Lie group homomorphism, $\tilde{U} = U e^{i\sigma H}$ induces the exact $n$-photon unitary
\begin{equation}
\begin{split}
    \tilde{V} &= V(U e^{i\sigma H}) = V(U) \exp(i\sigma \mathcal{H}), \\
    \mathcal{H} &\equiv \sum_{p,q=1}^M H_{pq}\, a_p^\dagger a_q,
\end{split}
\label{eq:tilde_V_exact_n}
\end{equation}
where $\mathcal{H} = \mathcal{H}^\dagger$ is the second-quantized crosstalk generator on $\mathcal{H}_{\text{sym}}^{(n)}$.

Tracking a single experimental shot through the noisy interferometer shows that the physical pre-detection state is $\tilde{V}\rho \tilde{V}^\dagger = V(U)(e^{i\sigma\mathcal{H}}\rho e^{-i\sigma\mathcal{H}})V(U)^\dagger$, while classical post-processing applies the ideal inverse $V(U)^\dagger \ket{\kappa}\bra{\kappa} V(U)$. Averaging over Haar-random settings $U$ and detector outcomes $\kappa \in K$ at fixed error realization $H$ applies the ideal forward superoperator $\mathbf{S}_n^{(0), K}$ to the rotated state $e^{i\sigma\mathcal{H}}\rho e^{-i\sigma\mathcal{H}}$. Averaging subsequently over $H \sim \mathrm{GUE}(M)$ factorizes the noisy shadow superoperator $\tilde{\mathbf{S}}_n^K(\sigma)$ exactly for all $\sigma$, $n$, $M$, and $K$:
\begin{equation}
\begin{split}
    \tilde{\mathbf{S}}_n^K(\sigma) &= \mathbf{S}_n^{(0), K} \circ \mathcal{E}_\sigma, \\
    \mathcal{E}_\sigma(\rho) &\equiv \mathbb{E}_{H \sim \mathrm{GUE}(M)} \!\left[ e^{i\sigma\mathcal{H}} \rho \, e^{-i\sigma\mathcal{H}} \right].
\end{split}
\label{eq:noisy_channel_factorization}
\end{equation}
Consequently, applying the uncalibrated ideal inverse $(\mathbf{S}_n^{(0), K})^{-1}$ to the noisy shadow signal yields the biased raw estimator $\mathbb{E}[\hat{\rho}_{\mathrm{raw}}] = \mathcal{E}_\sigma(\rho)$. The factorization~\eqref{eq:noisy_channel_factorization} assumes that the error realization $H$ is statistically independent of the programmed setting $U$ and is redrawn independently from shot to shot (or from setting to setting), exactly as in the simulation protocol of Sec.~\ref{sec:numerical_verification}; $H$ is ``static'' only in the sense of being frozen during each individual shot. If instead a single realization $H$ were frozen across the entire data set, the same Haar average would give $\mathbb{E}[\hat{\rho}_{\mathrm{raw}}] = e^{i\sigma\mathcal{H}}\rho\, e^{-i\sigma\mathcal{H}} = \rho + i\sigma[\mathcal{H}, \rho] + \mathcal{O}(\sigma^2)$, i.e., a first-order coherent bias and an $\mathcal{O}(\sigma^2)$ MSE floor; in that case the $\mathrm{GUE}(M)$ average describes the ensemble over devices or recalibration epochs rather than a single fixed device.

\subsection{All-Orders \texorpdfstring{$\mathcal{U}(M)$}{U(M)}-Equivariance and Exact \texorpdfstring{$n$}{n}-Independent GUE Spectrum}
\label{subsec:all_orders_gue}

A central structural result of this work is that $\mathcal{E}_\sigma$ preserves the exact Glauber irrep decomposition~\eqref{eq:adjoint_decomp} not merely to second order in $\sigma$, but to \emph{all orders} in $\sigma$, with eigenvalues that are strictly independent of photon number $n$:
\begin{theorem}[All-orders $\mathcal{U}(M)$-equivariance and $n$-independent GUE attenuation]
\label{thm:all_orders_gue}
For every $n \ge 1$, $M \ge 2$, and $\sigma \in \mathbb{R}$:
\begin{enumerate}
    \item The $\mathrm{GUE}(M)$-averaged noise channel $\mathcal{E}_\sigma$ commutes with $\mathrm{Ad}_{V(W)}$ for every $W \in \mathcal{U}(M)$, so Schur's lemma gives
    \begin{equation}
    \begin{split}
        \mathcal{E}_\sigma &= \sum_{k=0}^n \varepsilon_k(M; \sigma)\, \Pi_k, \\
        \tilde{\mathbf{S}}_n^K(\sigma) &= \sum_{k=0}^n \mu_k^K(n,M)\,\varepsilon_k(M; \sigma)\, \Pi_k.
    \end{split}
    \label{eq:E_sigma_spectral}
    \end{equation}
    \item Evaluating $\mathcal{E}_\sigma$ on the highest-weight operator $X_k^{(n)} = (a_1^\dagger)^k(a_M)^k|_{\mathcal{H}_{\text{sym}}^{(n)}} \in V_k$ yields the exact single-particle matrix-element representation
    \begin{equation}
        \varepsilon_k(M; \sigma) = \mathbb{E}_{H \sim \mathrm{GUE}(M)} \!\left[ \big( (e^{i\sigma H})_{11} \big)^k \big( (e^{-i\sigma H})_{MM} \big)^k \right],
        \label{eq:eps_k_exact}
    \end{equation}
    which satisfies $\varepsilon_0(M;\sigma) = 1$, is real with $|\varepsilon_k(M;\sigma)| \le 1$, is strictly positive for all sufficiently small $|\sigma|$ [by Eq.~\eqref{eq:eps_k_O4}], and depends only on $(M, k, \sigma)$---strictly independent of $n \ge k$.
    \item Expanding Eq.~\eqref{eq:eps_k_exact} via exact $\mathrm{GUE}(M)$ Wick contractions through fourth order in $\sigma$ gives
    \begin{equation}
    \begin{split}
        \varepsilon_k(M; \sigma) &= 1 - \sigma^2 \Lambda_k(M) \\
        &\quad + \sigma^4 \left[ \frac{1}{2}\Lambda_k(M)^2 - \frac{M}{12}\Lambda_k(M) \right] + \mathcal{O}(\sigma^6),
    \end{split}
    \label{eq:eps_k_O4}
    \end{equation}
    where $\Lambda_k(M) \equiv k(M + k - 1)$ are the eigenvalues of the quadratic Casimir dissipator $\mathcal{D}_n$.
\end{enumerate}
\end{theorem}

The proof is given in Appendix~\ref{app:gue_theory}. Physically, unitary invariance of the $\mathrm{GUE}(M)$ distribution ($W H W^\dagger \stackrel{d}{=} H$) forces $\mathcal{E}_\sigma$ to be diagonal in the Glauber projectors $\{\Pi_k\}$, while the algebraic homomorphism $e^{i\sigma\mathcal{H}} a_1^\dagger e^{-i\sigma\mathcal{H}} = \sum_p (e^{i\sigma H})_{p1} a_p^\dagger$ projects onto $(e^{i\sigma H})_{11}^k (e^{-i\sigma H})_{MM}^k$ inside the inner product with $X_k^{(n)}$ independently of any spectator photons. Using Mehta's $\mathrm{GUE}(M)$ eigenvalue density~\cite{Mehta2004} and probabilists' Hermite polynomials $\mathrm{He}_m$, Eq.~\eqref{eq:eps_k_exact} evaluates in closed finite form (Appendix~\ref{app:gue_theory}):
\begin{proposition}[Finite Gaussian sum, strong-noise limit, and exact $M=2$ positivity]
\label{prop:eps_gaussian_sum}
Let $\Phi_M(\mathbf{t}) \equiv \mathbb{E}_{H\sim\mathrm{GUE}(M)}[e^{i\mathbf{t}\cdot\mathbf{x}}]$ be the characteristic function of the eigenvalues $\mathbf{x}$ of $H$. For every $M \ge 2$, $k \ge 1$, and $\sigma \in \mathbb{R}$:
\begin{enumerate}
    \item Letting $n_j \equiv \pi(j) + \tau(j) - 2$,
    \begin{equation}
    \begin{split}
        \Phi_M(\mathbf{t}) &= \frac{e^{-|\mathbf{t}|^2/2}}{\prod_{j=1}^M j!}\sum_{\pi,\tau \in S_M} \mathrm{sgn}(\pi\tau)\prod_{j=1}^M i^{n_j}\,\mathrm{He}_{n_j}(t_j), \\
        \varepsilon_k(M;\sigma) &= \frac{1}{d_k(M)}\sum_{\vec{\nu}} m_k(\vec{\nu})\,\Phi_M(\sigma\vec{\nu}),
    \end{split}
    \label{eq:eps_finite_gaussian_sum}
    \end{equation}
    a finite sum over the $U(1)^M$ weights $\vec{\nu}$ of $V_k$ with multiplicity $m_k(\vec{\nu}) = \mathrm{mult}_{V_k}(\vec{\nu})$.
    \item As $|\sigma| \to \infty$, all non-zero weights vanish ($\Phi_M(\sigma\vec{\nu}) \to 0$ for $\vec{\nu}\neq\vec{0}$), yielding the exact strong-noise limit $\lim_{|\sigma|\to\infty}\varepsilon_k(M;\sigma) = \dim V_k[\vec{0}]/d_k(M) = \mu_k^{\mathrm{PNR}}(M)$, i.e., $\mathcal{E}_\infty = \mathbf{S}_n^{\mathrm{PNR}}$ (Haar-twirled dephasing in a random eigenbasis).
    \item At $M = 2$, $\varepsilon_k(2;\sigma) = \frac{1}{2k+1}\sum_{j=-k}^k (1 - 2j^2\sigma^2)e^{-j^2\sigma^2} > 0$ strictly for every $k \ge 1$ and every $\sigma \in \mathbb{R}$.
\end{enumerate}
\end{proposition}
Analytic positivity of $\varepsilon_k(M;\sigma)$ for all $\sigma$ at $M \ge 3$ remains an open mathematical question, though strict positivity holds for all sufficiently small $|\sigma|$ and in the $|\sigma| \to \infty$ limit for every $M$. Equation~\eqref{eq:eps_k_O4} also exposes the perturbative semigroup structure of a single per-shot GUE kick: in operator form,
\begin{equation}
    \mathcal{E}_\sigma = \mathcal{I} - \sigma^2 \mathcal{D}_n + \sigma^4 \left( \frac{1}{2}\mathcal{D}_n^2 - \frac{M}{12}\mathcal{D}_n \right) + \mathcal{O}(\sigma^6),
    \label{eq:E_sigma_operator_O4}
\end{equation}
and carrying the cumulant expansion to eighth order (Appendix~\ref{app:gue_theory}) yields
\begin{equation}
\begin{split}
    \log\varepsilon_k(M;\sigma) &= -\Lambda_k(M)\,\tau(\sigma) \\
    &\quad + \frac{M+6}{1440}\Lambda_k(M)^2 \sigma^8 + \mathcal{O}(\sigma^{10}), \\
    \tau(\sigma) &\equiv \sigma^2 + \frac{M}{12}\sigma^4 + \frac{M^2}{72}\sigma^6 + \frac{M^2(4M+1)}{1440}\sigma^8.
\end{split}
\label{eq:log_eps_O8}
\end{equation}
Thus, through $\mathcal{O}(\sigma^6)$ a single coherent GUE kick agrees identically with a Markovian semigroup $\exp[-\tau(\sigma)\mathcal{D}_n]$ at the renormalized effective time $\tau(\sigma) > \sigma^2$; genuine operator-level departure from a semigroup appears at $\mathcal{O}(\sigma^8)$ [and non-perturbatively via $\mathcal{E}_\infty = \mathbf{S}_n^{\mathrm{PNR}}$]. In contrast, an $L$-layer mesh with independent GUE kicks of strength $\sigma/\sqrt{L}$ per layer obeys $\mathcal{E}_{\sigma/\sqrt{L}}^{\circ L} = \sum_k \varepsilon_k(M;\sigma/\sqrt{L})^L \Pi_k \to \exp(-\sigma^2\mathcal{D}_n)$ as $L \to \infty$, confirming that the time renormalization $\tau(\sigma)-\sigma^2$ and the saturation $\mathcal{E}_\infty = \mathbf{S}_n^{\mathrm{PNR}}$ are hallmarks of a single within-shot coherent kick.

\subsection{Bosonic Mode-Hopping Dissipator and Bidiagonal Action on \texorpdfstring{$Q_r$}{Qr}}
\label{subsec:bidiagonal_dissipator}

At $\mathcal{O}(\sigma^2)$, expanding Eq.~\eqref{eq:noisy_channel_factorization} yields $\mathcal{E}_\sigma(\rho) = (\mathcal{I} - \sigma^2 \mathcal{D}_n)\rho + \mathcal{O}(\sigma^4)$, where the quadratic Casimir dissipator $\mathcal{D}_n$ takes the Gorini--Kossakowski--Sudarshan--Lindblad (GKSL)~\cite{GKS1976,Lindblad1976} mode-hopping form for arbitrary photon number $n$:
\begin{equation}
\begin{split}
    \mathcal{D}_n(\rho) &= \frac{1}{2}\sum_{p,q=1}^M \big( L_{pq}^\dagger L_{pq} \rho + \rho L_{pq}^\dagger L_{pq} - 2 L_{pq}\rho L_{pq}^\dagger \big) \\
    &= n(M + n - 1)\rho - \sum_{p,q=1}^M a_p^\dagger a_q \rho \, a_q^\dagger a_p,
\end{split}
\label{eq:Dn_GKSL}
\end{equation}
with jump operators $L_{pq} = a_p^\dagger a_q$. As in the two-photon case, every jump term $a_p^\dagger a_q \ket{\alpha}\bra{\beta} a_q^\dagger a_p$ pairs $a_p^\dagger$ on the left with $a_p$ on the right and $a_q$ on the left with $a_q^\dagger$ on the right, conserving the photon imbalance vector $\vec{\Delta}$ identically:
\begin{equation}
    \big[\mathcal{D}_n, \mathrm{Ad}_{U_{\vec{\theta}}}\big] = 0 \implies \mathcal{D}_n = \bigoplus_{\vec{\Delta}} \mathcal{D}_{n,\vec{\Delta}}.
    \label{eq:Dn_block_diagonal}
\end{equation}
Equivalently, $\mathcal{D}_n = \sum_{k=0}^n \Lambda_k(M) \Pi_k$ with $\Lambda_k(M) = k(M+k-1)$ (recovering $0, M, 2(M+1)$ at $n=2$). Notice that Eq.~\eqref{eq:Dn_GKSL} expresses $\mathcal{D}_n$ directly in terms of the top adjoint-tower operator $Q_{n-1}(\rho) = n^{-2}\sum_{p,q=1}^M E_{pq}\rho E_{qp}$ as $\mathcal{D}_n = n(M+n-1)\mathcal{I} - n^2 Q_{n-1}$.

To obtain the quadratic correction tensor $\mathbf{S}_n^{(2), K} = -\mathbf{S}_n^{(0), K} \circ \mathcal{D}_n$ in the perturbative expansion $\tilde{\mathbf{S}}_n^K(\sigma) = \mathbf{S}_n^{(0), K} + \sigma^2 \mathbf{S}_n^{(2), K} + \mathcal{O}(\sigma^4)$ for arbitrary $(n,M,K)$ without any matrix multiplication, we establish an exact bidiagonal composition law on the adjoint-tower basis (Appendix~\ref{app:gue_theory}):
\begin{proposition}[Bidiagonal Casimir action and exact quadratic correction tensor]
\label{prop:bidiagonal_S2}
For all $n \ge 1$, $M \ge 2$, and every $0 \le s \le n$:
\begin{equation}
    \mathcal{D}_n \circ Q_s = s(M + s - 1)\, Q_s - s^2\, Q_{s-1} \qquad (Q_{-1} \equiv 0).
    \label{eq:Dn_Qs_bidiagonal}
\end{equation}
Consequently, for every detector outcome set $K \subseteq \mathcal{B}_n(M)$, the quadratic noise correction superoperator $\mathbf{S}_n^{(2), K} = -\mathbf{S}_n^{(0), K} \circ \mathcal{D}_n$ expands exactly in the adjoint-tower basis as
\begin{equation}
    \mathbf{S}_n^{(2), K} = -\sum_{r=0}^n \tilde{\eta}_r^K(n,M) \binom{n}{r}^2 Q_r,
    \label{eq:S2_Qr_expansion}
\end{equation}
with exact two-term weights (setting $\tilde{\gamma}_{n+1}^K \equiv 0$)
\begin{equation}
    \tilde{\eta}_r^K(n,M) = r(M + r - 1)\,\tilde{\gamma}_r^K(n,M) - (n - r)^2\,\tilde{\gamma}_{r+1}^K(n,M),
    \label{eq:tilde_eta_relation}
\end{equation}
and Fock matrix elements $[\mathbf{S}_n^{(2), K}]_{\mu\nu,\alpha\beta} = -\delta_{\vec{\Delta}(\mu,\nu),\vec{\Delta}(\alpha,\beta)} \sum_{r=r_\Delta}^{r_{\max}(\alpha,\mu)} \tilde{\eta}_r^K C_r(\vec{\mu},\vec{\nu};\vec{\alpha},\vec{\beta})$.
\end{proposition}

Table~\ref{tab:eta_catalog} lists the exact factored quadratic noise weights $\tilde{\eta}_r^K(n,M)$ for $n=2,3,4$ (PNR) and $n=2,3$ (THR). At $n=2$, substituting $\tilde{\eta}_0^{\mathrm{PNR}} = -\frac{4(M-1)}{M(M+1)(M+3)}$, $\tilde{\eta}_1^{\mathrm{PNR}} = \frac{M^2-3M-2}{M(M+1)(M+3)}$, and $\tilde{\eta}_2^{\mathrm{PNR}} = \frac{4(M+1)}{M(M+3)}$ into Eq.~\eqref{eq:S2_Qr_expansion} reproduces all 26 entries of our two-photon $\mathbf{S}^{(2)}$ tensor catalog~\cite{Baumann2026TwoPhoton} verbatim (Supplemental Material~\cite{SuppMatNM}).

\begin{table*}[htbp]
\centering
\caption{Exact factored quadratic GUE noise weights $\tilde{\eta}_r^K(n,M)$ appearing in $\mathbf{S}_n^{(2),K} = -\sum_{r=0}^n \tilde{\eta}_r^K \binom{n}{r}^2 Q_r$ [Eq.~\eqref{eq:tilde_eta_relation}] for $n=2,3,4$ (PNR) and $n=2,3$ (direct collision-free click-threshold, THR). Unnormalized $Q_r$ weights follow from $\eta_r^K = \binom{n}{r}^2 \tilde{\eta}_r^K$.}
\label{tab:eta_catalog}
\renewcommand{\arraystretch}{1.5}
\begin{ruledtabular}
\begin{tabular}{cccl}
$n$ & Det. & $r$ & Quadratic Noise Weight $\tilde{\eta}_r^K(n,M)$ \\
\hline
$2$ & PNR & $0$ & $\displaystyle -\frac{4(M-1)}{M(M+1)(M+3)}$ \\
$2$ & PNR & $1$ & $\displaystyle \frac{M^2-3M-2}{M(M+1)(M+3)}$ \\
$2$ & PNR & $2$ & $\displaystyle \frac{4(M+1)}{M(M+3)}$ \\
\hline
$2$ & THR & $0$ & $\displaystyle -\frac{4(M^2-3M-2)}{M(M+1)(M+2)(M+3)}$ \\
$2$ & THR & $1$ & $\displaystyle \frac{M^3-5M^2-4M-4}{M(M+1)(M+2)(M+3)}$ \\
$2$ & THR & $2$ & $\displaystyle \frac{4(M^2+M+2)}{M(M+2)(M+3)}$ \\
\hline
$3$ & PNR & $0$ & $\displaystyle -\frac{18(M-1)}{M(M+1)(M+3)(M+5)}$ \\
$3$ & PNR & $1$ & $\displaystyle \frac{2(M-4)(M-1)}{M(M+1)(M+3)(M+5)}$ \\
$3$ & PNR & $2$ & $\displaystyle \frac{2(2M^2-3M-11)}{M(M+1)(M+3)(M+5)}$ \\
$3$ & PNR & $3$ & $\displaystyle \frac{18(M+2)}{M(M+1)(M+5)}$ \\
\hline
$3$ & THR & $0$ & $\displaystyle -\frac{18(M-4)(M-2)}{M(M+2)(M+3)(M+4)(M+5)}$ \\
$3$ & THR & $1$ & $\displaystyle \frac{2(M-4)^2(M-2)}{M(M+2)(M+3)(M+4)(M+5)}$ \\
$3$ & THR & $2$ & $\displaystyle \frac{2(M-2)(2M^3-7M^2-29M-44)}{M(M+1)(M+2)(M+3)(M+4)(M+5)}$ \\
$3$ & THR & $3$ & $\displaystyle \frac{18(M-2)(M^2+5M+12)}{M(M+1)(M+3)(M+4)(M+5)}$ \\
\hline
$4$ & PNR & $0$ & $\displaystyle -\frac{96(M-1)}{M(M+1)(M+2)(M+5)(M+7)}$ \\
$4$ & PNR & $1$ & $\displaystyle \frac{6(M-1)(M^2-3M-6)}{M(M+1)(M+2)(M+3)(M+5)(M+7)}$ \\
$4$ & PNR & $2$ & $\displaystyle \frac{8(M-1)(M^2-M-8)}{M(M+1)(M+2)(M+3)(M+5)(M+7)}$ \\
$4$ & PNR & $3$ & $\displaystyle \frac{6(3M^2-M-26)}{M(M+1)(M+2)(M+5)(M+7)}$ \\
$4$ & PNR & $4$ & $\displaystyle \frac{96(M+3)}{M(M+1)(M+2)(M+7)}$ \\
\end{tabular}
\end{ruledtabular}
\end{table*}

\subsection{Active Error Mitigation via One-Pass Horner Inversion}
\label{subsec:horner_mitigation}

When the effective crosstalk amplitude $\sigma$ has been calibrated experimentally (for instance, from single-photon Mach--Zehnder visibility, which decays as $\varepsilon_1(M;\sigma) \approx 1 - \sigma^2 M$), Theorems~\ref{thm:main_superoperators} and~\ref{thm:all_orders_gue} and Proposition~\ref{prop:bidiagonal_S2} enable three distinct active error-mitigation estimators on the empirical shadow signal $\hat{I}^K = N^{-1}\sum_{s=1}^N \mathbf{1}[\kappa_s \in K]\,V(U_s)^\dagger \ket{\kappa_s}\bra{\kappa_s} V(U_s)$, all executable in a \emph{single} matrix-free Horner pass along the adjoint tower $Q_r$:
\begin{enumerate}
    \item \textbf{Linear Geometric Correction ($\hat{\rho}^{(\mathrm{geom})}$):} Applying the first-order Neumann filter $(\mathcal{I} + \sigma^2\mathcal{D}_n)$ to the uncalibrated estimator $\hat{\rho}_{\mathrm{raw}} = (\mathbf{S}_n^{(0), K})^{-1}\hat{I}^K$ gives, via Proposition~\ref{prop:bidiagonal_S2},
    \begin{equation}
        \hat{\rho}^{(\mathrm{geom})} = \sum_{r=0}^n \Big( \tilde{\beta}_r^K + \sigma^2 \tilde{\xi}_r^K \Big) \binom{n}{r}^2 Q_r(\hat{I}^K),
        \label{eq:geom_horner}
    \end{equation}
    where $\tilde{\xi}_r^K \equiv r(M+r-1)\tilde{\beta}_r^K - (n-r)^2 \tilde{\beta}_{r+1}^K$ (with $\tilde{\beta}_{n+1}^K \equiv 0$). From Eq.~\eqref{eq:E_sigma_operator_O4}, its residual bias is $\mathbb{E}[\hat{\rho}^{(\mathrm{geom})}] - \rho = -\sigma^4(\frac{1}{2}\mathcal{D}_n^2 + \frac{M}{12}\mathcal{D}_n)\rho + \mathcal{O}(\sigma^6)$, suppressing the MSE floor from $\mathcal{O}(\sigma^4)$ to $\mathcal{O}(\sigma^8)$ with a prefactor governed by multi-step hopping $\mathcal{D}_n^2$.
    \item \textbf{Quadratic Operator Correction ($\hat{\rho}^{(\mathrm{op})}$):} Inverting the truncated noisy superoperator $\mathbf{S}_n^{(0), K} + \sigma^2 \mathbf{S}_n^{(2), K} = \mathbf{S}_n^{(0), K}(\mathcal{I} - \sigma^2 \mathcal{D}_n)$ inside each $\vec{\Delta}$ block sums the intra-sector Neumann series $\sum_{m=0}^\infty \sigma^{2m} \mathcal{D}_n^m$ to all orders:
    \begin{equation}
    \begin{split}
        \hat{\rho}^{(\mathrm{op})} &= \sum_{r=0}^n \tilde{\beta}_r^{K,\mathrm{op}}(\sigma) \binom{n}{r}^2 Q_r(\hat{I}^K), \\
        \tilde{\beta}_r^{K,\mathrm{op}}(\sigma) &\equiv \sum_{k=r}^n \frac{(A^{-1})_{k,r}}{\mu_k^K(1 - \sigma^2 \Lambda_k(M))},
    \end{split}
    \label{eq:op_horner}
    \end{equation}
    valid in the perturbative domain $\sigma^2 \Lambda_n(M) = \sigma^2 n(M+n-1) < 1$. Its residual expectation differs from $\hat{\rho}^{(\mathrm{geom})}$ by $\mathbb{E}[\hat{\rho}^{(\mathrm{op})} - \hat{\rho}^{(\mathrm{geom})}] = \sigma^4 \mathcal{D}_n^2(\rho) + \mathcal{O}(\sigma^6)$, leaving a bias $+\sigma^4(\frac{1}{2}\mathcal{D}_n^2 - \frac{M}{12}\mathcal{D}_n)\rho + \mathcal{O}(\sigma^6)$ that is smaller than that of $\hat{\rho}^{(\mathrm{geom})}$ as $\sigma \to 0$; at finite $\sigma$ the $\mathcal{O}(\sigma^6)$ terms can reverse this ordering (Sec.~\ref{subsec:collision_benchmark_n3}).
    \item \textbf{Exact All-Orders GUE Spectral Calibration ($\hat{\rho}^{(\mathrm{exact})}$):} Because Theorem~\ref{thm:all_orders_gue} diagonalizes the full non-perturbative noise channel $\tilde{\mathbf{S}}_n^K(\sigma)$ in the same projectors $\{\Pi_k\}$, replacing $\mu_k^K$ by $\mu_k^K \varepsilon_k(M;\sigma)$ removes \emph{all} coherent crosstalk bias to every order in $\sigma$ without the perturbative pole at $\sigma^2 \Lambda_n = 1$ (provided $\varepsilon_k(M;\sigma) \neq 0$ for $1 \le k \le n$):
    \begin{equation}
    \begin{split}
        \hat{\rho}^{(\mathrm{exact})} &= \sum_{r=0}^n \tilde{\beta}_r^{K,\mathrm{exact}}(\sigma) \binom{n}{r}^2 Q_r(\hat{I}^K), \\
        \tilde{\beta}_r^{K,\mathrm{exact}}(\sigma) &\equiv \sum_{k=r}^n \frac{(A^{-1})_{k,r}}{\mu_k^K\, \varepsilon_k(M;\sigma)}.
    \end{split}
    \label{eq:exact_gue_horner}
    \end{equation}
    Whenever $\sigma$ is moderately small ($\sigma^2 \Lambda_n \lesssim 0.3$), substituting the analytical fourth-order non-Markovian expression~\eqref{eq:eps_k_O4} for $\varepsilon_k(M;\sigma)$ eliminates the $\mathcal{O}(\sigma^4)$ bias entirely and pushes the residual error floor down to $\mathcal{O}(\sigma^{12})$ in MSE, while for larger $\sigma$ the $n$-independent scalars $\varepsilon_k(M;\sigma)$ ($1 \le k \le n$) are computed once by single-particle $\mathrm{GUE}(M)$ sampling of Eq.~\eqref{eq:eps_k_exact}. The bias removal is paid for in variance: the contribution of $V_k$ to the statistical variance of $\hat{\rho}^{(\mathrm{exact})}$ is amplified by $\varepsilon_k(M;\sigma)^{-2}$ relative to the noise-free shadow, and $\varepsilon_k(M;\sigma)$ must be known to small \emph{relative} accuracy. Because $\varepsilon_k$ can become very small at intermediate $\sigma$ (Appendix~\ref{app:gue_theory}; e.g., $\varepsilon_4(2;\sigma) \approx 3.1 \times 10^{-6}$ near $\sigma \approx 0.78$), the all-orders calibration is practical only where $\varepsilon_k(M;\sigma)$ remains of order unity.
\end{enumerate}

Crucially, all three active calibrations~\eqref{eq:geom_horner}--\eqref{eq:exact_gue_horner} merely replace the $n+1$ scalar weights $\{\tilde{\beta}_r^K\}_{r=0}^n$ entering the fused downward--upward Horner recursion $Y_r = \beta_r X_r + T_r^\dagger(Y_{r-1})$ (Supplemental Material~\cite{SuppMatNM}), adding \emph{zero} runtime overhead relative to the ideal inverse. For a dense $D_n \times D_n$ operator, let $R_n \equiv \sum_{m=0}^n D_m^2 / D_n^2 \in [\max(1, \frac{n+1}{2M-1}), 1 + \frac{n}{2M-1}]$; the Horner sweep requires $c_{\mathrm{dense}} D_n^2$ multiply-adds with $c_{\mathrm{dense}} = 2M(R_n - 1) + R_n - D_n^{-2} = \Theta(1 + \frac{n^2}{M+n})$ and $R_n D_n^2 = \Theta((1+\frac{n}{M})D_n^2)$ stored-tower memory, outperforming Casimir--Lagrange interpolation~\eqref{eq:casimir_lagrange} by $\Theta(\min(n,M))$. For a single Fock snapshot $\ket{\kappa}\bra{\kappa}$, sparsity $\mathrm{supp}(X_r) \subseteq \{\vec{u} \le \vec{\kappa}\}$ reduces the downward sweep to at most $M \Pi_\kappa$ operations (with $\Pi_\kappa \equiv \prod_{m=1}^M (\kappa_m + 1) \le 2^n$) and the upward sweep to $n D_n + \Pi_\kappa$ operations.

\paragraph*{Calibration tolerance, model-free estimation, and frozen (static) noise.}
Three operational bounds govern practical error mitigation (proofs in Appendix~\ref{app:gue_theory}):
\begin{enumerate}
    \item \emph{Mis-calibration tolerance:} If $\hat{\rho}^{(\mathrm{exact})}$ is constructed with a mis-estimated amplitude $\sigma' = \sigma + \delta\sigma$, the irrep bias is $\varepsilon_k(M;\sigma)/\varepsilon_k(M;\sigma') - 1 = 2\sigma\,\delta\sigma\,\Lambda_k(M) + \mathcal{O}(\sigma^2\delta\sigma,\sigma\delta\sigma^2)$, leaving a residual asymptotic floor
    \begin{equation}
        \mathrm{MSE}_{\mathrm{global}}^\infty(\sigma') \simeq \frac{4\sigma^2\,\delta\sigma^2\,\|\mathcal{D}_n(\rho)\|_F^2}{D_n(M)^2},
        \label{eq:miscal_floor}
    \end{equation}
    which improves upon the uncalibrated floor $\sigma^4\|\mathcal{D}_n(\rho)\|_F^2/D_n^2$ at leading order if and only if $|\delta\sigma| < \sigma/2$.
    \item \emph{Model-free calibration and randomized benchmarking:} Since the coincidence state $\rho_c = \ket{1^n,0^{M-n}}\bra{1^n,0^{M-n}}$ carries strictly positive weight $w_k(\rho_c) \equiv \|\Pi_k(\rho_c)\|_F^2 = d_k(M)\mu_k^{\mathrm{thr}}(n,M)/\binom{M}{n} > 0$ in every irrep $0 \le k \le n$ whenever $M \ge n+1$ (Proposition~\ref{prop:thr_spectrum}), $\varepsilon_k = \langle \Pi_k(\rho_c), \mathbb{E}[\hat{\rho}_{\mathrm{raw}}]\rangle / w_k(\rho_c)$ can be calibrated empirically without assuming $\sigma$ or the GUE model (assuming gate independence~\cite{Chen2021,Helsen2023,Brieger2025}). Within the GUE model, $n=1$ passive bosonic randomized benchmarking~\cite{Arienzo2025,Wilkens2024,Helsen2022,AmaroAlcala2026} determines $\varepsilon_1(M;\sigma) = 1 - M\sigma^2 + \mathcal{O}(\sigma^4)$ and fixes $\sigma$ for all $n$.
    \item \emph{Static versus per-shot noise:} While per-shot redrawn perturbations yield the $\mathcal{O}(\sigma^4)$ raw floor cancellable by Eq.~\eqref{eq:exact_gue_horner}, a frozen error generates a qualitatively larger $\mathcal{O}(\sigma^2)$ floor that averaged-channel calibration cannot remove:
\end{enumerate}
\begin{proposition}[Frozen $H$ induces an $\mathcal{O}(\sigma^2)$ floor]
\label{prop:static_noise}
If a single realization $H \sim \mathrm{GUE}(M)$ is drawn once and kept fixed across all $N$ shots (with $U_s \sim \mathrm{Haar}(\mathcal{U}(M))$ per shot), then as $N \to \infty$ the raw estimator converges to $\rho_H \equiv e^{i\sigma\mathcal{H}}\rho\,e^{-i\sigma\mathcal{H}}$, with $H$-averaged global MSE floor
\begin{equation}
\begin{split}
    \overline{\mathrm{MSE}}_\infty^{\mathrm{static}} &= \frac{2\big[\mathrm{Tr}(\rho^2) - \sum_{k=0}^n \varepsilon_k(M;\sigma)\,\|\Pi_k(\rho)\|_F^2\big]}{D_n(M)^2} \\
    &= \frac{2\sigma^2\,\mathrm{Tr}(\rho\,\mathcal{D}_n\rho)}{D_n(M)^2} + \mathcal{O}(\sigma^4),
\end{split}
\label{eq:static_floor}
\end{equation}
and the averaged-channel calibrated estimator $\hat{\rho}^{(\mathrm{exact})}$ leaves the identical leading floor $2\sigma^2\,\mathrm{Tr}(\rho\,\mathcal{D}_n\rho)/D_n(M)^2 + \mathcal{O}(\sigma^4)$.
\end{proposition}

\section{Shot-Noise versus Crosstalk Duality and Arbitrary-Photon Hong-Ou-Mandel Protection}
\label{sec:duality_catalog}

\subsection{Mean Squared Error Decomposition and Exact Shadow Variance Bounds}
\label{subsec:mse_duality_n}

To evaluate the reconstruction accuracy of an arbitrary $n$-photon density-matrix element $\rho_{\alpha\beta} = \bra{\vec{\alpha}}\rho\ket{\vec{\beta}}$ over $N$ measurement shots under coherent $\mathrm{GUE}(M)$ crosstalk $\sigma$, we decompose the Mean Squared Error (MSE) of the uncalibrated estimator $\hat{\rho}_{\mathrm{raw}, \alpha\beta}$ into its statistical shot-noise variance and squared systematic bias:
\begin{equation}
\begin{split}
    \mathrm{MSE}\big(\hat{\rho}_{\mathrm{raw},\alpha\beta}\big) &= \mathbb{E}\left[ \big| \hat{\rho}_{\mathrm{raw},\alpha\beta} - \rho_{\alpha\beta} \big|^2 \right] \\
    &= \mathrm{Var}\big(\hat{\rho}_{\mathrm{raw},\alpha\beta}\big) + \sigma^4 \big| \mathcal{D}_{n,\vec{\Delta}}(\rho)_{\alpha\beta} \big|^2 + \mathcal{O}(\sigma^6).
\end{split}
\label{eq:mse_duality_n}
\end{equation}

In the statistical term, let $\hat{o} = \mathrm{Tr}(O \hat{\rho}_s)$ be the single-shot shadow estimator for any Hermitian observable $O$ using accepted outcome set $K \subseteq \mathcal{B}_n(M)$ ($\mu_k^K > 0$). Defining $X_O \equiv (\mathbf{S}_n^{(0), K})^{-1}(O) = \sum_{k=0}^n (\mu_k^K)^{-1} \Pi_k(O)$, the exact single-shot second moment is $\mathbb{E}[\hat{o}^2] = \sum_{\kappa \in K} \mathbb{E}_U[p(\kappa\mid U)\langle\kappa|V(U)X_O V(U)^\dagger|\kappa\rangle^2]$ (Appendix~\ref{app:spectra}). Averaged over the maximally mixed state $\rho = I_{D_n}/D_n$---and identically on average over Haar-$\mathcal{U}(D_n)$-random pure states---this second moment evaluates in closed form to
\begin{equation}
    \mathbb{E}_{I/D_n}\big[\hat{o}^2\big] = \frac{s_K(O)^2}{D_n(M)}, \qquad s_K(O)^2 \equiv \sum_{k=0}^n \frac{\|\Pi_k(O)\|_F^2}{\mu_k^K(n,M)},
    \label{eq:shadow_norm_exact}
\end{equation}
and for every state $\rho$ obeys the shadow-norm bound $\mathbb{E}[\hat{o}^2] \le \|\rho\|_\infty s_K(O)^2$. Notice that for direct click-threshold detection ($M \ge n$), writing $\mu_k^{\mathrm{thr}} = \mu_0^{\mathrm{thr}}\mu_k^{\mathrm{PNR}}\eta_k(n,M)$ with $\eta_k \equiv D_n w_k^{\mathrm{thr}}/\binom{M+k-2}{k}$ and $\eta_1 = \frac{(M-n)(M+1)}{(M-1)(M+n)}$ yields the threshold-to-PNR variance ratio $1/\mu_k^{\mathrm{thr}} = 1/(\mu_0^{\mathrm{thr}}\mu_k^{\mathrm{PNR}}\eta_k)$, which diverges both near $M = n^+$ (via $\eta_1^{-1}$) and outside $M = \Omega(n^2)$ (via $1/\mu_0^{\mathrm{thr}} = \exp(\Theta(n^2/M))$).

Specializing Eq.~\eqref{eq:shadow_norm_exact} to the observable $O_{\alpha\beta}$ extracting matrix element $\rho_{\alpha\beta}$ (namely $O_{\alpha\alpha} = \ket{\alpha}\bra{\alpha}$ for populations and $\frac{1}{2}(\ket{\alpha}\bra{\beta} + \ket{\beta}\bra{\alpha})$ or $\frac{i}{2}(\ket{\alpha}\bra{\beta} - \ket{\beta}\bra{\alpha})$ for off-diagonal coherences, whose two real quadratures sum identically to $\mathbb{E}[|\hat{\rho}_{s,\alpha\beta}|^2]$) yields the exact noise-free single-shot second-moment prefactor $f^K(\vec{\alpha},\vec{\beta}; M) \equiv \mathbb{E}_{I/D_n}[|\hat{\rho}_{s,\alpha\beta}|^2] = \mathbb{E}_{\psi\sim\mathrm{Haar}}[|\hat{\rho}_{s,\alpha\beta}|^2]$ (with $\hat{\rho}_s$ the single-shot shadow estimator from Sec.~\ref{subsec:pnr_and_threshold}):
\begin{equation}
\begin{split}
    f^K(\vec{\alpha}, \vec{\beta}; M) &= \frac{1}{D_n(M)} \left[ \big(\mathbf{S}_{n,\vec{\Delta}(\alpha,\beta)}^{(0), K}\big)^{-1} \right]_{\alpha\beta, \alpha\beta} \\
    &= \frac{1}{D_n(M)} \sum_{r=r_\Delta}^n \tilde{\beta}_r^K(n,M)\, C_r(\vec{\alpha}, \vec{\beta}; \vec{\alpha}, \vec{\beta}),
\end{split}
\label{eq:variance_prefactor_n}
\end{equation}
which equals the $I_{D_n}/D_n$ variance prefactor up to the diagonal mean subtraction $N\,\mathrm{Var}_{I/D_n}(\hat{\rho}_{\mathrm{raw},\alpha\beta}) = f^K(\vec{\alpha},\vec{\beta};M) - \delta_{\alpha\beta}/D_n(M)^2$ (and $-(1+\delta_{\alpha\beta})/[D_n(D_n+1)]$ when averaged over Haar-random pure states). Summing over all $D_n^2$ entries defines the global second-moment baseline (retaining the trace contribution $1/\mu_0^K$):
\begin{equation}
\begin{split}
    \overline{f}^K(n,M) &\equiv \frac{1}{D_n(M)^2} \sum_{\alpha,\beta=1}^{D_n} f^K(\vec{\alpha}, \vec{\beta}; M) \\
    &= \frac{1}{D_n(M)^3} \sum_{k=0}^n \frac{d_k(M)}{\mu_k^K(n,M)}.
\end{split}
\label{eq:f_bar_global}
\end{equation}
For PNR detection ($\mu_0^{\mathrm{PNR}} = 1$), Eq.~\eqref{eq:f_bar_global} evaluates to $\overline{f}^{\mathrm{PNR}}(2,4) = \frac{313}{250} = 1.2520$, $\overline{f}^{\mathrm{PNR}}(3,4) = \frac{2563}{2000} = 1.2815$, $\overline{f}^{\mathrm{PNR}}(3,5) = \frac{221}{175} \approx 1.2629$, $\overline{f}^{\mathrm{PNR}}(3,6) = \frac{27337}{21952} \approx 1.2453$, and $\overline{f}^{\mathrm{PNR}}(4,5) = \frac{449}{350} \approx 1.2829$. By contrast, direct collision-free threshold detection pays the post-selection penalty: $\overline{f}^{\mathrm{THR}}(2,4) = \frac{302}{165} \approx 1.8303$, $\overline{f}^{\mathrm{THR}}(3,4) = \frac{419}{80} = 5.2375$, $\overline{f}^{\mathrm{THR}}(3,5) = \frac{39941}{10850} \approx 3.6812$, and $\overline{f}^{\mathrm{THR}}(4,5) = \frac{513017}{35850} \approx 14.3101$.

\subsection{Exact Arbitrary-\texorpdfstring{$(n,M)$}{(n,M)} Casimir Crosstalk Plateau and Overlap Duality Theorem}
\label{subsec:duality_theorem}

To characterize the coherent crosstalk floor of every transition geometry $\ket{\vec{\alpha}}\bra{\vec{\beta}}$ in closed form for arbitrary $(n,M)$, we compute the exact squared Hilbert--Schmidt norm of the Casimir dissipator $\Pi(\vec{\alpha},\vec{\beta}; \sigma, M) \equiv \sigma^4 \|\mathcal{D}_n(\ket{\vec{\alpha}}\bra{\vec{\beta}})\|_F^2$, which equals the row Euclidean norm squared of the bias transfer matrix $\mathbf{W}_{\vec{\Delta}} = -\mathcal{D}_{n,\vec{\Delta}}$ and therefore bounds the asymptotic $N \to \infty$ saturation floor within sector $\vec{\Delta}$ via Cauchy--Schwarz. Remarkably, this plateau depends on the occupation vectors $(\vec{\alpha}, \vec{\beta})$ solely through two mode-overlap invariants:
\begin{equation}
\begin{split}
    I_{11}(\vec{\alpha}, \vec{\beta}) &\equiv \sum_{m=1}^M \alpha_m \beta_m, \\
    J(\vec{\alpha}, \vec{\beta}) &\equiv \sum_{m=1}^M \alpha_m \beta_m (\alpha_m \beta_m + \alpha_m + \beta_m).
\end{split}
\label{eq:overlap_invariants}
\end{equation}
Evaluating the bosonic mode-hopping norm in Appendix~\ref{app:duality_proofs} proves:
\begin{theorem}[Arbitrary-$(n,M)$ Casimir crosstalk plateau and Overlap Duality]
\label{thm:overlap_duality}
For all $n \ge 1$, $M \ge 2$, and every Fock transition $\ket{\vec{\alpha}}\bra{\vec{\beta}}$:
\begin{enumerate}
    \item The exact $\mathcal{O}(\sigma^4)$ coherent-crosstalk bias plateau is
    \begin{equation}
    \begin{split}
        \frac{\Pi(\vec{\alpha},\vec{\beta}; \sigma, M)}{\sigma^4} &= n^2 (M + n - 1)^2 + 2 I_{11}^2 - J(\vec{\alpha}, \vec{\beta}) \\
        &\quad - \big[(2n - 1)(M - 1) + 2n(n - 1)\big] I_{11}.
    \end{split}
    \label{eq:plateau_arbitrary_n}
    \end{equation}
    \item In the PNR second-moment prefactor $D_n f^{\mathrm{PNR}}(\vec{\alpha},\vec{\beta}; M) = \sum_{r=r_\Delta}^n \tilde{\beta}_r^{\mathrm{PNR}}(n,M)\, C_r(\vec{\alpha},\vec{\beta};\vec{\alpha},\vec{\beta})$, the top three diagonal binomial overlap contractions ($r = n, n-1, n-2$) are governed identically by the same two invariants:
    \begin{align}
        C_n(\vec{\alpha},\vec{\beta};\vec{\alpha},\vec{\beta}) &= 1, \label{eq:Cn_id} \\
        C_{n-1}(\vec{\alpha},\vec{\beta};\vec{\alpha},\vec{\beta}) &= I_{11}, \label{eq:Cn1_id} \\
        C_{n-2}(\vec{\alpha},\vec{\beta};\vec{\alpha},\vec{\beta}) &= \frac{1}{2} I_{11}^2 + \frac{1}{4} I_{11} - \frac{1}{4} J(\vec{\alpha}, \vec{\beta}) \quad (n \ge 2). \label{eq:Cn2_id}
    \end{align}
\end{enumerate}
\end{theorem}

Theorem~\ref{thm:overlap_duality} reveals the exact microscopic origin of the shot-noise versus crosstalk duality across arbitrary photon numbers $n$. In the large-mode regime $M \gg n$, $\tilde{\beta}_n^{\mathrm{PNR}} \sim M^n/n!$, $\tilde{\beta}_{n-1}^{\mathrm{PNR}} \sim -M^{n-1}/n!$, and $\tilde{\beta}_{n-2}^{\mathrm{PNR}} \sim 2M^{n-2}/n!$, so expanding $D_n f^{\mathrm{PNR}}/\tilde{\beta}_n^{\mathrm{PNR}} = 1 - I_{11}/M + \mathcal{O}(M^{-2})$ in powers of $1/M$ orders transitions hierarchically by $I_{11}$ first (the $1/M$ correction) and then by $J$ (whose leading contribution is $-J/(2M^2)$), with the same (negative) signs as the leading $I_{11}$ and $J$ terms of $\Pi(\vec{\alpha},\vec{\beta};\sigma, M)$: increasing the ket--bra mode overlap $I_{11}$ or concentrating photons into fewer shared modes (increasing $J$) lowers \emph{both} the statistical second-moment prefactor $f^{\mathrm{PNR}}$ and the coherent-crosstalk plateau $\Pi$. At $n=2$, Eq.~\eqref{eq:plateau_arbitrary_n} reproduces all five two-photon Quantum Memory Families instantaneously: $(I_{11}, J) = (4, 32)$ gives $4M(M-1)\sigma^4$ (Family 1, $\ket{i,i}\bra{i,i}$); $(2, 10)$ gives $2M(2M+1)\sigma^4$ (Family 2, $\ket{i,i}\bra{i,j}$); $(2, 6)$ gives $2(2M^2+M+2)\sigma^4$ (Family 3, $\ket{i,j}\bra{i,j}$); $(1, 3)$ gives $(4M^2+5M+2)\sigma^4$ (Family 4, $\ket{i,k}\bra{j,k}$); and $(0, 0)$ gives $4(M+1)^2\sigma^4$ (Family 5, all $r_\Delta = 2$ disjoint transitions).

\subsection{Arbitrary-\texorpdfstring{$n$}{n} Hong-Ou-Mandel Protection: Universal \texorpdfstring{$4\sigma^4$}{4 sigma\^4} Gap and Macroscopic \texorpdfstring{$\mathcal{O}(M)$}{O(M)} Advantage}
\label{subsec:hom_arbitrary_n}

Equation~\eqref{eq:plateau_arbitrary_n} immediately generalizes the Hong--Ou--Mandel protection of off-diagonal quantum coherences over diagonal coincidence populations to every photon number $n \ge 2$ via two distinct mechanisms:
\begin{enumerate}
    \item \textbf{Universal Equal-Overlap $4\sigma^4$ Reversal ($n \ge 2$):} Compare the fully unbunched $n$-mode coincidence population $\ket{1^n, 0^{M-n}}\bra{1^n, 0^{M-n}}$ ($r_\Delta = 0$, $I_{11} = n$, $J = 3n$) against the minimally bunched $r_\Delta = 1$ coherence $\ket{2, 1^{n-2}, 0^{M-n+1}}\bra{1^n, 0^{M-n}}$ ($I_{11} = n$, $J = 3n + 4$). Because both share the exact same bilinear overlap $I_{11} = n$ while bosonic bunching increases $J$ by $4$, Eq.~\eqref{eq:plateau_arbitrary_n} guarantees a universal $n$- and $M$-independent crosstalk reduction:
    \begin{equation}
    \begin{split}
        \Pi(\ket{1^n}\bra{1^n}) &- \Pi(\ket{2,1^{n-2},0}\bra{1^n}) \\
        &= 4\sigma^4 > 0 \qquad (\forall\, n \ge 2,\, M \ge n),
    \end{split}
    \label{eq:hom_4sigma4_gap}
    \end{equation}
    while for all $n \ge 2$ and $M \ge \max(4, n)$ the bunched coherence simultaneously has strictly lower statistical second moment and variance. Indeed, defining the $D_n$-scaled gap $G(n,M) \equiv D_n(M)[f^{\mathrm{PNR}}(\ket{1^n}\bra{1^n}) - f^{\mathrm{PNR}}(\ket{2,1^{n-2},0}\bra{1^n})] = \sum_{r=0}^{n-2} \tilde{\beta}_r^{\mathrm{PNR}}(n,M)\binom{n-2}{r}$, we prove in Appendix~\ref{app:duality_proofs} that $G(2,3) = G(3,3) = 0$ (and formally $G(n,3) = 0$ for $n \ge 4$, where the $n$-mode coincidence state requires $M \ge n$; at $M=2$, $n=2$ gives $D_2 f^{\mathrm{PNR}}$ gap $-1/3$, i.e., $f^{\mathrm{PNR}}$ gap $-1/9$), and that for every $n \ge 2$ and $M \ge \max(4, n)$, $G(n,M) > \frac{1}{12}\tilde{\beta}_{n-2}^{\mathrm{PNR}}(n,M) > 0$ and $G(n,M) > 1/D_n(M)$, so the net $I_{D_n}/D_n$ variance gap $f^{\mathrm{PNR}}(\ket{1^n}\bra{1^n}) - D_n^{-2} - f^{\mathrm{PNR}}(\ket{2,1^{n-2},0}\bra{1^n})$ is also strictly positive everywhere except $(n,M) \in \{(2,2),(2,3),(3,3)\}$. At leading order in $1/M$, $G(n,M) \sim \tilde{\beta}_{n-2}^{\mathrm{PNR}} \sim 2M^{n-2}/n!$, generated by the $-\frac{1}{4}J$ term in Eq.~\eqref{eq:Cn2_id}; the lower contractions $C_r$ ($r \le n-3$) and the population-only $r=0$ term modify the exact polynomial, yielding $G(2,M) = \frac{M-3}{M+1}$ and $G(3,M) = \frac{(M-3)(M^2-3M+14)}{3(M+1)(M+3)}$.
    \item \textbf{Macroscopic $\mathcal{O}(M)$ Crosstalk Protection ($n \ge 3$):} For $n \ge 3$, bosonic bunching can also increase the bilinear overlap $I_{11}$ of an off-diagonal coherence strictly above $n$. Specifically, the maximally bunched $r_\Delta = 1$ coherence $\ket{n,0,\dots}\bra{n-1,1,0,\dots}$ carries $I_{11} = n(n-1)$ versus $I_{11} = n$ for the coincidence population $\ket{1^n}\bra{1^n}$, generating an $\mathcal{O}(M)$ crosstalk advantage:
    \begin{equation}
    \begin{split}
        \Pi(\ket{1^n}\bra{1^n}) &- \Pi(\ket{n,0}\bra{n-1,1}) \\
        &= \big[n(n-2)(2n-1)M + \mathcal{O}(1)\big]\sigma^4,
    \end{split}
    \label{eq:hom_macroscopic_gap}
    \end{equation}
    which equals $(15M + 24)\sigma^4$ at $n=3$ (reducing the plateau by $114\sigma^4$ at $M=6$, from $474\sigma^4$ for $\ket{1,1,1}\bra{1,1,1}$ down to $360\sigma^4$ for $\ket{3,0}\bra{2,1}$). Indeed, even doubly imbalanced coherences ($r_\Delta = 2$) such as $\ket{3,0,0}\bra{1,1,1}$ ($I_{11} = 3$, $J = 21$) beat the unbunched coincidence population $\ket{1,1,1}\bra{1,1,1}$ ($I_{11} = 3$, $J = 9$) by $12\sigma^4$ in crosstalk and achieve lower PNR second moment and variance.
\end{enumerate}

Beyond pairwise comparisons with $\ket{1^n}\bra{1^n}$, Theorem~\ref{thm:overlap_duality} yields an exact classification of global extremizers, general-$n$ dominance over the coincidence population $\mathrm{ref} \equiv \ket{1^n,0^{M-n}}\bra{1^n,0^{M-n}}$, and the asymptotic scaling of the protected fraction as $M \to \infty$ (proofs in Appendix~\ref{app:duality_proofs}):
\begin{proposition}[Exact plateau extremizers, dominance threshold $I_{11} \ge n$, and large-$M$ dilution]
\label{prop:dominance_dilution}
Let $\mathrm{ref} \equiv \ket{1^n,0^{M-n}}\bra{1^n,0^{M-n}}$, $g_2(\vec{\alpha},\vec{\beta}) \equiv C_{n-2}(\vec{\alpha},\vec{\beta};\vec{\alpha},\vec{\beta}) = \frac{1}{2}I_{11}^2 + \frac{1}{4}I_{11} - \frac{1}{4}J$, and let $\mathrm{Dom}_n(M)$ denote the set of $S_M$-orbits (topologies) $T$ obeying both $f_T^{\mathrm{PNR}} < f_{\mathrm{ref}}^{\mathrm{PNR}}$ and $\Pi_T < \Pi_{\mathrm{ref}}$. For all $n \ge 2$ and $M \ge 2$:
\begin{enumerate}
    \item \emph{Exact plateau extremizers:} Over all Fock transitions $\ket{\vec{\alpha}}\bra{\vec{\beta}}$, $\Pi/\sigma^4 \le \Lambda_n(M)^2$ (equality iff $I_{11}=0$) and $\Pi/\sigma^4 \ge n^2 M(M-1)$ (uniquely at $\ket{n\vec{e}_p}\bra{n\vec{e}_p}$). Over coherences ($\vec{\alpha} \neq \vec{\beta}$), $\Pi/\sigma^4 \ge nM(nM+n-1)$ whenever $M \ge (n-2)(n+1)/(2n-1)$, attained uniquely at $\{\ket{n\vec{e}_p},\ket{(n-1)\vec{e}_p+\vec{e}_q}\}$ when the inequality is strict.
    \item \emph{Plateau and asymptotic variance dominance ($M \ge n$):} For every topology $T$,
    \begin{equation}
    \begin{split}
        \frac{\Pi_T - \Pi_{\mathrm{ref}}}{\sigma^4} &= -\big[(2n-1)M + 2(n-1)^2\big](I_{11,T} - n) \\
        &\quad + 4\left[g_{2,T} - \binom{n}{2}\right],
    \end{split}
    \label{eq:dom_plateau_diff}
    \end{equation}
    so $\Pi_T < \Pi_{\mathrm{ref}}$ at leading order in $\sigma$ \emph{if and only if} $I_{11,T} \ge n$ and $T \neq \mathrm{ref}$ (with an $M$-independent gap $\ge 4\sigma^4$ when $I_{11,T} = n$). No topology with $I_{11,T} < n$ dominates $\mathrm{ref}$ at any $M$, while for every $n$ there exists $M_0(n)$ such that $\mathrm{Dom}_n(M) = \{T : I_{11,T} \ge n\} \setminus \{\mathrm{ref}\}$ for all $M \ge M_0(n)$ (and $M_0(n) = \max(n,4)$ for $n=2,3$ by Theorem~\ref{thm:overlap_duality} and Table~\ref{tab:n3_families}).
    \item \emph{Large-$M$ power-law dilution:} For $M \ge M_0(n)$, the weighted fraction $F_n(M) \equiv D_n(M)^{-2}\sum_{T \in \mathrm{Dom}_n(M)} \mathrm{mult}_T(M)$ of all matrix units dominating $\mathrm{ref}$ decays as
    \begin{equation}
        F_n(M) \simeq \mathcal{C}_n\, M^{-p_n}, \qquad p_n = \lceil 2\sqrt{n}\,\rceil - 1,
        \label{eq:large_M_dilution}
    \end{equation}
    where $\mathcal{C}_n = (n!)^2\sum_\kappa [(n-\sum a)!(n-\sum b)!\prod_c m_c(\kappa)!]^{-1}$ sums over ordered shared cores $\kappa = \{(a_i,b_i)\}$ ($\kappa \neq \{(1,1)^n\}$) with $I_{11} \ge n$ and minimal mode cost $\sum_i(a_i+b_i-1) = p_n$, yielding $(p_n,\mathcal{C}_n) = (2,8),(3,144),(3,144),(4,6000),(4,7200)$ for $n=2,\dots,6$, while the dominance ratio per coincidence population scales as $\mathcal{R}_n(M) \equiv \binom{M}{n}^{-1}\sum_{T\in\mathrm{Dom}_n(M)}\mathrm{mult}_T(M) \simeq (\mathcal{C}_n/n!)M^{n-p_n}$ ($4, 24, 6M, 50M, 10M^2$ for $n=2,\dots,6$). Concurrently, the \emph{relative} advantages of the optimal coherence $\ket{n,0}\bra{n-1,1}$ decay as $(f_{\mathrm{ref}}^{\mathrm{PNR}}-f_*^{\mathrm{PNR}})/f_{\mathrm{ref}}^{\mathrm{PNR}} \simeq n(n-2)/M$ and $(\Pi_{\mathrm{ref}}-\Pi_*)/\Pi_{\mathrm{ref}} \simeq (2n-1)(n-2)/(nM)$ for $n \ge 3$ (and $2/M^2$, $1/M^2$ for $n=2$), because $\Pi_{\mathrm{ref}} \propto M^2$.
\end{enumerate}
\end{proposition}
Thus, bosonic bunching protects an $\mathcal{O}(M^{n-p_n})$ multiple of the coincidence population entries, even though those protected entries occupy a vanishing fraction $\mathcal{O}(M^{-p_n})$ of the full $D_n^2$-dimensional Liouville space at large $M$.

\subsection{Complete Three-Photon Quantum Memory Catalog (12 Families)}
\label{subsec:n3_catalog}

\begin{table*}[tbp]
\centering
\caption{Complete catalog of the 12 universal three-photon Quantum Memory Families ($n=3$), collapsing all 21 $S_M \times \mathbb{Z}_2$ transition topologies across $D_3(M)^2$ density-matrix elements. Closed-form statistical PNR second-moment prefactors $f^{\mathrm{PNR}}(M)$ [Eq.~\eqref{eq:variance_prefactor_n}, evaluated at $M=6$, $D_3(6)=56$; matching $N\,\mathrm{Var}_{I/D_3}$ identically for coherences and up to $-D_3^{-2} \approx -3.19 \times 10^{-4}$ at $M=6$ for populations], direct collision-free threshold prefactors $f^{\mathrm{THR}}(6)$, and $\mathcal{O}(\sigma^4)$ Casimir bias plateau bounds $\Pi(\sigma, M)$ [Eq.~\eqref{eq:plateau_arbitrary_n}] are listed. Under PNR detection, Families 2, 4, 5, 6, and 7 (all off-diagonal coherences with $r_\Delta \in \{1,2\}$) strictly dominate the unbunched coincidence population $\ket{1,1,1}\bra{1,1,1}$ (Family 8) in shot-noise second moment, $I_{D_3}/D_3$ variance, and coherent crosstalk; under THR detection at $M=6$, Families 6 and 7 ($I_{11}=3$) lose variance dominance ($f^{\mathrm{THR}}(6) > 2.8000$).}
\label{tab:n3_families}
\scriptsize
\setlength{\tabcolsep}{2.5pt}
\renewcommand{\arraystretch}{1.5}
\resizebox{\textwidth}{!}{%
\begin{tabular}{llccccc}
\hline\hline
Fam & Representative Orbit $\ket{\vec{\alpha}}\bra{\vec{\beta}}$ & $r_\Delta$ & Multiplicity & PNR Second Moment $f^{\mathrm{PNR}}(M)$ ($M=6$) & $f^{\mathrm{THR}}(6)$ & Plateau $\Pi/\sigma^4$ ($M=6$) \\
\hline
\textbf{1} & $\ket{3}\bra{3}$ & $0$ & $M$ & $\displaystyle \frac{M^5+M^4+23M^3-13M^2+72M-36}{6(M+1)(M+3)D_3}$ ($0.6599$) & $2.0398$ & $9M(M-1)$ ($270$) \\
\textbf{2} & $\ket{3,0}\bra{2,1}$ & $1$ & $2M(M-1)$ & $\displaystyle \frac{M^4+3M^3+17M^2+9M+18}{6(M+3)D_3}$ ($0.8690$) & $2.4367$ & $3M(3M+2)$ ($360$) \\
\textbf{3} & $\ket{2,1}\bra{2,1}$ & $0$ & $M(M-1)$ & $\displaystyle \frac{M^5+5M^4+27M^3+7M^2+68M-60}{6(M+1)(M+3)D_3}$ ($0.9773$) & $2.5466$ & $9M^2+11M+16$ ($406$) \\
\textbf{4} & $\ket{2,1,0}\bra{2,0,1}$ & $1$ & $M(M-1)(M-2)$ & $\displaystyle \frac{(M+1)(M^3+4M^2+13M+6)}{6(M+3)D_3}$ ($1.0278$) & $2.6900$ & $9M^2+16M+8$ ($428$) \\
\textbf{5} & $\ket{2,1}\bra{1,2}$ & $1$ & $M(M-1)$ & $\displaystyle \frac{M^4+5M^3+23M^2-5M+24}{6(M+3)D_3}$ ($1.0575$) & $2.6663$ & $9M^2+16M+20$ ($440$) \\
\textbf{6} & $\ket{3,0,0}\bra{1,1,1}$ (2 orb.) & $2$ & $M^2(M-1)$ & $\displaystyle \frac{M(M^2+3M+8)}{6 D_3}$ ($1.1071$) & $2.8167$ & $3(M+1)(3M+4)$ ($462$) \\
\textbf{7} & $\ket{2,1,0}\bra{1,1,1}$ & $1$ & $2M(M-1)(M-2)$ & $\displaystyle \frac{M^4+6M^3+21M^2+8M+12}{6(M+3)D_3}$ ($1.1270$) & $2.8009$ & $9M^2+21M+20$ ($470$) \\
\textbf{8} & $\ket{1,1,1}\bra{1,1,1}$ & $0$ & $\frac{1}{6}M(M-1)(M-2)$ & $\displaystyle \frac{M^5+7M^4+29M^3+17M^2+66M-72}{6(M+1)(M+3)D_3}$ ($1.1361$) & $2.8000$ & $3(3M^2+7M+8)$ ($474$) \\
\textbf{9} & $\ket{2,1,0,0}\bra{1,0,1,1}$ (2 orb.) & $2$ & $M(M-1)^2(M-2)$ & $\displaystyle \frac{M(M^2+4M+7)}{6 D_3}$ ($1.1964$) & $2.9355$ & $9M^2+26M+20$ ($500$) \\
\textbf{10} & $\ket{1,1,1,0}\bra{1,1,0,1}$ & $1$ & $\frac{1}{2}M(M-1)(M-2)(M-3)$ & $\displaystyle \frac{M^4+7M^3+21M^2+13M+6}{6(M+3)D_3}$ ($1.2063$) & $2.9276$ & $9M^2+26M+24$ ($504$) \\
\textbf{11} & $\ket{1,1,1,0,0}\bra{1,0,0,1,1}$ (3 orb.) & $2$ & $\frac{1}{4}M(M-1)(M-2)(M^2{-}3M{+}4)$ & $\displaystyle \frac{M(M+2)(M+3)}{6 D_3}$ ($1.2857$) & $3.0543$ & $9M^2+31M+28$ ($538$) \\
\textbf{12} & Disjoint $\vec{\alpha}\cap\vec{\beta}=\emptyset$ (6 orb.) & $3$ & $\frac{1}{36}M(M-1)(M^4{-}2M^3{+}11M^2{-}10M{+}12)$ & $\displaystyle \frac{M(M+1)(M+5)}{6 D_3}$ ($1.3750$) & $3.1731$ & $9(M+2)^2$ ($576$) \\
\hline\hline
\end{tabular}%
}
\end{table*}

\begin{figure}[tbp]
    \centering
    \includegraphics[width=\linewidth]{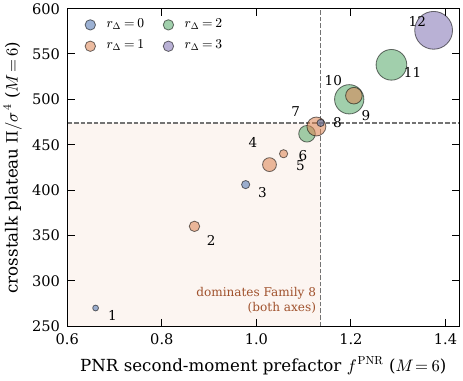}
    \caption{\textbf{Three-photon Quantum Memory Frontier for $M=6$ ($D_3 = 56$).} The 12 universal families of Table~\ref{tab:n3_families} in the plane of PNR second-moment prefactor $f^{\mathrm{PNR}}$ [Eq.~\eqref{eq:variance_prefactor_n}] and $\mathcal{O}(\sigma^4)$ crosstalk plateau $\Pi/\sigma^4$ [Eq.~\eqref{eq:plateau_arbitrary_n}]; bubble areas are proportional to family multiplicities (summing to $D_3(6)^2 = 3{,}136$) and colors encode the imbalance rank $r_\Delta$. Dashed lines mark the unbunched coincidence population (Family 8, $f^{\mathrm{PNR}} = 1.1361$, $\Pi = 474\sigma^4$); the shaded quadrant contains the coherence Families 2, 4, 5, 6, and 7, which dominate it on both axes (together with the bunched populations 1 and 3).}
    \label{fig:quantum_memory_frontier}
\end{figure}

Classifying all $D_3(M)^2$ density-matrix entries up to $S_M \times \mathbb{Z}_2$ mode-permutation and Hermitian-conjugation equivalence yields 21 distinct transition topologies for $n=3$ photons. Because $f^{\mathrm{PNR}}$ and $\Pi$ depend only on $(r_\Delta, I_{11}, J)$ (since $C_0 = 1$ for $r_\Delta=0$ and $C_1, C_2, C_3$ are fixed by $I_{11}, J$), degenerate orbits with identical $(r_\Delta, I_{11}, J)$ coalesce---two in Family 6, two in Family 9, three in Family 11, and all six disjoint $r_\Delta = 3$ orbits in Family 12---reducing the 21 topologies to exactly 12 universal three-photon Quantum Memory Families, cataloged in Table~\ref{tab:n3_families}. Remarkably, five distinct coherence families---Families 2, 4, 5, 7 ($r_\Delta = 1$) and even Family 6 ($r_\Delta = 2$)---strictly outperform the phase-insensitive coincidence population $\ket{1,1,1}\bra{1,1,1}$ (Family 8) in \emph{both} PNR shot-noise second moment (as well as $I_{D_3}/D_3$ variance) and coherent-crosstalk plateau, as displayed in the two-dimensional shot-noise-versus-crosstalk plane of Fig.~\ref{fig:quantum_memory_frontier} (where Family 1 uniquely minimizes both metrics overall, and Family 2 uniquely minimizes both among coherences). Under direct collision-free threshold detection at $M=6$, $f^{\mathrm{THR}}(6)$ is $2.46\times$ larger than $f^{\mathrm{PNR}}(6)$ on Family 8 and the $I_{11}=3$ Families 6 and 7 lose variance dominance, whereas Families 2, 4, and 5 ($I_{11} > 3$) retain simultaneous dominance.

\section{Numerical Verification Benchmarks}
\label{sec:numerical_verification}

\subsection{Hybrid Symbolic-Stochastic Validation Architecture}
\label{subsec:simulation_architecture}

We validated the arbitrary-$(n,M)$ formulas in two stages.

\emph{Stage 1: exact algebraic cross-check.} For all 28 configurations $1 \le n \le 4$, $2 \le M \le 8$, and on every $S_M$-canonical superselection sector (323 sectors and $248{,}246$ canonical matrix elements in total, including 40 sectors and $129{,}085$ entries at $(n,M) = (4,8)$, where $D_4 = 330$), we evaluated the forward superoperator $\mathbf{S}_n^{(0),\mathrm{PNR}}$, its inverse, and the quadratic noise tensor $\mathbf{S}_n^{(2),\mathrm{PNR}}$, together with the forward and inverse collision-free threshold superoperators wherever they are invertible ($M \ge n+1$), in three independent ways: (a) the one-pass Horner recursion for Eqs.~\eqref{eq:S0_Qr_expansion}--\eqref{eq:S0inv_Qr_expansion} (Supplemental Material~\cite{SuppMatNM}), (b) the closed-form overlap-contraction catalog of Eqs.~\eqref{eq:S0_fock_elements}--\eqref{eq:Cr_def}, and (c) a Casimir--Lagrange oracle, Eq.~\eqref{eq:casimir_lagrange}, in which each sector block of $\mathcal{D}_n$ is assembled directly from the bosonic jump operators of Eq.~\eqref{eq:Dn_GKSL}. Across all 128 configuration--map pairs, the Horner and catalog entries agree to within $2.3\times10^{-13}$ in absolute value, and the Horner and Casimir--Lagrange entries agree to within $2.7\times10^{-14}$ relative to the largest entry of each map, i.e., at the level of double-precision round-off.

\emph{Stage 2: Haar-$\mathcal{U}(M)$ plus $\mathrm{GUE}(M)$ Monte Carlo.} On each simulated shot $s \in \{1, \dots, N\}$, a physical interferometer $\tilde{U}_s \sim \mathrm{Haar}(\mathcal{U}(M))$ (QR decomposition of a complex Ginibre matrix with phase-fixed diagonal) and an independent crosstalk generator $H_s \sim \mathrm{GUE}(M)$ obeying Eq.~\eqref{eq:gue_moments_n} are drawn, and the interferometer assumed in post-processing is $U_s = \tilde{U}_s e^{-i\sigma H_s}$; by right invariance of the Haar measure this is statistically identical to drawing $U_s$ and setting $\tilde{U}_s = U_s e^{i\sigma H_s}$. The amplitudes $\langle\kappa|V(\tilde{U}_s)|\psi\rangle$ are obtained by applying $\tilde{U}_s^{\otimes n}$ to the symmetrized tensor of $\ket{\psi}$, an outcome $\kappa_s$ is sampled from $p(\kappa \mid \tilde{V}_s)$ (under threshold detection, outcomes $\kappa_s \notin K_{\mathrm{cf}}$ enter as zero snapshots), and the snapshot $V(U_s)^\dagger\ket{\kappa_s}\bra{\kappa_s}V(U_s)$ is accumulated into the empirical shadow signal $\hat{I}^K_N$. All four estimators---$\hat{\rho}_{\mathrm{raw}}$ and the calibrations~\eqref{eq:geom_horner}--\eqref{eq:exact_gue_horner}---are evaluated on the same $\hat{I}^K_N$ by the one-pass Horner recursion with the corresponding weights. For $\hat{\rho}^{(\mathrm{exact})}$ we use $\varepsilon_k(4;0.1)$ from the Wick series of Eq.~\eqref{eq:eps_k_exact} continued through $\mathcal{O}(\sigma^{12})$ [Eq.~\eqref{eq:eps_series_M4}], whose truncation error at $\sigma = 0.1$ is below $10^{-8}$. We ran $R = 4$ statistically independent trajectories per configuration, with $N \le 10^6$ shots at $\sigma = 0$ and $N \le 2 \times 10^7$ shots at $\sigma = 0.1$ ($2.64\times10^{8}$ shots in total), and recorded the global MSE
\begin{equation}
\begin{split}
    \mathrm{MSE}_{\mathrm{global}}(\hat{\rho}) &= \frac{1}{D_n(M)^2} \\
    &\quad \times \sum_{\alpha,\beta=1}^{D_n} \mathbb{E}\left[ \big|\hat{\rho}_{\alpha\beta} - \rho_{\alpha\beta}\big|^2 \right]
\end{split}
\label{eq:global_mse_n}
\end{equation}
at six logarithmically spaced checkpoints per decade of $N$.

\emph{Exact finite-$N$ predictions.} Every estimator considered here is an equivariant spectral filter $\mathcal{L} = \sum_k \ell_k \Pi_k$ applied to $(\mathbf{S}_n^{(0),K})^{-1}\hat{I}^K_N$, with $\ell_k = 1$ (raw), $1 + \sigma^2\Lambda_k$ (geom), $(1 - \sigma^2\Lambda_k)^{-1}$ (op), or $\varepsilon_k(M;\sigma)^{-1}$ (exact). The Frobenius norm of each filtered snapshot is invariant under $V(U)$, and the Haar average of $p(\kappa \mid U e^{i\sigma H})$ equals $1/D_n$ for every realization $H$, so the single-shot second moment equals $D_n^{-1}\sum_k d_k \ell_k^2/\mu_k^K$ for every input state and every $\sigma$. Hence the global MSE is predicted exactly at every $N$, with no free parameters:
\begin{equation}
\begin{split}
    N\,\mathrm{MSE}_{\mathrm{global}} &= N B_{\mathcal{L}}^2 + \frac{1}{D_n^3}\sum_{k=0}^n \frac{d_k\,\ell_k^2}{\mu_k^K} - \frac{\|\mathcal{L}\mathcal{E}_\sigma(\rho)\|_F^2}{D_n^2}, \\
    B_{\mathcal{L}}^2 &\equiv \frac{\|\mathcal{L}\mathcal{E}_\sigma(\rho) - \rho\|_F^2}{D_n^2}.
\end{split}
\label{eq:mse_exact_filter}
\end{equation}
In the noise-free case ($\sigma = 0$, $\ell_k = 1$), Eq.~\eqref{eq:mse_exact_filter} reduces via Eq.~\eqref{eq:f_bar_global} to
\begin{equation}
    N\,\mathrm{MSE}_{\mathrm{global}} = \overline{f}^K(n,M) - \frac{\mathrm{Tr}(\rho^2)}{D_n(M)^2},
    \label{eq:global_mse_exact}
\end{equation}
for every input state $\rho$ and every outcome set $K$. For the pure benchmark states below ($\mathrm{Tr}\,\rho^2 = 1$), this gives
\begin{align}
    \overline{f}^{\mathrm{PNR}}(3,4) - \tfrac{1}{400} &= \frac{2563}{2000} - \frac{1}{400} = \frac{1279}{1000} = 1.2790, \nonumber \\
    \overline{f}^{\mathrm{PNR}}(3,5) - \tfrac{1}{1225} &= \frac{1546}{1225} \approx 1.2620, \nonumber \\
    \overline{f}^{\mathrm{THR}}(3,5) - \tfrac{1}{1225} &= \frac{11181}{3038} \approx 3.6804,
    \label{eq:fbar_predictions}
\end{align}
with $\overline{f}^{\mathrm{THR}}(3,4) - \frac{1}{400} = \frac{1047}{200} = 5.2350$ at the $(3,4)$ depolarizing collapse point.

Table~\ref{tab:mc_summary} compares Eq.~\eqref{eq:mse_exact_filter} with the Monte Carlo results. All six noise-free configurations---including both direct click-threshold cases, whose measured acceptance probabilities $0.2859$ and $0.1996$ reproduce $\mu_0^{\mathrm{thr}}(3,5) = \frac{2}{7}$ and $\mu_0^{\mathrm{thr}}(3,4) = \frac{1}{5}$---agree with Eqs.~\eqref{eq:global_mse_exact}--\eqref{eq:fbar_predictions} within $1.9$ standard errors, and all twelve noisy estimator--state combinations agree with Eq.~\eqref{eq:mse_exact_filter} within $1.9$ standard errors.

\begin{table*}[tbp]
\caption{Stage-2 Monte Carlo verification ($R = 4$ trajectories per configuration; uncertainties are standard errors over trajectories). Upper block: noise-free baselines, $N\,\mathrm{MSE}_{\mathrm{global}}$ at $N = 10^6$, compared with Eqs.~\eqref{eq:global_mse_exact}--\eqref{eq:fbar_predictions}. Lower block: $\mathrm{MSE}_{\mathrm{global}}$ at $N = 2\times10^7$ under per-shot $\mathrm{GUE}(4)$ crosstalk ($\sigma = 0.1$, PNR, $(n,M)=(3,4)$), compared with the parameter-free prediction of Eq.~\eqref{eq:mse_exact_filter}.}
\label{tab:mc_summary}
\renewcommand{\arraystretch}{1.2}
\begin{ruledtabular}
\begin{tabular}{llcc}
Configuration & Estimator & Prediction & Monte Carlo \\
\hline
$(3,4)$ PNR, $\ket{\psi_1}$ & raw, $\sigma=0$ & $1.2790$ & $1.366\pm0.046$ \\
$(3,4)$ PNR, $\ket{\psi_2}$ & raw, $\sigma=0$ & $1.2790$ & $1.319\pm0.069$ \\
$(3,4)$ PNR, $\ket{\psi_3}$ & raw, $\sigma=0$ & $1.2790$ & $1.262\pm0.065$ \\
$(3,5)$ PNR, $\ket{3,0,0,0,0}$ & raw, $\sigma=0$ & $1.2620$ & $1.255\pm0.039$ \\
$(3,5)$ THR, $\ket{3,0,0,0,0}$ & raw, $\sigma=0$ & $3.6804$ & $3.744\pm0.105$ \\
$(3,4)$ THR, $\ket{\psi_1}$ & raw, $\sigma=0$ & $5.2350$ & $5.406\pm0.108$ \\
\hline
$\ket{\psi_1}$, $\sigma=0.1$ & raw & $2.375\times10^{-5}$ & $(2.36\pm0.01)\times10^{-5}$ \\
 & geom & $2.167\times10^{-7}$ & $(2.02\pm0.08)\times10^{-7}$ \\
 & op & $2.668\times10^{-7}$ & $(2.72\pm0.09)\times10^{-7}$ \\
 & exact & $9.009\times10^{-8}$ & $(8.45\pm0.40)\times10^{-8}$ \\
$\ket{\psi_2}$, $\sigma=0.1$ & raw & $2.871\times10^{-5}$ & $(2.87\pm0.02)\times10^{-5}$ \\
 & geom & $2.640\times10^{-7}$ & $(2.56\pm0.18)\times10^{-7}$ \\
 & op & $3.365\times10^{-7}$ & $(3.40\pm0.21)\times10^{-7}$ \\
 & exact & $9.009\times10^{-8}$ & $(8.69\pm0.18)\times10^{-8}$ \\
$\ket{\psi_3}$, $\sigma=0.1$ & raw & $4.580\times10^{-5}$ & $(4.58\pm0.02)\times10^{-5}$ \\
 & geom & $4.271\times10^{-7}$ & $(4.29\pm0.17)\times10^{-7}$ \\
 & op & $5.765\times10^{-7}$ & $(5.76\pm0.19)\times10^{-7}$ \\
 & exact & $9.009\times10^{-8}$ & $(9.06\pm0.24)\times10^{-8}$ \\
\end{tabular}
\end{ruledtabular}
\end{table*}

\subsection{Pure Three-Photon Collision State \texorpdfstring{$\ket{\psi_1} = \ket{3,0,0,0}$}{|3,0,0,0>} and Intra-Block Diffusion}
\label{subsec:collision_benchmark_n3}

As the first concrete benchmark at $(n,M) = (3,4)$ ($D_3 = 20$, $D_3^2 = 400$), consider the pure three-photon collision state $\ket{\psi_1} = \ket{3,0,0,0}$, whose density matrix $\rho_1 = \ket{3,0,0,0}\bra{3,0,0,0}$ belongs to Family 1 ($r_\Delta = 0$) inside the $20 \times 20$ Population block. Applying the three-photon Casimir dissipator~\eqref{eq:Dn_GKSL} directly gives
\begin{equation}
\begin{split}
    \mathcal{D}_3\big(\ket{3,0,0,0}\bra{3,0,0,0}\big) &= 3(M-1)\ket{3,0,0,0}\bra{3,0,0,0} \\
    &\quad - 3\sum_{p=2}^M \ket{2, \vec{e}_p}\bra{2, \vec{e}_p},
\end{split}
\label{eq:D3_on_3000}
\end{equation}
where $\ket{2, \vec{e}_p}$ denotes two photons in mode $1$ and one photon in mode $p \in \{2,3,4\}$. Consequently, at leading order and $\sigma = 0.1$ ($M=4$), the uncalibrated estimator $\hat{\rho}_{\mathrm{raw}}$ suffers a diagonal attenuation of $-3(M-1)\sigma^2 = -0.09$ on $\ket{3,0,0,0}\bra{3,0,0,0}$ (dropping from $1.00$ to $0.91$) while leaking $+3\sigma^2 = +0.03$ of spurious population exclusively into the three adjacent states $\ket{2,1,0,0}\bra{2,1,0,0}$, $\ket{2,0,1,0}\bra{2,0,1,0}$, and $\ket{2,0,0,1}\bra{2,0,0,1}$ inside the $\vec{\Delta} = \vec{0}$ block, leaving all 16 remaining populations and all 380 coherences unbiased to $\mathcal{O}(\sigma^2)$. Summing the squared bias across $D_3^2 = 400$ entries yields the leading-order saturation plateau (Appendix~\ref{app:duality_proofs}):
\begin{equation}
\begin{split}
    \mathrm{MSE}_{\mathrm{plateau}}(\ket{\psi_1}) &= \frac{9M(M-1)\sigma^4}{D_3(M)^2} = \frac{108\,\sigma^4}{400} \\
    &= \frac{27}{100}\,\sigma^4 = 2.70 \times 10^{-5} \quad (\sigma = 0.1).
\end{split}
\label{eq:psi1_n3_plateau}
\end{equation}

\begin{figure}[tbp]
    \centering
    \includegraphics[width=\linewidth]{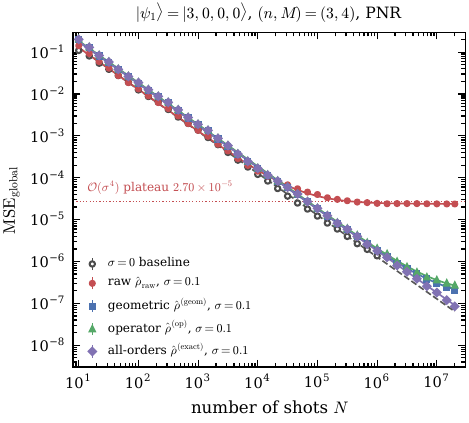}
    \caption{\textbf{Global tomographic MSE convergence for $\ket{\psi_1} = \ket{3,0,0,0}$ at $(n,M) = (3,4)$.} Markers: Monte Carlo means over $R = 4$ independent trajectories (error bars: standard errors) for the noise-free baseline ($\sigma = 0$, open circles, $N \le 10^6$) and for the raw, geometric, operator, and exact all-orders estimators under per-shot $\mathrm{GUE}(4)$ crosstalk at $\sigma = 0.1$ ($N \le 2\times10^7$), all four evaluated on the same shots. Lines: exact finite-$N$ predictions of Eq.~\eqref{eq:mse_exact_filter} with no fitted parameters (dashed: $1.279/N$). The raw estimator saturates at the all-orders plateau $2.37\times10^{-5}$, below the leading-order value $2.70\times10^{-5}$ of Eq.~\eqref{eq:psi1_n3_plateau} (dotted line); the three calibrations restore $1/N$ scaling, with residual floors $1.29\times10^{-7}$ (geometric), $1.74\times10^{-7}$ (operator), and zero (exact).}
    \label{fig:convergence_n3_psi1}
\end{figure}

Because $\sigma^2\Lambda_3(4) = 0.18$ is not negligible, the leading-order expressions are accurate only to about $10$--$15\%$ at $\sigma = 0.1$. Evaluating the all-orders channel of Theorem~\ref{thm:all_orders_gue} with the exact eigenvalues $\varepsilon_{1,2,3}(4;0.1) = (0.960660, 0.904534, 0.834766)$ [compared with $(0.960667, 0.904667, 0.835600)$ from the fourth-order expression~\eqref{eq:eps_k_O4}] gives $\langle 3,0,0,0|\mathcal{E}_\sigma(\rho_1)|3,0,0,0\rangle = 0.9149$ and a leakage of $0.0273$ into each adjacent state, together with multi-step $\mathcal{O}(\sigma^4)$ leakage of at most $5.5\times10^{-4}$ into the remaining populations, and an all-orders plateau of $2.37\times10^{-5}$, i.e., $12\%$ below Eq.~\eqref{eq:psi1_n3_plateau}. The Monte Carlo trajectories in Fig.~\ref{fig:convergence_n3_psi1} resolve this difference: at $N = 2 \times 10^7$ the uncalibrated estimator reaches $\mathrm{MSE}_{\mathrm{global}} = (2.36\pm0.01)\times10^{-5}$, matching the all-orders prediction $2.375\times10^{-5}$ (which includes the residual statistical term $1.279/N$), and the ensemble-averaged reconstruction gives $\langle 3,0,0,0|\hat{\rho}_{\mathrm{raw}}|3,0,0,0\rangle = 0.9151$ (Supplemental Fig.~\ref{fig:supp_heatmap_raw_01}).

All three active calibrations restore $1/N$ scaling over more than two decades beyond the raw crossover $N^* \approx 5 \times 10^4$. The exact all-orders filter is unbiased, so its MSE follows $1.802/N$ throughout; its larger statistical prefactor relative to the noise-free $1.279$ is the $\varepsilon_k^{-2}$ variance cost discussed in Sec.~\ref{subsec:horner_mitigation}. The linear-geometric and quadratic-operator filters leave all-orders residual floors of $1.29\times10^{-7}$ and $1.74\times10^{-7}$, which the trajectories begin to resolve at $N \gtrsim 10^7$. At $\sigma = 0.1$ the quadratic-operator floor therefore \emph{exceeds} the geometric one, reversing the asymptotic ($\sigma \to 0$) ordering of Sec.~\ref{subsec:horner_mitigation}: on $V_3$ the geometric filter leaves the relative error $(1 + \sigma^2\Lambda_3)\varepsilon_3 - 1 = -0.0150$, whereas the operator filter leaves $\varepsilon_3/(1 - \sigma^2\Lambda_3) - 1 = +0.0180$, because the $\mathcal{O}(\sigma^6)$ terms are not small at $\sigma^2\Lambda_3 = 0.18$. Replacing the exact $\varepsilon_k$ by the fourth-order expression~\eqref{eq:eps_k_O4} in $\hat{\rho}^{(\mathrm{exact})}$ leaves a residual floor of only $4.7\times10^{-10}$, two orders of magnitude below the statistical error at $N = 2 \times 10^7$.

\subsection{Multi-Sector Coherent Superpositions Across Ranks \texorpdfstring{$r_\Delta \in \{0,1,2,3\}$}{r\_Delta in \{0,1,2,3\}}}
\label{subsec:superposition_benchmarks_n3}

\begin{figure}[tbp]
    \centering
    \includegraphics[width=\linewidth]{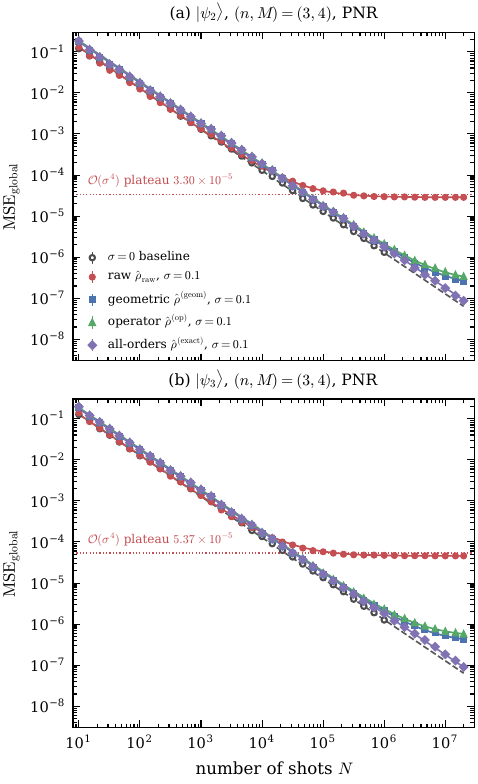}
    \caption{\textbf{Global tomographic MSE convergence for multi-sector three-photon superpositions at $(n,M) = (3,4)$.} (a) $\ket{\psi_2}$ and (b) $\ket{\psi_3}$, with markers and lines as in Fig.~\ref{fig:convergence_n3_psi1}. The uncalibrated estimator saturates at the all-orders plateaus $2.86\times10^{-5}$ and $4.57\times10^{-5}$, below the leading-order values $3.30\times10^{-5}$ and $5.367\times10^{-5}$ of Eqs.~\eqref{eq:psi2_n3_plateau}--\eqref{eq:psi3_n3_plateau} (dotted lines); in (b), $66.3\%$ of the uncalibrated squared bias is carried by the $r_\Delta = 3$ reference-free coherences. Active one-pass Horner calibration restores $1/N$ scaling in both cases.}
    \label{fig:convergence_n3_superpositions}
\end{figure}

To probe multi-sector coherent calibration across the Population ($20\times 20$), rank-1 ($10\times 10$), and Lonely ($1\times 1$) blocks simultaneously at $(n,M) = (3,4)$, we use two superposition benchmark states directly generalizing our two-photon testbeds~\cite{Baumann2026TwoPhoton}:
\begin{align}
    \ket{\psi_2} &= \frac{1}{\sqrt{2}}\big(\ket{3,0,0,0} + i\ket{2,1,0,0}\big), \label{eq:psi2_n3} \\
    \ket{\psi_3} &= \frac{1}{\sqrt{3}}\big(\ket{3,0,0,0} + i\ket{2,1,0,0} - \ket{0,0,3,0}\big). \label{eq:psi3_n3}
\end{align}
As derived in Appendix~\ref{app:duality_proofs}, $\rho_2 = \ket{\psi_2}\bra{\psi_2}$ populates the $r_\Delta = 0$ block (contributing $\|\mathcal{D}_3(\rho_{2,\mathrm{pop}})\|_F^2 = 48$) and two conjugate $10 \times 10$ blocks of rank $r_\Delta = 1$ via Family 2 coherences (contributing $2 \times \frac{1}{4}\Pi_{\mathrm{Fam\,2}}(M=4) = 84$), yielding $\|\mathcal{D}_3(\rho_2)\|_F^2 = 132$ and the leading-order plateau
\begin{equation}
\begin{split}
    \mathrm{MSE}_{\mathrm{plateau}}(\ket{\psi_2}) &= \frac{132\,\sigma^4}{400} = \frac{33}{100}\,\sigma^4 \\
    &= 3.30 \times 10^{-5} \quad (\sigma = 0.1).
\end{split}
\label{eq:psi2_n3_plateau}
\end{equation}
Adding $-\frac{1}{\sqrt{3}}\ket{0,0,3,0}$ in $\ket{\psi_3}$ activates all three classes simultaneously: $r_\Delta = 0$ populations ($\frac{100}{3}$), two conjugate $r_\Delta = 1$ Family 2 coherences ($\frac{112}{3}$), and four isolated $r_\Delta = 3$ Family 12 coherences comprising the three-photon NOON transitions $\ket{3,0,0,0}\bra{0,0,3,0}$ and disjoint transitions $\ket{2,1,0,0}\bra{0,0,3,0}$ ($4 \times \frac{1}{9}\Pi_{\mathrm{Fam\,12}}(M=4) = 144$, or $67.1\%$ of the total squared bias). Summing all contributions gives $\|\mathcal{D}_3(\rho_3)\|_F^2 = \frac{644}{3}$ and
\begin{equation}
\begin{split}
    \mathrm{MSE}_{\mathrm{plateau}}(\ket{\psi_3}) &= \frac{644\,\sigma^4}{3 \times 400} = \frac{161}{300}\,\sigma^4 \\
    &\approx 5.367 \times 10^{-5} \quad (\sigma = 0.1).
\end{split}
\label{eq:psi3_n3_plateau}
\end{equation}
To all orders, the plateaus are $2.86\times10^{-5}$ and $4.57\times10^{-5}$, with the reference-free $r_\Delta = 3$ coherences carrying $66.3\%$ of the squared bias of $\rho_3$; the Monte Carlo values at $N = 2\times10^7$ are $(2.87\pm0.02)\times10^{-5}$ and $(4.58\pm0.02)\times10^{-5}$ (Table~\ref{tab:mc_summary} and Fig.~\ref{fig:convergence_n3_superpositions}). For both superpositions, all three calibrations again restore $1/N$ scaling, with all-orders residual floors $1.76\times10^{-7}$ (geom) and $2.43\times10^{-7}$ (op) for $\ket{\psi_2}$, and $3.40\times10^{-7}$ (geom) and $4.83\times10^{-7}$ (op) for $\ket{\psi_3}$, while $\hat{\rho}^{(\mathrm{exact})}$ remains unbiased. Because the filters act sector by sector through the Horner recursion, the calibrations correct the populations, the $r_\Delta = 1$ coherences, and the reference-free $r_\Delta = 3$ NOON-type coherences simultaneously from the same data.

Notably, for all pure three-photon states the all-orders raw plateau is fixed by a single scalar invariant $L \equiv \|\mathcal{D}_3(\rho)\|_F^2$ (proof in Appendix~\ref{app:duality_proofs}):
\begin{proposition}[Exact affine plateau law for pure three-photon states]
\label{prop:affine_n3}
Let $\rho = \ket{\psi}\bra{\psi}$ be any pure three-photon state in $M \ge 2$ modes and $L \equiv \|\mathcal{D}_3(\rho)\|_F^2$. Because the complementary partial traces $\Phi_1(\rho)$ and $\Phi_2(\rho)$ are isospectral, $\mathrm{Tr}[\Phi_1(\rho)^2] = \mathrm{Tr}[\Phi_2(\rho)^2]$ enforces $\langle \rho, (Q_1 - Q_2)\rho\rangle = 0$, fixing the non-trivial irrep weights $w_k(\rho) \equiv \|\Pi_k(\rho)\|_F^2 = w_k^{(0)}(M) + u_k(M)\,L$ ($k=1,2,3$) linearly in $L$, with slopes
\begin{equation}
\begin{split}
    u_1 &= -\frac{2}{(M+2)(M+3)(5M+4)}, \\
    u_2 &= -\frac{M-2}{(M+2)(M+4)(5M+4)}, \\
    u_3 &= \frac{M+1}{(M+3)(M+4)(5M+4)},
\end{split}
\label{eq:affine_slopes}
\end{equation}
and rational intercepts $w_k^{(0)}(M)$ given in Appendix~\ref{app:duality_proofs}. Consequently, for \emph{every} $\sigma$ and $M$, the all-orders raw plateau $B_{\mathrm{raw}}^2(\sigma) = a(\sigma) + b(\sigma)\,L$ is strictly affine in $L$, with $a(\sigma) = D_3^{-2}\sum_{k=1}^3 (1-\varepsilon_k)^2 w_k^{(0)}$ and $b(\sigma) = D_3^{-2}\sum_{k=1}^3 (1-\varepsilon_k)^2 u_k$.
\end{proposition}
At $(n,M)=(3,4)$ and $\sigma = 0.1$, Proposition~\ref{prop:affine_n3} gives $a(0.1) = 1.362104 \times 10^{-6}$ and $b(0.1) = 2.066949 \times 10^{-7}$, immediately reproducing all three pure-state plateaus in Table~\ref{tab:mc_summary}: $\ket{\psi_1}$ ($L=108 \implies 2.3685\times10^{-5}$), $\ket{\psi_2}$ ($L=132 \implies 2.8646\times10^{-5}$), and $\ket{\psi_3}$ ($L=\frac{644}{3} \implies 4.5733\times10^{-5}$). For $n \ge 4$, reduced-state isospectrality imposes fewer linear constraints than free weights, so the exact affine collapse is special to $n \le 3$.

\section{Discussion and Conclusion}
\label{sec:conclusion}

We have formulated a Clebsch--Gordan-free theory of $n$-photon classical shadow tomography in $M$-mode linear-optical interferometers under per-shot $\mathrm{GUE}(M)$ crosstalk. Expanding the $\mathcal{U}(M)$-equivariant commutant on $\mathcal{L}(\mathcal{H}_{\text{sym}}^{(n)})$ in the $(n+1)$-dimensional adjoint-tower basis $Q_r = \Phi_r^\dagger \circ \Phi_r$ gives closed forward and inverse shadow superoperators for any $(n,M)$ and outcome set $K$. For PNR detection, Dougall's ${}_5F_4$ sum produces factored rational inverse weights $\tilde{\beta}_r^{\mathrm{PNR}}(n,M)$ with structural zeros at odd $M \in \{3, 5, \dots, 2(n-r)-1\}$ that decouple disjoint Fock populations. For direct collision-free click-threshold detection without optical fan-out, invertibility holds if and only if $M \ge n+1$, with kernel $V_1$ of dimension $n^2-1$ at $M = n \ge 2$, a depolarizing collapse at $(3,4)$, sample efficiency relative to PNR limited by the bosonic birthday boundary $M = \Omega(n^2)$, and a ratio estimator that cancels uniform photon loss $\eta^n$; a Cauchy--Schwarz bound shows that direct inversion of the fan-out channel improves variance over standard reweighting while fan-out gains only $1 + \mathcal{O}(n^2/M)$ over click detection when $M = \Omega(n^2)$.

For per-shot $\mathrm{GUE}(M)$ perturbations, unitary invariance keeps the noise channel $\mathcal{E}_\sigma$ $\mathcal{U}(M)$-equivariant to all orders in $\sigma$ with $n$-independent eigenvalues $\varepsilon_k(M;\sigma)$. Their finite Hermite--Gaussian sum converges to $\mu_k^{\mathrm{PNR}}(M)$ ($\mathcal{E}_\infty = \mathbf{S}_n^{\mathrm{PNR}}$) and remains positive for all $\sigma$ at $M=2$. Through $\mathcal{O}(\sigma^6)$, $\mathcal{E}_\sigma$ agrees with a Markovian semigroup $\exp[-\tau(\sigma)\mathcal{D}_n]$ at the renormalized time $\tau(\sigma) = \sigma^2 + \frac{M}{12}\sigma^4 + \frac{M^2}{72}\sigma^6 + \cdots$, departing at $\mathcal{O}(\sigma^8)$ and non-perturbatively. At leading order, the GKSL mode-hopping generator $\mathcal{D}_n$~\cite{GKS1976,Lindblad1976} acts bidiagonally on $Q_r$, giving a two-term formula for $\mathbf{S}_n^{(2), K}$ and enabling geometric, operator, and spectral calibration within one matrix-free Horner sweep. Concurrently, $U(1)^M$ symmetry splits Liouville space into photon-imbalance blocks $r_\Delta \in \{0,\dots,n\}$, where $n - r_\Delta$ shared spectator photons act as an internal phase reference and exclude Glauber coherences below $G^{(r_\Delta)}$.

Algebraic checks across $248{,}246$ canonical matrix elements up to $(n,M) = (4,8)$ and Haar--$\mathrm{GUE}$ simulations totaling $2.64 \times 10^8$ shots confirm the parameter-free finite-$N$ MSE law~\eqref{eq:mse_exact_filter} and the pure three-photon affine plateau law. At $\sigma = 0.1$, the leading-order crosstalk plateaus exceed the all-orders floors by $14$--$17\%$ and the ordering between geometric and operator calibrations reverses because $\sigma^2\Lambda_n$ is finite, whereas spectral calibration removes the bias. Finally, both the $\mathcal{O}(\sigma^4)$ plateau and the leading $1/M$ and $1/M^2$ PNR variance terms are governed by the overlap invariants $(I_{11}, J)$, so Hong--Ou--Mandel bunched coherences outperform unbunched coincidence populations by $4\sigma^4$ at equal overlap and by $\mathcal{O}(M)$ for $n \ge 3$, with dominance determined by $I_{11} \ge n$ and a large-$M$ protected fraction $F_n(M) \simeq \mathcal{C}_n M^{-(\lceil 2\sqrt{n}\rceil - 1)}$.

\subsection*{Scope and experimental considerations}
Our analytical expressions assume gate-independent, unitarily invariant $\mathrm{GUE}(M)$ perturbations redrawn on each shot, lossless and indistinguishable photons, and fixed $n$-photon inputs. In integrated meshes, thermo-optic and electrical crosstalk is local and can depend on the programmed unitary $U$~\cite{Teofilovic2024,Kondratyev2026}; while output-side noise is still Haar-twirled into a covariant channel, gate-dependent errors bias robust shadow estimators~\cite{Brieger2025}. Slow drift that remains constant over an acquisition (Proposition~\ref{prop:static_noise}) produces an $\mathcal{O}(\sigma^2)$ floor that averaged-channel calibration cannot cancel and lowers the useful shot count to $N^* \propto \sigma^{-2}$. In addition, path-dependent transmission variation breaks the $\eta^n$ cancellation of Eq.~\eqref{eq:ratio_estimator} with a first-order relative bias $\sim n\,\delta\eta/\bar\eta$, dark counts invalidate collision-free $n$-click postselection, and partial distinguishability takes states outside $\mathcal{H}_{\text{sym}}^{(n)}$.

Within this regime, the analytical bounds point to direct implementation rules for near-term photonic processors~\cite{Taballione2023,Maring2024,Thomas2026}. One should check $\sigma^2 \Lambda_n(M) \ll 1$ before applying perturbative formulas, use $\hat{\rho}_{\mathrm{raw}}$ below the crossover $N^*$ to avoid $\varepsilon_k^{-2}$ variance inflation, and switch to $\hat{\rho}^{(\mathrm{exact})}$ above $N^*$, calibrating $\sigma$ via $n=1$ randomized benchmarking~\cite{Helsen2022,Arienzo2025} or empirically on $\ket{1^n,0^{M-n}}$ for $M \ge n+1$~\cite{Helsen2023} within the tolerance $|\delta\sigma| < \sigma/2$. Plain click-threshold detectors are near-optimal in the dilute limit $M = \Omega(n^2)$, whereas PNR detection or directly inverted fan-out is needed near $M \sim n$, and target states or observables with shared spectator photons ($I_{11} \ge n$, minimized by $\ket{n}\bra{n}$ overall and $\ket{n,0}\bra{n-1,1}$ among coherences) offer greater resilience to both shot noise and coherent crosstalk.

\makeatletter
\let\saved@hangfrom@section\@hangfrom@section
\let\saved@sectioncntformat\@sectioncntformat
\makeatother

\appendix

\section{Highest-Weight CCR and Euler Beta-Integral Proofs of the Adjoint Tower}
\label{app:adjoint_tower}

In this appendix, we prove Theorem~\ref{thm:main_superoperators}(1)--(2). Iterating $T_m(X) = m^{-1}\sum_{p=1}^M a_p X a_p^\dagger$ yields the explicit $r$-photon partial trace $\Phi_r : \mathcal{L}(\mathcal{H}_{\text{sym}}^{(n)}) \to \mathcal{L}(\mathcal{H}_{\text{sym}}^{(r)})$,
\begin{equation}
    \Phi_r(\rho) = \frac{r!}{n!} \sum_{m_1,\dots,m_{n-r}=1}^M a_{m_{n-r}} \cdots a_{m_1} \rho \, a_{m_1}^\dagger \cdots a_{m_{n-r}}^\dagger,
    \label{eq:app_Phir_explicit}
\end{equation}
which satisfies $\mathrm{Tr}[\Phi_r(\rho)] = \mathrm{Tr}(\rho)$ by trace cyclicity and $\sum_{p=1}^M a_p^\dagger a_p = \hat{n}$. Grouping mode tuples by multiplicity vector $\vec{c} \in \mathbb{Z}_{\ge 0}^M$ with $|\vec{c}| = n - r$ (multinomial count $(n-r)!/\vec{c}!$) gives the Fock-basis action
\begin{equation}
\begin{split}
    \Phi_r\big(\ket{\vec{\alpha}}\bra{\vec{\beta}}\big) &= \binom{n}{r}^{-1} \sum_{\substack{|\vec{c}| = n-r \\ \vec{c} \le \min(\vec{\alpha},\vec{\beta})}} \frac{1}{\vec{c}!} \\
    &\quad \times \sqrt{\frac{\vec{\alpha}!\,\vec{\beta}!}{(\vec{\alpha}-\vec{c})!\,(\vec{\beta}-\vec{c})!}} \ket{\vec{\alpha}-\vec{c}}\bra{\vec{\beta}-\vec{c}}.
\end{split}
\label{eq:app_Phir_fock}
\end{equation}
Because $a_m V^{(m)}(U) = V^{(m-1)}(U)\sum_{p=1}^M U_{mp} a_p$ and $\sum_{m=1}^M U_{mq}^* U_{mp} = \delta_{pq}$, $\Phi_r$ is $\mathcal{U}(M)$-equivariant, and so is $Q_r = \Phi_r^\dagger \circ \Phi_r$.

\paragraph*{Proof of Eq.~\eqref{eq:Ark_formula}.} For $0 \le k \le m$, define $X_k^{(m)} \equiv (a_1^\dagger)^k (a_M)^k|_{\mathcal{H}_{\text{sym}}^{(m)}} \in \mathcal{L}(\mathcal{H}_{\text{sym}}^{(m)})$. Because $M \ge 2$, modes $1$ and $M$ are distinct. Using $[E_{pq}, a_1^\dagger] = \delta_{q,1} a_p^\dagger$ and $[E_{pq}, a_M] = -\delta_{p,M} a_q$, we find $[E_{pp}, X_k^{(m)}] = k(\delta_{p,1} - \delta_{p,M})X_k^{(m)}$ and $[E_{pq}, X_k^{(m)}] = 0$ for every positive-root generator $1 \le p < q \le M$ (since $q \neq 1$ and $p \neq M$). By multiplicity-freeness of Eq.~\eqref{eq:adjoint_decomp}, $X_k^{(m)}$ spans the unique highest-weight line of $V_k \subset \mathcal{L}(\mathcal{H}_{\text{sym}}^{(m)})$. Evaluating $T_m(X_k^{(m)})$ via $a_p(a_1^\dagger)^k = (a_1^\dagger)^k a_p + k\delta_{p,1}(a_1^\dagger)^{k-1}$ and $a_M^k a_p^\dagger = a_p^\dagger a_M^k + k\delta_{p,M} a_M^{k-1}$ gives
\begin{equation}
\begin{split}
    T_m\big(X_k^{(m)}\big) &= \frac{1}{m}\sum_{p=1}^M a_p (a_1^\dagger)^k a_M^k a_p^\dagger \Big|_{\mathcal{H}_{\text{sym}}^{(m-1)}} \\
    &= \frac{m + M + k - 1}{m}\, X_k^{(m-1)},
\end{split}
\label{eq:app_Tm_Xk}
\end{equation}
because $a_p(a_1^\dagger)^k a_M^k a_p^\dagger = (a_1^\dagger)^k a_p a_p^\dagger a_M^k + k\delta_{p,1}(a_1^\dagger)^k a_M^k + k\delta_{p,M}(a_1^\dagger)^k a_M^k$ (the $\delta_{p,1}\delta_{p,M}$ term vanishes for $M \ge 2$), and summing over $p$ yields $(a_1^\dagger)^k(\hat{n} + M + 2k)a_M^k|_{\mathcal{H}_{\text{sym}}^{(m-1)}} = (m - 1 - k + M + 2k)X_k^{(m-1)}$. Iterating Eq.~\eqref{eq:app_Tm_Xk} from $m=n$ down to $r+1$ gives
\begin{equation}
\begin{split}
    \Phi_r\big(X_k^{(n)}\big) &= \frac{(M+n+k-1)!}{(M+r+k-1)!} \frac{r!}{n!} X_k^{(r)} \\
    &= \binom{n}{r}^{-1} \binom{M+n+k-1}{n-r} X_k^{(r)} \quad (r \ge k),
\end{split}
\label{eq:app_Phir_Xk}
\end{equation}
and $\Phi_r(X_k^{(n)}) = 0$ for $r < k$. Using $\mathrm{Tr}_{\mathcal{H}^{(m)}}((a_M^\dagger)^k a_1^k (a_1^\dagger)^k a_M^k) = (k!)^2 \sum_{a+b \le m} \binom{a+k}{k}\binom{b}{k}\binom{M-3+m-a-b}{M-3} = (k!)^2 \binom{M+m+k-1}{m-k}$ via Vandermonde generating functions gives $\|X_k^{(r)}\|_F^2 / \|X_k^{(n)}\|_F^2 = \binom{M+r+k-1}{r-k}/\binom{M+n+k-1}{n-k}$. Therefore,
\begin{equation}
\begin{split}
    \frac{\langle X_k^{(n)}, Q_r(X_k^{(n)})\rangle_{\mathrm{HS}}}{\|X_k^{(n)}\|_F^2} &= \frac{\|\Phi_r(X_k^{(n)})\|_F^2}{\|X_k^{(n)}\|_F^2} \\
    &= \binom{n}{r}^{-2} \binom{M+n+k-1}{n-r}^2 \\
    &\quad \times \frac{\binom{M+r+k-1}{r-k}}{\binom{M+n+k-1}{n-k}} \\
    &= \binom{n}{r}^{-2} A_{r,k}(n,M),
\end{split}
\end{equation}
establishing Eq.~\eqref{eq:Ark_formula}.

\paragraph*{Proof of Eq.~\eqref{eq:Ainv_formula}.} Let $B_{k,r}$ denote the right-hand side of Eq.~\eqref{eq:Ainv_formula} ($B_{k,r} = 0$ for $r > k$), and form $S_{k,r} \equiv \sum_{m=r}^k A_{k,m} B_{m,r}$. For $k=r$, $S_{r,r} = A_{r,r} B_{r,r} = 1$. For $k > r$, set $d \equiv k - r \ge 1$, $j \equiv m - r \in \{0,\dots,d\}$, $\alpha \equiv M + 2r - 1 \ge 1$, and $C \equiv \binom{n-r}{k-r}\frac{(n-r)!}{(n-k)!}$. Using $\binom{n-m}{n-k}\binom{n-r}{m-r} = \binom{n-r}{k-r}\binom{k-r}{m-r}$ and the Euler Beta integral $\frac{(\alpha+j-1)!}{(\alpha+j+d)!} = \frac{1}{d!}\int_0^1 t^{\alpha+j-1}(1-t)^d\,dt$, the alternating sum converts into an exact total derivative:
\begin{equation}
\begin{split}
    S_{k,r} &= \frac{C}{d!} \int_0^1 \left[ \alpha t^{\alpha-1}(1-t)^{2d} - 2d\, t^\alpha (1-t)^{2d-1} \right] dt \\
    &= \frac{C}{d!} \Big[ t^\alpha (1-t)^{2d} \Big]_0^1 = 0,
\end{split}
\label{eq:app_beta_total_deriv}
\end{equation}
because $\alpha \ge 1$ and $2d \ge 2$. Hence $B = A^{-1}$, yielding $\Pi_k = \sum_{r=0}^k \binom{n}{r}^2 (A^{-1})_{k,r} Q_r$ and Eqs.~\eqref{eq:S0_Qr_expansion}--\eqref{eq:S0inv_Qr_expansion} immediately upon substituting into Eq.~\eqref{eq:schur_spectral}.

\section{Spectra, Dougall's \texorpdfstring{${}_5F_4$}{5F4} Summation, Overlap Contractions, and Swap Breaking}
\label{app:spectra}

\paragraph*{PNR zero-weight identity and Dougall's ${}_5F_4$ inverse.}
Let $P_{\vec{0}}$ denote the Hilbert--Schmidt projector onto the zero-weight population subspace $\mathcal{L}_{\vec{0}} = \mathrm{span}\{\ket{\vec{\kappa}}\bra{\vec{\kappa}}\}$. Because every irrep $V_k$ is $U(1)^M$-invariant, $\Pi_k P_{\vec{0}}$ projects onto the zero-weight space $V_k[\vec{0}]$, giving $\sum_{\vec{\kappa} \in \mathcal{B}_n(M)} \|\Pi_k(\ket{\vec{\kappa}}\bra{\vec{\kappa}})\|_F^2 = \mathrm{Tr}_L(\Pi_k P_{\vec{0}}) = \dim V_k[\vec{0}]$. By Eq.~\eqref{eq:adjoint_decomp}, $\sum_{j=0}^n \dim V_j[\vec{0}] = \dim \mathcal{L}_{\vec{0}}(\mathcal{H}_{\text{sym}}^{(n)}) = D_n(M)$ for all $n \ge 0$; setting $D_{-1}(M) \equiv 0$ and subtracting $n-1$ from $n$ gives $\dim V_k[\vec{0}] = D_k(M) - D_{k-1}(M) = \binom{M+k-2}{k}$, proving Eqs.~\eqref{eq:pnr_zero_weight}--\eqref{eq:mu_pnr}.

To sum $\tilde{\beta}_r^{\mathrm{PNR}}(n,M) = \sum_{j=0}^{n-r} (A^{-1})_{r+j,r}/\mu_{r+j}^{\mathrm{PNR}}$, fix $r$ and set $d \equiv n - r$, $a \equiv M + 2r - 1 \ge 1$, $b \equiv 1 + \frac{a}{2}$, and $c \equiv M + r - 1 \ge 1$. Substituting Eqs.~\eqref{eq:Ainv_formula} and~\eqref{eq:mu_pnr} gives the summand $t_j = t_0 \frac{(a)_j (1+\frac{a}{2})_j (b)_j (c)_j (-d)_j}{j! (\frac{a}{2})_j (r+1)_j (a+d+1)_j (a/2)_j}$ with $t_0 = \frac{a^2\, d!\,(a-1)!\,(c-1)!}{(a+d)!\, r!\, (M-1)!}$ and $(1+a-b, 1+a-c, 1+a+d) = (\frac{a}{2}, r+1, M+n+r)$, matching Dougall's terminating very-well-poised ${}_5F_4$ series~\cite{Bailey1935,Andrews1999}:
\begin{equation}
\begin{split}
    {}_5F_4\!\left(\begin{matrix} a,\, 1+\tfrac{a}{2},\, b,\, c,\, -d \\ \tfrac{a}{2},\, 1+a-b,\, 1+a-c,\, 1+a+d \end{matrix};\, 1\right) & \\
    = \frac{(1+a)_d\,(1+a-b-c)_d}{(1+a-b)_d\,(1+a-c)_d}. &
\end{split}
\label{eq:app_dougall}
\end{equation}
Because $1 + a - b - c = \frac{1-M}{2}$, $(1+a)_d = \frac{(a+d)!}{a!}$, $(r+1)_d = \frac{n!}{r!}$, and $\frac{(c-1)!}{(M-1)!} = (M)_{r-1}$, multiplying by $t_0$ yields $\tilde{\beta}_r^{\mathrm{PNR}} = \frac{d!}{n!}(M+2r-1)(M)_{r-1}\frac{((1-M)/2)_d}{(a/2)_d}$, which expands directly to Eq.~\eqref{eq:beta_pnr_closed} and exhibits the exact zero locus~\eqref{eq:pnr_zero_set}.

\paragraph*{Collision-free threshold spectrum, $M=n$ kernel, and $(3,4)$ collapse.}
For $K = K_{\mathrm{cf}}$, every outcome has $\kappa_m \in \{0,1\}$, so $P_r^{\mathrm{thr}}(n,M) = \binom{M}{n}\binom{n}{r}$. Inserting Eq.~\eqref{eq:Ainv_formula} into Eq.~\eqref{eq:universal_trace_id} gives Eq.~\eqref{eq:mu_thr}. At $k=0$, $w_0^{\mathrm{thr}} = 1/D_n(M)$ gives $\mu_0^{\mathrm{thr}} = \binom{M}{n}/D_n(M)$. At $k=1$, $w_1^{\mathrm{thr}}(n,M) = (M+1)(M-n)\,n!\,(M-1)!/(M+n)!$ reproduces Eq.~\eqref{eq:mu_thr_01}. To prove strict positivity for all $(n,M,k) \neq (n,n,1)$, substitute the Beta integral $[(M+k+r-1)\binom{M+n+k-1}{n-r}]^{-1} = \int_0^1 t^{M+k+r-2}(1-t)^{n-r}\,dt$ into Eq.~\eqref{eq:mu_thr} and resum $\sum_{r=0}^k (-1)^{k-r}\binom{k}{r}t^r(1-t)^{k-r} = (2t-1)^k$:
\begin{equation}
\begin{split}
    w_k^{\mathrm{thr}}(n,M) &= (M+2k-1)\binom{n}{k} \\
    &\quad \times \int_0^1 t^{M+k-2}(1-t)^{n-k}(2t-1)^k\,dt.
\end{split}
\label{eq:app_wk_integral}
\end{equation}
For even $k$, the integrand is non-negative on $[0,1]$ and strictly positive almost everywhere, so $\mu_k^{\mathrm{thr}} > 0$. For odd $k \ge 1$, substituting $u = 2t - 1 \in [-1,1]$ and folding $[-1,0]$ onto $[0,1]$ via $u \mapsto -u$ yields
\begin{equation}
\begin{split}
    w_k^{\mathrm{thr}}(n,M) &= \frac{(M+2k-1)\binom{n}{k}}{2^{M+n-1}} \int_0^1 u^k(1-u^2)^{n-k} \\
    &\quad \times \big[(1+u)^{\Delta_k} - (1-u)^{\Delta_k}\big]\,du,
\end{split}
\end{equation}
with $\Delta_k \equiv M - n + 2k - 2 \ge 0$. Since $1+u > 1-u > 0$ on $(0,1)$, the bracket vanishes identically if and only if $\Delta_k = 0 \iff (k=1 \text{ and } M=n)$. Hence $\ker(\mathbf{S}_n^{\mathrm{thr}}) = V_1$ of nullity $d_1(n) = n^2 - 1$ at $M = n \ge 2$, and $\mathbf{S}_n^{\mathrm{thr}}$ is invertible if and only if $M \ge n+1$. At $(n,M) = (3,4)$, evaluating Eq.~\eqref{eq:mu_thr} gives $w_0^{\mathrm{thr}} = \frac{1}{20}$, $w_1^{\mathrm{thr}} = \frac{1}{28}$, $w_2^{\mathrm{thr}} = \frac{1}{5}$, $w_3^{\mathrm{thr}} = \frac{5}{7}$, whence $\mu_0^{\mathrm{thr}} = \frac{1}{5}$ and $\mu_1^{\mathrm{thr}} = \mu_2^{\mathrm{thr}} = \mu_3^{\mathrm{thr}} = \frac{1}{105}$.

\paragraph*{Fock matrix elements $C_r$, second moments, and swap-symmetry breaking.}
Evaluating $[Q_r]_{\mu\nu,\alpha\beta} = \langle \Phi_r(\ket{\mu}\bra{\nu}), \Phi_r(\ket{\alpha}\bra{\beta}) \rangle_{\mathrm{HS}}$ via Eq.~\eqref{eq:app_Phir_fock} enforces $\vec{\alpha} - \vec{c} = \vec{\mu} - \vec{c}' \equiv \vec{u}$ and $\vec{\beta} - \vec{c} = \vec{\nu} - \vec{c}' \equiv \vec{v}$, requiring $\vec{\Delta}(\alpha,\beta) = \vec{\Delta}(\mu,\nu) \equiv \vec{\Delta}$, $\vec{v} = \vec{u} - \vec{\Delta} \ge \vec{0}$, and $\vec{u} \in \mathcal{U}_r$. Rationalizing the denominators $\vec{u}!\,\vec{v}!$ yields Eq.~\eqref{eq:Cr_def}.

For the single-shot second moment~\eqref{eq:shadow_norm_exact}, $\mathbb{E}[\hat{o}^2] = \sum_{\kappa \in K} \mathbb{E}_U[\mathrm{Tr}(\rho V(U)^\dagger \ket{\kappa}\bra{\kappa}V(U))\,\langle\kappa|V(U)X_O V(U)^\dagger|\kappa\rangle^2]$. At $\rho = I_{D_n}/D_n$ (and on average over Haar-$\mathcal{U}(D_n)$ pure states where $\mathbb{E}[\ket{\psi}\bra{\psi}] = I_{D_n}/D_n$), $p(\kappa\mid U) = D_n^{-1}$ factors out, leaving $D_n^{-1}\sum_{\kappa\in K}\mathbb{E}_U[\mathrm{Tr}(X_O \sigma_\kappa(U))^2] = D_n^{-1}\mathrm{Tr}(X_O \mathbf{S}_n^{(0), K}(X_O)) = D_n^{-1}\sum_{k=0}^n \|\Pi_k(O)\|_F^2/\mu_k^K$.

For Proposition~\ref{prop:swap_breaking}, evaluating Eq.~\eqref{eq:S0_fock_elements} on $\vec{\alpha} = (n,0,\dots)$, $\vec{\beta} = (n-r,r,0,\dots)$, $\vec{\mu} = (r,n-r,0,\dots)$, $\vec{\nu} = (0,n,0,\dots)$ forces $\vec{u} = (r,0,\dots)$ and yields $\binom{n}{r}\tilde{\gamma}_r^K$; swapping $\beta \leftrightarrow \mu$ sends $r \mapsto n-r$, proving $\tilde{\gamma}_r^K = \tilde{\gamma}_{n-r}^K$. For the inverse asymmetry bound~\eqref{eq:trace_asymmetry}, using $\mathrm{Tr}_L(T) = \sum_{k=0}^n d_k \lambda_k$ and $\mathrm{Tr}_L(T^{\mathrm{swap}}) = \mathrm{Tr}[T(I_{D_n})] = D_n \lambda_0$ on $\mathbf{S}_n^{(0),K}$ (which is swap-symmetric) gives $\sum_{k=1}^n d_k \mu_k^K = (D_n - 1)\mu_0^K$. Applying Cauchy--Schwarz over $1 \le k \le n$ with $\sum_{k=1}^n d_k = D_n^2 - 1$ gives $\sum_{k=1}^n d_k/\mu_k^K \ge \frac{(D_n^2-1)^2}{(D_n-1)\mu_0^K} = \frac{(D_n-1)(D_n+1)^2}{\mu_0^K}$, and subtracting $\mathrm{Tr}_L[((\mathbf{S}_n^{(0),K})^{-1})^{\mathrm{swap}}] = D_n/\mu_0^K$ yields Eq.~\eqref{eq:trace_asymmetry}.

\paragraph*{Proof of Proposition~\ref{prop:fanout_direct} (fan-out acceptance and Cauchy--Schwarz bound).}
Under protocol $(\mathrm{P})$, the Haar-averaged acceptance operator is $G_{\mathrm{P}} = \mathbb{E}_U V(U)^\dagger(\sum_{\vec{\kappa}\in K_p} g_{p,\vec{\kappa}}\ket{\vec{\kappa}}\bra{\vec{\kappa}})V(U)$. By right invariance of the Haar measure and irreducibility of $\mathcal{H}_{\mathrm{sym}}^{(n)}$, $G_{\mathrm{P}} = p_{\mathrm{acc}}^{\mathrm{P}}\,I_{D_n}$ with $p_{\mathrm{acc}}^{\mathrm{P}} = D_n^{-1}\sum_{\vec{\kappa}\in\mathcal{B}_n(M)} g_{p,\vec{\kappa}}$; extracting the $[x^n]$ coefficient of $(\sum_{r=0}^p p^{\underline{r}} x^r / p^r)^M = (1 + x + \frac{p-1}{2p}x^2 + \mathcal{O}(x^3))^M$ gives $D_n(M)[1 - \frac{n(n-1)}{pM} + \mathcal{O}(M^{-2})]$ and the stated large-$M$ expansion. Next, by Haar-$\mathcal{U}(M)$ equivariance $\mathbf{S}_n^{\mathrm{P}}$ is diagonal in $\{\Pi_k\}$ with eigenvalues $\mu_k^{\mathrm{P,dir}} = d_k^{-1}\sum_{\vec{\kappa}\in K_p} g_{p,\vec{\kappa}}\,w_k(\ket{\vec{\kappa}}\bra{\vec{\kappa}})$ and unbiased inverse cost $W_k^{\mathrm{P,dir}} = 1/\mu_k^{\mathrm{P,dir}}$. For the reweighted estimator~\eqref{eq:shadow_norm_exact}, summing over accepted snapshots yields $W_k^{\mathrm{P}} = d_k^{-1}\sum_{\vec{\kappa}\in K_p} g_{p,\vec{\kappa}}\,[g_{p,\vec{\kappa}}^{-1} (\mu_k^{K_p})^{-1} w_k(\ket{\vec{\kappa}}\bra{\vec{\kappa}})] / (\mu_k^{K_p}\, d_k^{-1}) \dots$, more cleanly $D_n\mathbb{E}_{I/D_n}[\mathrm{Tr}(O\hat{\rho}_s^{\mathrm{P}})^2] = \sum_{\vec{\kappa}\in K_p} g_{p,\vec{\kappa}}\,\mathbb{E}_U[\mathrm{Tr}(g_{p,\vec{\kappa}}^{-1}(\mathbf{S}_n^{(0),K_p})^{-1}(O)\sigma_{\vec{\kappa}}(U))^2] = (\mu_k^{K_p})^{-2}\sum_{\vec{\kappa}\in K_p} g_{p,\vec{\kappa}}^{-1} w_k(\ket{\vec{\kappa}}\bra{\vec{\kappa}})\|O\|_F^2/d_k = \Gamma_k/\mu_k^{K_p}\|O\|_F^2$, since $\mu_k^{K_p} = d_k^{-1}\sum_{\vec{\kappa}\in K_p} w_k(\ket{\vec{\kappa}}\bra{\vec{\kappa}})$. Because $0 < g_{p,\vec{\kappa}} \le 1$ on $K_p$, $\mu_k^{\mathrm{P,dir}} \le \mu_k^{K_p}$ gives the lower bound $1/\mu_k^{K_p} \le W_k^{\mathrm{P,dir}}$, while Cauchy--Schwarz yields $(\sum_{\vec{\kappa}\in K_p} w_k)^2 \le (\sum_{\vec{\kappa}\in K_p} g_{p,\vec{\kappa}} w_k)(\sum_{\vec{\kappa}\in K_p} g_{p,\vec{\kappa}}^{-1} w_k)$, establishing $W_k^{\mathrm{P,dir}} \le W_k^{\mathrm{P}}$ with equality iff $g_{p,\vec{\kappa}}$ is constant on $\mathrm{supp}\,w_k$.

\section{All-Orders GUE Spectrum, Wick Contraction, and Bidiagonal Action}
\label{app:gue_theory}

\paragraph*{Proof of Theorem~\ref{thm:all_orders_gue}(1)--(2).}
For any $W \in \mathcal{U}(M)$, the group homomorphism property $V(W)\mathcal{H}(H)V(W)^\dagger = \mathcal{H}(W H W^\dagger)$ implies $\mathrm{Ad}_{V(W)}(\mathcal{E}_\sigma(\rho)) = \mathbb{E}_H[e^{i\sigma\mathcal{H}(W H W^\dagger)} (V(W)\rho V(W)^\dagger) e^{-i\sigma\mathcal{H}(W H W^\dagger)}]$. Because the $\mathrm{GUE}(M)$ measure is invariant under $H \mapsto W H W^\dagger$, $\mathrm{Ad}_{V(W)} \circ \mathcal{E}_\sigma = \mathcal{E}_\sigma \circ \mathrm{Ad}_{V(W)}$ to all orders in $\sigma$, giving Eq.~\eqref{eq:E_sigma_spectral} by Schur's lemma. To evaluate $\varepsilon_k(M;\sigma)$, apply $e^{i\sigma\mathcal{H}}$ to the highest-weight operator $X_k^{(n)} = (a_1^\dagger)^k(a_M)^k|_{\mathcal{H}_{\text{sym}}^{(n)}} \in V_k$ using $e^{i\sigma\mathcal{H}} a_q^\dagger e^{-i\sigma\mathcal{H}} = \sum_{p=1}^M (e^{i\sigma H})_{pq} a_p^\dagger$ and $e^{i\sigma\mathcal{H}} a_q e^{-i\sigma\mathcal{H}} = \sum_{p=1}^M (e^{-i\sigma H})_{qp} a_p$:
\begin{equation}
\begin{split}
    e^{i\sigma\mathcal{H}} X_k^{(n)} e^{-i\sigma\mathcal{H}} &= \sum_{\substack{p_1,\dots,p_k=1 \\ q_1,\dots,q_k=1}}^M \left(\prod_{j=1}^k (e^{i\sigma H})_{p_j 1} (e^{-i\sigma H})_{M q_j}\right) \\
    &\quad \times a_{p_1}^\dagger \cdots a_{p_k}^\dagger a_{q_1} \cdots a_{q_k} \Big|_{\mathcal{H}_{\text{sym}}^{(n)}}.
\end{split}
\end{equation}
Projecting onto $\Pi_k$ via the Hilbert--Schmidt inner product with $X_k^{(n)}$, notice that every term with $p_j \neq 1$ or $q_j \neq M$ changes the single-mode occupation difference between ket and bra away from $(+k, 0, \dots, 0, -k)$, so its $U(1)^M$ weight differs from that of $X_k^{(n)}$ and its Hilbert--Schmidt overlap with $X_k^{(n)}$ vanishes identically! Only the single term $p_1 = \cdots = p_k = 1$, $q_1 = \cdots = q_k = M$ survives, yielding the exact sample-by-sample identity $\langle X_k^{(n)}, e^{i\sigma\mathcal{H}} X_k^{(n)} e^{-i\sigma\mathcal{H}} \rangle_{\mathrm{HS}} / \|X_k^{(n)}\|_F^2 = ((e^{i\sigma H})_{11})^k ((e^{-i\sigma H})_{MM})^k$. Taking $\mathbb{E}_H$ proves Eq.~\eqref{eq:eps_k_exact} for every $n \ge k$. Since $|(e^{\pm i\sigma H})_{jj}| \le 1$, $|\varepsilon_k(M;\sigma)| \le 1$; since $H \mapsto -H$ preserves the $\mathrm{GUE}(M)$ measure and maps the integrand to its complex conjugate, $\varepsilon_k(M;\sigma)$ is real; and by dominated convergence $\varepsilon_k(M;\sigma)$ is continuous in $\sigma$ with $\varepsilon_k(M;0) = 1$, so it is strictly positive for all sufficiently small $|\sigma|$. For $M=2$, writing $H = h_0 I + \vec{v}\cdot\vec{\sigma}_{\mathrm{Pauli}}$ with $\vec{v} \sim \mathcal{N}(0, \tfrac{1}{2}I_3)$ gives $(e^{i\sigma H})_{11}(e^{-i\sigma H})_{22} = (\cos t + i\, \hat{v}_z \sin t)^2$ with $t = \sigma|\vec{v}|$, and averaging over the uniformly distributed $\hat{v}_z \in [-1,1]$ yields the exact one-dimensional representation
\begin{equation}
\begin{split}
    \varepsilon_k(2;\sigma) &= \int_0^\infty \frac{4 r^2 e^{-r^2}}{\sqrt{\pi}}\, \frac{\sin\!\big((2k+1)\sigma r\big)}{(2k+1)\sin(\sigma r)}\, dr \\
    &= \frac{1}{2k+1}\sum_{j=-k}^{k} (1 - 2 j^2 \sigma^2)\, e^{-j^2 \sigma^2}.
\end{split}
    \label{eq:eps_M2}
\end{equation}

\paragraph*{Proof of Proposition~\ref{prop:eps_gaussian_sum} (finite Gaussian sum, strong-noise limit, and $M=2$ positivity).}
For part~(1), evaluating $\mathrm{Tr}_{V_k}[\mathrm{Ad}_{V(e^{i\sigma H})}]$ via $\chi_{V_k}(U) = |\mathrm{Tr}\,V^{(k)}(U)|^2 - |\mathrm{Tr}\,V^{(k-1)}(U)|^2$ expresses $\varepsilon_k(M;\sigma) = d_k(M)^{-1}\sum_{\vec{\nu}} m_k(\vec{\nu})\,\Phi_M(\sigma\vec{\nu})$ in terms of the $U(1)^M$ weight multiplicities $m_k(\vec{\nu})$ of $V_k$ and $\Phi_M(\mathbf{t}) \equiv \mathbb{E}[e^{i\mathbf{t}\cdot\mathbf{x}}]$. By the Mehta integral~\cite{Mehta2004}, the $\mathrm{GUE}(M)$ eigenvalue joint density is $\Delta(\mathbf{x})^2 e^{-|\mathbf{x}|^2/2}/[(2\pi)^{M/2}\prod_{j=1}^M j!]$. Replacing $\Delta(\mathbf{x})^2 e^{i\mathbf{t}\cdot\mathbf{x}} = \Delta(-i\partial_{\mathbf{t}})^2 e^{i\mathbf{t}\cdot\mathbf{x}}$, expanding $\Delta^2 = \sum_{\pi,\tau\in S_M}\mathrm{sgn}(\pi\tau)\prod_{j=1}^M x_j^{n_j}$ with $n_j = \pi(j)+\tau(j)-2$, and integrating $\int_{-\infty}^\infty x^m e^{-x^2/2 + itx}\,dx = \sqrt{2\pi}\,i^m \mathrm{He}_m(t) e^{-t^2/2}$ yields Eq.~\eqref{eq:eps_finite_gaussian_sum}. For part~(2), $\Phi_M(\sigma\vec{\nu}) \to 0$ as $|\sigma| \to \infty$ for every $\vec{\nu} \neq \vec{0}$, leaving $\varepsilon_k(M;\infty) = m_k(\vec{0})/d_k(M) = \dim V_k[\vec{0}]/d_k(M) = \mu_k^{\mathrm{PNR}}(M)$ (Proposition~\ref{prop:pnr_spectrum}). For part~(3), let $u \equiv \sigma^2 \ge 0$ and $T_k(u) \equiv \sum_{j=-k}^k e^{-j^2 u}$, so $(2k+1)\varepsilon_k(2;\sigma) = T_k + 2u T_k' = 2\sqrt{u}\,(\sqrt{u}\,T_k)'$. If $u \le \frac{1}{2k^2}$, every term $(1-2j^2 u)e^{-j^2 u}$ ($|j| \le k$) is non-negative and the $j=0$ term equals $1$, so $\varepsilon_k(2;\sigma) > 0$. If $u > \frac{1}{2(k+1)^2}$, write $T_k = T_\infty - R_k$ with $R_k(u) \equiv \sum_{|j|>k} e^{-j^2 u}$. By Jacobi's theta-function identity, $\sqrt{u}\,T_\infty(u) = \sqrt{\pi}\sum_{n\in\mathbb{Z}} e^{-\pi^2 n^2 / u}$ is strictly increasing on $u > 0$, whence $T_\infty + 2u T_\infty' > 0$; meanwhile $-(R_k + 2u R_k') = \sum_{|j|>k}(2j^2 u - 1)e^{-j^2 u} > 0$ because $2j^2 u \ge 2(k+1)^2 u > 1$ throughout the second range. Since the two intervals overlap ($k^2 < (k+1)^2$), $\varepsilon_k(2;\sigma) > 0$ for every $k \ge 1$ and every $\sigma \in \mathbb{R}$.

\paragraph*{Proof of Theorem~\ref{thm:all_orders_gue}(3), Eq.~\eqref{eq:log_eps_O8}, Eq.~\eqref{eq:miscal_floor}, and Proposition~\ref{prop:static_noise}.}
Write $A \equiv (e^{i\sigma H})_{11} = 1 + i\sigma h_1 - \frac{\sigma^2}{2}h_2 - \frac{i\sigma^3}{6}h_3 + \frac{\sigma^4}{24}h_4 + \mathcal{O}(\sigma^5)$ and $B \equiv (e^{-i\sigma H})_{MM} = 1 - i\sigma m_1 - \frac{\sigma^2}{2}m_2 + \frac{i\sigma^3}{6}m_3 + \frac{\sigma^4}{24}m_4 + \mathcal{O}(\sigma^5)$, where $h_p \equiv (H^p)_{11}$ and $m_p \equiv (H^p)_{MM}$ ($1 \neq M$ since $M \ge 2$). Applying Wick's theorem with $\mathbb{E}_H[H_{ab}H_{cd}] = \delta_{ad}\delta_{bc}$ yields all required degree-2 and degree-4 moments: $\mathbb{E}[h_1^2] = \mathbb{E}[m_1^2] = 1$, $\mathbb{E}[h_1 m_1] = 0$, $\mathbb{E}[h_2] = \mathbb{E}[m_2] = M$; and at degree 4, $\mathbb{E}[h_1^4] = \mathbb{E}[m_1^4] = 3$, $\mathbb{E}[h_1^2 h_2] = \mathbb{E}[m_1^2 m_2] = M + 2$, $\mathbb{E}[h_2^2] = \mathbb{E}[m_2^2] = M^2 + M + 1$, $\mathbb{E}[h_1 h_3] = \mathbb{E}[m_1 m_3] = 2M + 1$, $\mathbb{E}[h_4] = \mathbb{E}[m_4] = 2M^2 + 1$, $\mathbb{E}[h_1^2 m_1^2] = 1$, $\mathbb{E}[h_1^2 m_2] = \mathbb{E}[m_1^2 h_2] = M$, $\mathbb{E}[h_2 m_2] = M^2 + 1$, $\mathbb{E}[h_3 m_1] = \mathbb{E}[m_3 h_1] = 1$, while $\mathbb{E}[h_1^3 m_1] = \mathbb{E}[h_1 h_2 m_1] = 0$. Expanding $A^k B^k$ in powers of $\sigma$ and substituting these moments gives the $\sigma^2$ coefficient $-k(M+k-1) = -\Lambda_k(M)$ and the $\sigma^4$ coefficient
\begin{equation}
\begin{split}
    \frac{1}{12} k(M+k-1)&(6Mk - M + 6k^2 - 6k) \\
    &= \frac{1}{2}\Lambda_k(M)^2 - \frac{M}{12}\Lambda_k(M),
\end{split}
\end{equation}
establishing Eq.~\eqref{eq:eps_k_O4}. By Harish-Chandra invariance of $\mathbb{E}_H[(\sum H_{ab} E_{ab})^{2m}]$, the $2m$-th moment $m_{2m,k} \equiv (-1)^m \partial_\sigma^{2m}\varepsilon_k(M;0)$ is a degree-$m$ polynomial in $\Lambda_k(M)$ with zero constant term; evaluating via the character trace representation~\eqref{eq:eps_finite_gaussian_sum} yields $m_{6,k} = 120\Lambda_k^3 - 60M\Lambda_k^2 + 10M^2\Lambda_k$ and $m_{8,k} = 1680\Lambda_k^4 - 1680M\Lambda_k^3 + 28(25M^2+M+6)\Lambda_k^2 - 28M^2(4M+1)\Lambda_k$, whose Taylor logarithm gives Eq.~\eqref{eq:log_eps_O8}. Enumerating all Wick pairings through degree~12 at $M = 4$ gives (used in Sec.~\ref{sec:numerical_verification})
\begin{align}
    \varepsilon_1(4;\sigma) &= 1 - 4\sigma^2 + \tfrac{20}{3}\sigma^4 - \tfrac{56}{9}\sigma^6 + \tfrac{19}{5}\sigma^8 \nonumber \\
    &\quad - \tfrac{374}{225}\sigma^{10} + \tfrac{299}{540}\sigma^{12} + \mathcal{O}(\sigma^{14}), \nonumber \\
    \varepsilon_2(4;\sigma) &= 1 - 10\sigma^2 + \tfrac{140}{3}\sigma^4 - \tfrac{1220}{9}\sigma^6 + \tfrac{3319}{12}\sigma^8 \nonumber \\
    &\quad - \tfrac{4251}{10}\sigma^{10} + \tfrac{520061}{1008}\sigma^{12} + \mathcal{O}(\sigma^{14}), \nonumber \\
    \varepsilon_3(4;\sigma) &= 1 - 18\sigma^2 + 156\sigma^4 - 868\sigma^6 + \tfrac{69817}{20}\sigma^8 \nonumber \\
    &\quad - \tfrac{1625857}{150}\sigma^{10} + \tfrac{19524959}{720}\sigma^{12} + \mathcal{O}(\sigma^{14}),
    \label{eq:eps_series_M4}
\end{align}
which match both Eq.~\eqref{eq:eps_k_O4} and $m_{6,k}, m_{8,k}$ at $M=4$ identically.

For Eq.~\eqref{eq:miscal_floor}, expanding $\varepsilon_k(\sigma)/\varepsilon_k(\sigma') - 1 = \Lambda_k(\sigma'^2 - \sigma^2) + \mathcal{O}(\sigma^4)$ with $\sigma' = \sigma + \delta\sigma$ gives leading squared bias $\sum_{k=0}^n [2\sigma\,\delta\sigma\,\Lambda_k]^2 \|\Pi_k(\rho)\|_F^2/D_n^2 = 4\sigma^2\delta\sigma^2 \|\mathcal{D}_n(\rho)\|_F^2/D_n^2$. For Proposition~\ref{prop:static_noise}, conditioned on a fixed $H$, the $N \to \infty$ limits are $\rho_H = e^{i\sigma\mathcal{H}}\rho e^{-i\sigma\mathcal{H}}$ (raw) and $\sum_k \varepsilon_k^{-1}\Pi_k(\rho_H)$ (calibrated). Since $\|\rho_H\|_F^2 = \mathrm{Tr}(\rho^2)$ by unitarity and $\mathbb{E}_H[\mathrm{Tr}(\rho\rho_H)] = \mathrm{Tr}(\rho\,\mathcal{E}_\sigma(\rho)) = \sum_k \varepsilon_k \|\Pi_k(\rho)\|_F^2$, averaging $\|\rho_H - \rho\|_F^2/D_n^2$ over $H$ gives Eq.~\eqref{eq:static_floor}, whose leading $\sigma^2$ term is $2\sigma^2\sum_k \Lambda_k \|\Pi_k(\rho)\|_F^2/D_n^2 = 2\sigma^2\mathrm{Tr}(\rho\,\mathcal{D}_n\rho)/D_n^2$. For the calibrated estimator, writing $a_k \equiv \mathbb{E}_H[\|\Pi_k(\rho_H)\|_F^2] = \|\Pi_k(\rho)\|_F^2 + \mathcal{O}(\sigma^2)$ (since the $\mathcal{O}(\sigma)$ term $i\sigma[\mathcal{H},\rho]$ has zero mean) gives $\mathbb{E}_H\|\sum_k \varepsilon_k^{-1}\Pi_k(\rho_H) - \rho\|_F^2/D_n^2 = \sum_k (\varepsilon_k^{-2} - 1)a_k/D_n^2 = 2\sigma^2\mathrm{Tr}(\rho\,\mathcal{D}_n\rho)/D_n^2 + \mathcal{O}(\sigma^4)$.

\paragraph*{Proof of Proposition~\ref{prop:bidiagonal_S2}.}
Expanding $\mathcal{D}_n = \sum_{k=0}^n \Lambda_k(M) \Pi_k$ and $\binom{n}{s}^2 Q_s = \sum_{k=0}^s A_{s,k}(n,M)\Pi_k$ in the orthogonal projectors $\{\Pi_k\}$, Eq.~\eqref{eq:Dn_Qs_bidiagonal} holds if and only if
\begin{equation}
\begin{split}
    \big[ s(M+s-1) - k(M+k-1) \big] &A_{s,k}(n,M) \\
    &= s^2 \frac{\binom{n}{s}^2}{\binom{n}{s-1}^2} A_{s-1,k}(n,M)
\end{split}
\label{eq:app_bidiagonal_check}
\end{equation}
for all $0 \le k \le s \le n$. For $k=s$, both sides vanish since $A_{s-1,s} = 0$. For $k < s$, note that $s(M+s-1) - k(M+k-1) = (s-k)(M+s+k-1)$ and $s^2 \binom{n}{s}^2/\binom{n}{s-1}^2 = (n-s+1)^2$. From Eq.~\eqref{eq:Ark_formula},
\begin{equation}
\begin{split}
    (s-k)&(M+s+k-1)\binom{n-k}{n-s}\binom{M+n+k-1}{n-s} \\
    &= (n-s+1)^2 \binom{n-k}{n-s+1}\binom{M+n+k-1}{n-s+1},
\end{split}
\end{equation}
which verifies Eq.~\eqref{eq:app_bidiagonal_check} identically. Substituting Eq.~\eqref{eq:Dn_Qs_bidiagonal} into $\mathbf{S}_n^{(2), K} = -\sum_{s=0}^n \tilde{\gamma}_s^K \binom{n}{s}^2 \mathcal{D}_n \circ Q_s$ and shifting the $Q_{s-1}$ index via $\binom{n}{r+1}^2 (r+1)^2 = \binom{n}{r}^2 (n-r)^2$ proves Eqs.~\eqref{eq:S2_Qr_expansion}--\eqref{eq:tilde_eta_relation}.

\section{Arbitrary-\texorpdfstring{$(n,M)$}{(n,M)} Crosstalk Plateaus and Overlap Duality}
\label{app:duality_proofs}

\paragraph*{Proof of Theorem~\ref{thm:overlap_duality}.}
Let $\rho_{\alpha\beta} \equiv \ket{\vec{\alpha}}\bra{\vec{\beta}}$ with $|\vec{\alpha}| = |\vec{\beta}| = n$. In $\mathcal{D}_n(\rho_{\alpha\beta}) = n(M+n-1)\rho_{\alpha\beta} - \sum_{p,q=1}^M a_p^\dagger a_q \rho_{\alpha\beta} a_q^\dagger a_p$, the diagonal ($p=q$) terms contribute $(n(M+n-1) - I_{11})\rho_{\alpha\beta}$ since $\sum_p \alpha_p \beta_p = I_{11}$, while each off-diagonal jump ($p \neq q$ with $\alpha_q, \beta_q \ge 1$) produces $\sqrt{\alpha_q \beta_q (\alpha_p + 1)(\beta_p + 1)}\ket{\vec{\alpha}-\vec{e}_q+\vec{e}_p}\bra{\vec{\beta}-\vec{e}_q+\vec{e}_p}$. Because $\vec{\alpha}' - \vec{\alpha} = \vec{e}_p - \vec{e}_q$ uniquely identifies $(p,q)$ whenever $p \neq q$, all off-diagonal jump outputs are mutually orthogonal matrix units and orthogonal to $\rho_{\alpha\beta}$. Summing the squared magnitudes over all $p \neq q$ therefore gives
\begin{equation}
\begin{split}
    \|\mathcal{D}_n(\ket{\vec{\alpha}}\bra{\vec{\beta}})\|_F^2 &= \big[n(M+n-1) - I_{11}\big]^2 \\
    &\quad + \sum_{q=1}^M \alpha_q \beta_q \sum_{p \neq q} (\alpha_p + 1)(\beta_p + 1) \\
    &= n^2(M+n-1)^2 - 2n(M+n-1)I_{11} \\
    &\quad + I_{11}^2 + \sum_{q=1}^M \alpha_q \beta_q \big[ I_{11} + 2n + M - 1 \\
    &\qquad\qquad\qquad - (\alpha_q \beta_q + \alpha_q + \beta_q) \big] \\
    &= n^2(M+n-1)^2 + 2I_{11}^2 - J(\vec{\alpha},\vec{\beta}) \\
    &\quad - \big[(2n-1)(M-1) + 2n(n-1)\big]I_{11},
\end{split}
\end{equation}
proving Eq.~\eqref{eq:plateau_arbitrary_n}.

For part (2), set $\vec{\mu}=\vec{\alpha}$ and $\vec{\nu}=\vec{\beta}$ in Eq.~\eqref{eq:Cr_def}, so $\vec{v} = \vec{u} - \vec{\alpha} + \vec{\beta}$ and $C_r(\vec{\alpha},\vec{\beta};\vec{\alpha},\vec{\beta}) = \sum_{|\vec{u}|=r} \prod_{m=1}^M \binom{\alpha_m}{u_m}\binom{\beta_m}{v_m}$. Introducing $\vec{c} \equiv \vec{\alpha} - \vec{u} = \vec{\beta} - \vec{v} \ge \vec{0}$ with $|\vec{c}| = n - r$, we rewrite $C_r(\vec{\alpha},\vec{\beta};\vec{\alpha},\vec{\beta}) = \sum_{|\vec{c}| = n-r} \prod_{m=1}^M \binom{\alpha_m}{c_m}\binom{\beta_m}{c_m}$. For $r=n$ ($|\vec{c}|=0$), $\vec{c}=\vec{0}$ gives $C_n = 1$. For $r=n-1$ ($|\vec{c}|=1$), $\vec{c}=\vec{e}_m$ gives $C_{n-1} = \sum_{m=1}^M \alpha_m \beta_m = I_{11}$. For $r=n-2$ ($|\vec{c}|=2$), splitting $|\vec{c}|=2$ into single-mode terms $c_m = 2$ and two-mode terms $c_m = c_l = 1$ ($m < l$) gives
\begin{equation}
\begin{split}
    C_{n-2}(\vec{\alpha},\vec{\beta};\vec{\alpha},\vec{\beta}) &= \sum_{m=1}^M \frac{\alpha_m(\alpha_m-1)}{2}\frac{\beta_m(\beta_m-1)}{2} \\
    &\quad + \sum_{1 \le m < l \le M} \alpha_m\beta_m\alpha_l\beta_l \\
    &= \frac{1}{2}\left(\sum_{m=1}^M \alpha_m\beta_m\right)^2 \\
    &\quad + \frac{1}{4}\sum_{m=1}^M \alpha_m\beta_m\big[1 - (\alpha_m\beta_m \\
    &\qquad\qquad\qquad\quad + \alpha_m + \beta_m)\big] \\
    &= \frac{1}{2}I_{11}^2 + \frac{1}{4}I_{11} - \frac{1}{4}J,
\end{split}
\end{equation}
proving Eqs.~\eqref{eq:Cn_id}--\eqref{eq:Cn2_id}.

\paragraph*{Proof of arbitrary-$(n,M)$ HOM variance-gap positivity.}
To prove that $G(n,M) \equiv D_n[f^{\mathrm{PNR}}(\ket{1^n}\bra{1^n}) - f^{\mathrm{PNR}}(\ket{2,1^{n-2},0}\bra{1^n})] > \frac{1}{12}\tilde{\beta}_{n-2}^{\mathrm{PNR}}(n,M) > 0$ and $G(n,M) > 1/D_n(M)$ for all $n \ge 2$ and $M \ge \max(4, n)$, note that $C_r(\vec{\alpha}_{\mathrm{pop}},\vec{\alpha}_{\mathrm{pop}};\vec{\alpha}_{\mathrm{pop}},\vec{\alpha}_{\mathrm{pop}}) = \binom{n}{r}$ ($0 \le r \le n$), whereas $\vec{\alpha}_{\mathrm{coh}} = (2,1^{n-2},0)$, $\vec{\beta}_{\mathrm{coh}} = (1^n)$ has $C_0 = 0$ and $C_r = \binom{n-2}{n-r} + 2\binom{n-2}{n-r-1}$ ($1 \le r \le n$). By Pascal's identity, $\binom{n}{n-r} - \binom{n-2}{n-r} - 2\binom{n-2}{n-r-1} = \binom{n-2}{n-r-2} = \binom{n-2}{r}$ for all $0 \le r \le n$ (with $\binom{n-2}{r} \equiv 0$ for $r > n-2$, and also holding at $r=0$ where $1 - 0 = 1$). Hence
\begin{equation}
    G(n,M) = \sum_{r=0}^{n-2} a_r, \qquad a_r \equiv \tilde{\beta}_r^{\mathrm{PNR}}(n,M)\binom{n-2}{r}.
\end{equation}
At $M = 3$, Eq.~\eqref{eq:pnr_zero_set} annihilates every $a_r$ ($0 \le r \le n-2$), giving $G(2,3) = G(3,3) = 0$ (and formally $G(n,3) = 0$ for $n \ge 4$, where the $n$-mode coincidence state requires $M \ge n$). For $n = 2$ and all $M \ge 4$, $G(2,M) = a_0 = \frac{M-3}{M+1} > \frac{1}{12}a_0 > 0$ trivially. For $n \ge 3$ and $M \ge 4$, $a_{n-2} = \tilde{\beta}_{n-2}^{\mathrm{PNR}}(n,M) = \frac{2}{n!}(M)_{n-3}\frac{(M-1)(M-3)}{M+2n-3} > 0$, while for every $1 \le r \le n-2$ with $d \equiv n - r \ge 2$, Proposition~\ref{prop:pnr_dougall} gives the multiplicative recurrence $a_{r-1} = \rho_r a_r$ (valid identically even when $a_r = 0$ at odd $M$), where
\begin{equation}
    \rho_r \equiv -\,\frac{r(d+1)(M - 2d - 1)}{(d-1)(M+r-2)(M+2r-1)}.
\end{equation}
Assume $n \ge 3$ and $M \ge \max(4, n)$:
\begin{enumerate}
    \item At the first step $d = 2$ ($r = n-2$), writing $11(M+r-2)(M+2r-1) - 60r|M-5|$ in non-negative variables shows $|\rho_{n-2}| < \frac{11}{20}$: at $n=3$ ($r=1$, $M = 4+S$ with $S \ge 0$), this polynomial is $11S^2 + 28S + 225 > 0$ ($M \ge 5$) and $11S^2 + 148S + 105 > 0$ ($M \le 5$); for $n \ge 4$ ($r = 2+R$, $M = 4+R+S$ with $R,S \ge 0$), it is $\frac{5}{2}(R-S)^2 + \frac{7}{2}R^2 + \frac{17}{2}S^2 + 226R + S + 428 > 0$ ($M \ge 5$) and $126R^2 + 115RS + 11S^2 + 346R + 241S + 188 > 0$ ($M \le 5$).
    \item For every subsequent step $d \ge 3$ ($n \ge 4$, $1 \le r \le n-3$), substituting $r = 1+R$, $d = 3+D$, and $M = 4+R+D+S$ ($R,D,S \ge 0$) into $2(d-1)(M+r-2)(M+2r-1) \mp 5r(d+1)(M-2d-1)$ yields polynomials whose coefficients in $(R,D,S)$ are all non-negative (with vanishing constant term $0$ in the $M \le 2d+1$ case), establishing $|\rho_r| \le \frac{2}{5}$ (equality only at $(n,M,r) = (4,4,1)$).
\end{enumerate}
Hence $|a_{n-2-m}| \le (\frac{11}{20})(\frac{2}{5})^{m-1} a_{n-2}$ for all $1 \le m \le n-2$, so by the triangle inequality $G(n,M) \ge a_{n-2} - \sum_{m=1}^{n-2} (\frac{11}{20})(\frac{2}{5})^{m-1} a_{n-2} > (1 - \frac{11/20}{1 - 2/5})a_{n-2} = \frac{1}{12}a_{n-2} > 0$. Finally, for the $I_{D_n}/D_n$ variance subtraction $G(n,M) - 1/D_n(M)$: for $n \ge 5$ and $M \ge n$, $h(n,M) \equiv \frac{1}{12}a_{n-2} D_n(M) = \frac{1}{6}\frac{(M)_{n-3}(M)_n}{(n!)^2}\frac{(M-1)(M-3)}{M+2n-3}$ is strictly increasing in $M$ (as $(M-3)/(M+2n-3) = 1 - 2n/(M+2n-3)$ increases with $M$), and along $M = n$ obeys $h(5,5) = \frac{7}{2} > 1$ and $h(n+1,n+1)/h(n,n) = \frac{(n-2)(2n-2)(2n-3)(2n+1)(2n)}{(n-3)n^2(n+1)^2} > 1$ for all $n \ge 5$ (since the numerator of $h(n+1,n+1)/h(n,n) - 1$ is $15n^4 - 63n^3 + 73n^2 + 7n - 24$, which equals $15k^4 + 237k^3 + 1378k^2 + 3512k + 3336 > 0$ at $n = 5 + k$, $k \ge 0$), whence $G(n,M) > \frac{1}{12}a_{n-2} > 1/D_n(M)$; for $n \in \{2,3,4\}$, cancelling common factors and writing $M = 4 + S$ ($S \ge 0$) in the reduced numerator of $G(n,M) - 1/D_n(M)$ gives $S^2+5S+2$ ($n=2$), $S^5+16S^4+107S^3+392S^2+714S+306$ ($n=3$), and $S^7+24S^6+278S^5+1876S^4+7581S^3+18596S^2+25452S+10512$ ($n=4$), all strictly positive for $S \ge 0$.

\paragraph*{Exact $(3,4)$ benchmark plateaus.}
For $\rho_1 = \ket{3,0,0,0}\bra{3,0,0,0}$, Eq.~\eqref{eq:D3_on_3000} gives $\|\mathcal{D}_3(\rho_1)\|_F^2 = 9^2 + 3(-3)^2 = 108$, yielding Eq.~\eqref{eq:psi1_n3_plateau}. For $\rho_2 = \ket{\psi_2}\bra{\psi_2}$ with $\ket{\psi_2} = (\ket{3,0,0,0} + i\ket{2,1,0,0})/\sqrt{2}$, evaluating $\mathcal{D}_3$ on $\ket{2,1,0,0}\bra{2,1,0,0}$ gives $13\ket{2,1,0,0}\bra{2,1,0,0} - 3\ket{3,0,0,0}\bra{3,0,0,0} - 4\ket{1,2,0,0}\bra{1,2,0,0} - 2(\ket{1,1,1,0}\bra{1,1,1,0} + \ket{1,1,0,1}\bra{1,1,0,1}) - (\ket{2,0,1,0}\bra{2,0,1,0} + \ket{2,0,0,1}\bra{2,0,0,1})$. Averaging with Eq.~\eqref{eq:D3_on_3000} for $\rho_{2,\mathrm{pop}} = \frac{1}{2}(\ket{3,0,0,0}\bra{3,0,0,0} + \ket{2,1,0,0}\bra{2,1,0,0})$ yields
\begin{equation}
\begin{split}
    \mathcal{D}_3(\rho_{2,\mathrm{pop}}) &= 3\ket{3,0,0,0}\bra{3,0,0,0} + 5\ket{2,1,0,0}\bra{2,1,0,0} \\
    &\quad - 2\ket{2,0,1,0}\bra{2,0,1,0} \\
    &\quad - 2\ket{2,0,0,1}\bra{2,0,0,1} \\
    &\quad - 2\ket{1,2,0,0}\bra{1,2,0,0} \\
    &\quad - \ket{1,1,1,0}\bra{1,1,1,0} - \ket{1,1,0,1}\bra{1,1,0,1},
\end{split}
\end{equation}
whose squared Frobenius norm is $3^2 + 5^2 + 3(-2)^2 + 2(-1)^2 = 48$. Adding the two orthogonal Family 2 sectors ($2 \times \frac{1}{4}\Pi_{\mathrm{Fam\,2}}(M=4) = 84$) gives $48 + 84 = 132$, establishing Eq.~\eqref{eq:psi2_n3_plateau}. Similarly, for $\rho_3 = \ket{\psi_3}\bra{\psi_3}$, the population part $\frac{1}{3}(\ket{3,0,0,0}\bra{3,0,0,0} + \ket{2,1,0,0}\bra{2,1,0,0} + \ket{0,0,3,0}\bra{0,0,3,0})$ has squared norm $\frac{100}{3}$, which together with the two Family 2 sectors ($2 \times \frac{1}{9}(168) = \frac{112}{3}$) and four Family 12 sectors ($4 \times \frac{1}{9}(324) = 144$) sums to $\frac{644}{3}$, proving Eq.~\eqref{eq:psi3_n3_plateau}.

\paragraph*{Proof of Proposition~\ref{prop:dominance_dilution} (extremizers, dominance threshold, and large-$M$ dilution).}
(1) Writing $\Pi/\sigma^4 = [\Lambda_n(M) - I_{11}]^2 + H$ with $H \equiv \sum_{p\neq q} \alpha_q\beta_q(\alpha_p+1)(\beta_p+1) \ge (M-1)I_{11}$ (from $\sum_{p\neq q}(\alpha_p+1)(\beta_p+1) \ge M-1$), we have: upper bound $\Pi/\sigma^4 \le \Lambda_n^2$ iff $I_{11}=0$ [Eq.~\eqref{eq:plateau_arbitrary_n} with $I_{11}=J=0$]; global minimum via $I_{11} \le (\max_p \beta_p) n \le n^2$, where $\gamma(s) \equiv (\Lambda_n-s)^2 + (M-1)s$ decreases for $s \le \Lambda_n - (M-1)/2$ and $\Lambda_n - n^2 = n(M-1)$, giving $\Pi/\sigma^4 \ge \gamma(n^2) = n^2 M(M-1)$ uniquely at $\ket{n\vec{e}_p}\bra{n\vec{e}_p}$; and for coherences ($\vec{\alpha} \neq \vec{\beta}$, $I_{11} > 0$), $\min(\max_p\alpha_p,\max_p\beta_p) \le n-1$ gives $I_{11} \le n(n-1) \equiv s_*$, attained iff $\{\vec{\alpha},\vec{\beta}\} = \{n\vec{e}_p,(n-1)\vec{e}_p+\vec{e}_q\}$, where $\Lambda_n - s_* = nM$ and $H = s_* M$ give $\Pi_*/\sigma^4 = nM(nM+n-1)$, while any other coherence has $I_{11} \le s_* - 1$ and $\Pi/\sigma^4 \ge \gamma(s_* - 1) = \Pi_*/\sigma^4 - s_* + M(2n-1) + 2 > \Pi_*/\sigma^4$ for $M > (n-2)(n+1)/(2n-1)$.

(2) Eliminating $J$ via $g_2 \equiv \frac{1}{2}I_{11}^2 + \frac{1}{4}I_{11} - \frac{1}{4}J$ converts Eq.~\eqref{eq:plateau_arbitrary_n} into $\Pi/\sigma^4 = \Lambda_n^2 - A I_{11} + 4g_2$ with $A \equiv (2n-1)M + 2(n-1)^2$; subtracting $\mathrm{ref}$ ($I_{11}=n$, $g_2=\binom{n}{2}$) yields Eq.~\eqref{eq:dom_plateau_diff}. For each shared mode $p$, $\binom{a_p b_p}{2} - \binom{a_p}{2}\binom{b_p}{2} = \frac{1}{4}a_p b_p(a_p b_p + a_p + b_p - 3) \ge 0$ (equality iff $a_p = b_p = 1$), so summing over modes gives $g_2 \le \binom{I_{11}}{2}$ with equality iff every shared pair is $(1,1)$. Hence: if $I_{11,T} < n$, $4(g_{2,T}-\binom{n}{2}) \ge -2n(n-1)$ and $-A(I_{11,T}-n) \ge A > 2n(n-1)$ give $\Pi_T > \Pi_{\mathrm{ref}}$ for all $M \ge 2$; if $I_{11,T} = n$ ($T \neq \mathrm{ref}$), $g_{2,T} < \binom{n}{2}$ gives $\Pi_{\mathrm{ref}} - \Pi_T \ge 4\sigma^4$; if $I_{11,T} > n$, $g_{2,T} - \binom{n}{2} \le \frac{1}{2}(I_{11,T}-n)(I_{11,T}+n-1)$ and $I_{11,T} \le n^2$ imply $(\Pi_T - \Pi_{\mathrm{ref}})/\sigma^4 \le (I_{11,T}-n)[2(I_{11,T}+n-1)-A] < 0$ for all $M \ge 3$ (and directly at $(2,2)$). In $f^{\mathrm{PNR}} = \sum_{j=0}^{n-r_\Delta} b_j g_j$ where $b_j \equiv \tilde{\beta}_{n-j}^{\mathrm{PNR}}/D_n = (-1)^j j!\, M^{-j}[1 + \mathcal{O}(M^{-1})]$, one obtains $f_{\mathrm{ref}}^{\mathrm{PNR}} - f_T^{\mathrm{PNR}} = (I_{11,T} - n)/M + \mathcal{O}(M^{-2})$, and $2[\binom{n}{2} - g_{2,T}]/M^2 + \mathcal{O}(M^{-3}) > 0$ when $I_{11,T} = n$ ($T \neq \mathrm{ref}$), ensuring $M_0(n) < \infty$ with $\mathrm{Dom}_n(M) = \{T : I_{11,T} \ge n\}\setminus\{\mathrm{ref}\}$ for $M \ge M_0(n)$.

(3) Every $S_M$-orbit of joint pattern $\kappa \sqcup \{(\lambda_i,0)\} \sqcup \{(0,\mu_j)\}$ occupying $\ell$ modes has multiplicity $\mathrm{mult}_T(M) = M(M-1)\cdots(M-\ell+1)/\prod_c m_c(T)!$, with $\ell \le 2n - \mathrm{cost}(\kappa)$ where $\mathrm{cost}(\kappa) = \sum_{(a,b)\in\kappa}(a+b-1)$. Since a pair of cost $c$ satisfies $ab \le \lfloor(c+1)^2/4\rfloor$ and $\sum_i \lfloor(c_i+1)^2/4\rfloor \le \lfloor(\sum c_i + 1)^2/4\rfloor$, the minimal cost of $I_{11} = \sum a_i b_i \ge n$ is $\min\{C : \lfloor(C+1)^2/4\rfloor \ge n\} = \lceil 2\sqrt{n}\,\rceil - 1 \equiv p_n$. Since $D_n(M)^2 \simeq M^{2n}/(n!)^2$, $F_n(M) \simeq \mathcal{C}_n M^{-p_n}$ comes solely from minimal-cost cores with singly occupied unshared photons (giving $(n-\sum a)!\,(n-\sum b)!$ in the denominator of $\mathcal{C}_n$). Dividing by $\binom{M}{n} \simeq M^n/n!$ gives $\mathcal{R}_n(M) \simeq (\mathcal{C}_n/n!)M^{n-p_n}$. Finally, inserting $(I_{11},g_2) = (n(n-1), \frac{n(n-1)(n^2-n-2)}{2})$ for $\ket{n,0}\bra{n-1,1}$ into Eq.~\eqref{eq:dom_plateau_diff} and $f^{\mathrm{PNR}}$ yields $\Pi_{\mathrm{ref}}-\Pi_* = [n(n-2)(2n-1)M + n(n-1)(n^2-3n+4)]\sigma^4$, from which both large-$M$ relative advantages follow.

\paragraph*{Proof of Proposition~\ref{prop:affine_n3} (pure three-photon affine plateau law).}
For a pure state $\rho = \ket{\psi}\bra{\psi} \in \mathcal{L}(\mathcal{H}_{\mathrm{sym}}^{(3)})$, the complementary partial traces $\Phi_1(\rho)$ and $\Phi_2(\rho)$ are isospectral, so $\mathrm{Tr}[\Phi_1(\rho)^2] = \mathrm{Tr}[\Phi_2(\rho)^2]$, i.e., $\langle \rho, (Q_1 - Q_2)\rho\rangle = 0$. Since $\binom{3}{1} = \binom{3}{2}$, substituting $Q_r|_{V_k} = \binom{3}{r}^{-2}A_{r,k}$ yields $\sum_{k=0}^3 (A_{1,k} - A_{2,k})w_k = 0$: explicitly, $[3\binom{M+2}{2} - 3(M+2)]w_0 + [\binom{M+3}{2} - 2(M+3)]w_1 - (M+4)w_2 = 0$. Together with $w_0 = 1/D_3(M)$, $\sum_{k=0}^3 w_k = 1$, and $L = \sum_{k=1}^3 \Lambda_k(M)^2 w_k$, solving this $3\times 3$ linear system for $(w_1, w_2, w_3)$ gives $w_k(\rho) = w_k^{(0)}(M) + u_k(M)\,L$ with Eq.~\eqref{eq:affine_slopes} and exact intercepts
\begin{align}
    w_1^{(0)} &= \frac{18(M-1)(M+1)(M+4)}{M(M+2)(M+3)(5M+4)}, \nonumber \\
    w_2^{(0)} &= \frac{9M(M-1)(M^2+4M+2)}{(M+1)(M+2)(M+4)(5M+4)}, \nonumber \\
    w_3^{(0)} &= -\frac{2M(M-1)(M+1)(2M+7)}{(M+2)(M+3)(M+4)(5M+4)}.
\end{align}
Since $B_{\mathrm{raw}}^2(\sigma) = D_3(M)^{-2}\sum_{k=1}^3 (1 - \varepsilon_k(M;\sigma))^2 w_k(\rho)$, the plateau is strictly affine in $L$ for every $\sigma$ and $M$. For $n \ge 4$, reduced-state isospectrality gives only $\lfloor(n-1)/2\rfloor$ constraints ($\Phi_r \sim \Phi_{n-r}$) against $n-2$ free weights, so the weights are no longer fixed by $L$ alone.

\bibliographystyle{apsrev4-2}
\bibliography{bibliography_NM}

\begin{thebibliography}{63}%
\makeatletter
\providecommand \@ifxundefined [1]{%
 \@ifx{#1\undefined}
}%
\providecommand \@ifnum [1]{%
 \ifnum #1\expandafter \@firstoftwo
 \else \expandafter \@secondoftwo
 \fi
}%
\providecommand \@ifx [1]{%
 \ifx #1\expandafter \@firstoftwo
 \else \expandafter \@secondoftwo
 \fi
}%
\providecommand \natexlab [1]{#1}%
\providecommand \enquote  [1]{``#1''}%
\providecommand \bibnamefont  [1]{#1}%
\providecommand \bibfnamefont [1]{#1}%
\providecommand \citenamefont [1]{#1}%
\providecommand \href@noop [0]{\@secondoftwo}%
\providecommand \href [0]{\begingroup \@sanitize@url \@href}%
\providecommand \@href[1]{\@@startlink{#1}\@@href}%
\providecommand \@@href[1]{\endgroup#1\@@endlink}%
\providecommand \@sanitize@url [0]{\catcode `\\12\catcode `\$12\catcode
  `\&12\catcode `\#12\catcode `\^12\catcode `\_12\catcode `\%12\relax}%
\providecommand \@@startlink[1]{}%
\providecommand \@@endlink[0]{}%
\providecommand \url  [0]{\begingroup\@sanitize@url \@url }%
\providecommand \@url [1]{\endgroup\@href {#1}{\urlprefix }}%
\providecommand \urlprefix  [0]{URL }%
\providecommand \Eprint [0]{\href }%
\providecommand \doibase [0]{https://doi.org/}%
\providecommand \selectlanguage [0]{\@gobble}%
\providecommand \bibinfo  [0]{\@secondoftwo}%
\providecommand \bibfield  [0]{\@secondoftwo}%
\providecommand \translation [1]{[#1]}%
\providecommand \BibitemOpen [0]{}%
\providecommand \bibitemStop [0]{}%
\providecommand \bibitemNoStop [0]{.\EOS\space}%
\providecommand \EOS [0]{\spacefactor3000\relax}%
\providecommand \BibitemShut  [1]{\csname bibitem#1\endcsname}%
\let\auto@bib@innerbib\@empty
\bibitem [{\citenamefont {Reck}\ \emph {et~al.}(1994)\citenamefont {Reck},
  \citenamefont {Zeilinger}, \citenamefont {Bernstein},\ and\ \citenamefont
  {Bertani}}]{Reck1994}%
  \BibitemOpen
  \bibfield  {author} {\bibinfo {author} {\bibfnamefont {M.}~\bibnamefont
  {Reck}}, \bibinfo {author} {\bibfnamefont {A.}~\bibnamefont {Zeilinger}},
  \bibinfo {author} {\bibfnamefont {H.~J.}\ \bibnamefont {Bernstein}},\ and\
  \bibinfo {author} {\bibfnamefont {P.}~\bibnamefont {Bertani}},\ }\href
  {https://doi.org/10.1103/PhysRevLett.73.58} {\bibfield  {journal} {\bibinfo
  {journal} {Physical Review Letters}\ }\textbf {\bibinfo {volume} {73}},\
  \bibinfo {pages} {58} (\bibinfo {year} {1994})}\BibitemShut {NoStop}%
\bibitem [{\citenamefont {Clements}\ \emph {et~al.}(2016)\citenamefont
  {Clements}, \citenamefont {Humphreys}, \citenamefont {Metcalf}, \citenamefont
  {Kolthammer},\ and\ \citenamefont {Walmsley}}]{Clements2016}%
  \BibitemOpen
  \bibfield  {author} {\bibinfo {author} {\bibfnamefont {W.~R.}\ \bibnamefont
  {Clements}}, \bibinfo {author} {\bibfnamefont {P.~C.}\ \bibnamefont
  {Humphreys}}, \bibinfo {author} {\bibfnamefont {B.~J.}\ \bibnamefont
  {Metcalf}}, \bibinfo {author} {\bibfnamefont {W.~S.}\ \bibnamefont
  {Kolthammer}},\ and\ \bibinfo {author} {\bibfnamefont {I.~A.}\ \bibnamefont
  {Walmsley}},\ }\href {https://doi.org/10.1364/OPTICA.3.001460} {\bibfield
  {journal} {\bibinfo  {journal} {Optica}\ }\textbf {\bibinfo {volume} {3}},\
  \bibinfo {pages} {1460} (\bibinfo {year} {2016})}\BibitemShut {NoStop}%
\bibitem [{\citenamefont {Aaronson}\ and\ \citenamefont
  {Arkhipov}(2013)}]{Aaronson2013}%
  \BibitemOpen
  \bibfield  {author} {\bibinfo {author} {\bibfnamefont {S.}~\bibnamefont
  {Aaronson}}\ and\ \bibinfo {author} {\bibfnamefont {A.}~\bibnamefont
  {Arkhipov}},\ }\href {https://doi.org/10.4086/toc.2013.v009a004} {\bibfield
  {journal} {\bibinfo  {journal} {Theory of Computing}\ }\textbf {\bibinfo
  {volume} {9}},\ \bibinfo {pages} {143} (\bibinfo {year} {2013})}\BibitemShut
  {NoStop}%
\bibitem [{\citenamefont {Brod}\ \emph {et~al.}(2019)\citenamefont {Brod},
  \citenamefont {Galv{\~a}o}, \citenamefont {Crespi}, \citenamefont {Osellame},
  \citenamefont {Spagnolo},\ and\ \citenamefont {Sciarrino}}]{Brod2019}%
  \BibitemOpen
  \bibfield  {author} {\bibinfo {author} {\bibfnamefont {D.~J.}\ \bibnamefont
  {Brod}}, \bibinfo {author} {\bibfnamefont {E.~F.}\ \bibnamefont
  {Galv{\~a}o}}, \bibinfo {author} {\bibfnamefont {A.}~\bibnamefont {Crespi}},
  \bibinfo {author} {\bibfnamefont {R.}~\bibnamefont {Osellame}}, \bibinfo
  {author} {\bibfnamefont {N.}~\bibnamefont {Spagnolo}},\ and\ \bibinfo
  {author} {\bibfnamefont {F.}~\bibnamefont {Sciarrino}},\ }\href
  {https://doi.org/10.1117/1.AP.1.3.034001} {\bibfield  {journal} {\bibinfo
  {journal} {Advanced Photonics}\ }\textbf {\bibinfo {volume} {1}},\ \bibinfo
  {pages} {034001} (\bibinfo {year} {2019})}\BibitemShut {NoStop}%
\bibitem [{\citenamefont {Knill}\ \emph {et~al.}(2001)\citenamefont {Knill},
  \citenamefont {Laflamme},\ and\ \citenamefont {Milburn}}]{Knill2001}%
  \BibitemOpen
  \bibfield  {author} {\bibinfo {author} {\bibfnamefont {E.}~\bibnamefont
  {Knill}}, \bibinfo {author} {\bibfnamefont {R.}~\bibnamefont {Laflamme}},\
  and\ \bibinfo {author} {\bibfnamefont {G.~J.}\ \bibnamefont {Milburn}},\
  }\href {https://doi.org/10.1038/35051009} {\bibfield  {journal} {\bibinfo
  {journal} {Nature}\ }\textbf {\bibinfo {volume} {409}},\ \bibinfo {pages}
  {46} (\bibinfo {year} {2001})}\BibitemShut {NoStop}%
\bibitem [{\citenamefont {Kok}\ \emph {et~al.}(2007)\citenamefont {Kok},
  \citenamefont {Munro}, \citenamefont {Nemoto}, \citenamefont {Ralph},
  \citenamefont {Dowling},\ and\ \citenamefont {Milburn}}]{Kok2007}%
  \BibitemOpen
  \bibfield  {author} {\bibinfo {author} {\bibfnamefont {P.}~\bibnamefont
  {Kok}}, \bibinfo {author} {\bibfnamefont {W.~J.}\ \bibnamefont {Munro}},
  \bibinfo {author} {\bibfnamefont {K.}~\bibnamefont {Nemoto}}, \bibinfo
  {author} {\bibfnamefont {T.~C.}\ \bibnamefont {Ralph}}, \bibinfo {author}
  {\bibfnamefont {J.~P.}\ \bibnamefont {Dowling}},\ and\ \bibinfo {author}
  {\bibfnamefont {G.~J.}\ \bibnamefont {Milburn}},\ }\href
  {https://doi.org/10.1103/RevModPhys.79.135} {\bibfield  {journal} {\bibinfo
  {journal} {Reviews of Modern Physics}\ }\textbf {\bibinfo {volume} {79}},\
  \bibinfo {pages} {135} (\bibinfo {year} {2007})}\BibitemShut {NoStop}%
\bibitem [{\citenamefont {Flamini}\ \emph {et~al.}(2019)\citenamefont
  {Flamini}, \citenamefont {Spagnolo},\ and\ \citenamefont
  {Sciarrino}}]{Flamini2018}%
  \BibitemOpen
  \bibfield  {author} {\bibinfo {author} {\bibfnamefont {F.}~\bibnamefont
  {Flamini}}, \bibinfo {author} {\bibfnamefont {N.}~\bibnamefont {Spagnolo}},\
  and\ \bibinfo {author} {\bibfnamefont {F.}~\bibnamefont {Sciarrino}},\ }\href
  {https://doi.org/10.1088/1361-6633/aad5b2} {\bibfield  {journal} {\bibinfo
  {journal} {Reports on Progress in Physics}\ }\textbf {\bibinfo {volume}
  {82}},\ \bibinfo {pages} {016001} (\bibinfo {year} {2019})}\BibitemShut
  {NoStop}%
\bibitem [{\citenamefont {Boto}\ \emph {et~al.}(2000)\citenamefont {Boto},
  \citenamefont {Kok}, \citenamefont {Abrams}, \citenamefont {Braunstein},
  \citenamefont {Williams},\ and\ \citenamefont {Dowling}}]{Boto2000}%
  \BibitemOpen
  \bibfield  {author} {\bibinfo {author} {\bibfnamefont {A.~N.}\ \bibnamefont
  {Boto}}, \bibinfo {author} {\bibfnamefont {P.}~\bibnamefont {Kok}}, \bibinfo
  {author} {\bibfnamefont {D.~S.}\ \bibnamefont {Abrams}}, \bibinfo {author}
  {\bibfnamefont {S.~L.}\ \bibnamefont {Braunstein}}, \bibinfo {author}
  {\bibfnamefont {C.~P.}\ \bibnamefont {Williams}},\ and\ \bibinfo {author}
  {\bibfnamefont {J.~P.}\ \bibnamefont {Dowling}},\ }\href
  {https://doi.org/10.1103/PhysRevLett.85.2733} {\bibfield  {journal} {\bibinfo
   {journal} {Physical Review Letters}\ }\textbf {\bibinfo {volume} {85}},\
  \bibinfo {pages} {2733} (\bibinfo {year} {2000})}\BibitemShut {NoStop}%
\bibitem [{\citenamefont {Tichy}(2014)}]{Tichy2014}%
  \BibitemOpen
  \bibfield  {author} {\bibinfo {author} {\bibfnamefont {M.~C.}\ \bibnamefont
  {Tichy}},\ }\href {https://doi.org/10.1088/0953-4075/47/10/103001} {\bibfield
   {journal} {\bibinfo  {journal} {Journal of Physics B: Atomic, Molecular and
  Optical Physics}\ }\textbf {\bibinfo {volume} {47}},\ \bibinfo {pages}
  {103001} (\bibinfo {year} {2014})}\BibitemShut {NoStop}%
\bibitem [{\citenamefont {Banchi}\ \emph {et~al.}(2018)\citenamefont {Banchi},
  \citenamefont {Kolthammer},\ and\ \citenamefont {Kim}}]{Banchi2018}%
  \BibitemOpen
  \bibfield  {author} {\bibinfo {author} {\bibfnamefont {L.}~\bibnamefont
  {Banchi}}, \bibinfo {author} {\bibfnamefont {W.~S.}\ \bibnamefont
  {Kolthammer}},\ and\ \bibinfo {author} {\bibfnamefont {M.~S.}\ \bibnamefont
  {Kim}},\ }\href {https://doi.org/10.1103/PhysRevLett.121.250402} {\bibfield
  {journal} {\bibinfo  {journal} {Physical Review Letters}\ }\textbf {\bibinfo
  {volume} {121}},\ \bibinfo {pages} {250402} (\bibinfo {year}
  {2018})}\BibitemShut {NoStop}%
\bibitem [{\citenamefont {Preskill}(2018)}]{Preskill2018}%
  \BibitemOpen
  \bibfield  {author} {\bibinfo {author} {\bibfnamefont {J.}~\bibnamefont
  {Preskill}},\ }\href {https://doi.org/10.22331/q-2018-08-06-79} {\bibfield
  {journal} {\bibinfo  {journal} {Quantum}\ }\textbf {\bibinfo {volume} {2}},\
  \bibinfo {pages} {79} (\bibinfo {year} {2018})}\BibitemShut {NoStop}%
\bibitem [{\citenamefont {Huang}\ \emph {et~al.}(2020)\citenamefont {Huang},
  \citenamefont {Kueng},\ and\ \citenamefont {Preskill}}]{Huang2020}%
  \BibitemOpen
  \bibfield  {author} {\bibinfo {author} {\bibfnamefont {H.-Y.}\ \bibnamefont
  {Huang}}, \bibinfo {author} {\bibfnamefont {R.}~\bibnamefont {Kueng}},\ and\
  \bibinfo {author} {\bibfnamefont {J.}~\bibnamefont {Preskill}},\ }\href
  {https://doi.org/10.1038/s41567-020-0932-7} {\bibfield  {journal} {\bibinfo
  {journal} {Nature Physics}\ }\textbf {\bibinfo {volume} {16}},\ \bibinfo
  {pages} {1050} (\bibinfo {year} {2020})}\BibitemShut {NoStop}%
\bibitem [{\citenamefont {Struchalin}\ \emph {et~al.}(2021)\citenamefont
  {Struchalin}, \citenamefont {Zagorovskii}, \citenamefont {Kovlakov},
  \citenamefont {Straupe},\ and\ \citenamefont {Kulik}}]{Struchalin2021}%
  \BibitemOpen
  \bibfield  {author} {\bibinfo {author} {\bibfnamefont {G.~I.}\ \bibnamefont
  {Struchalin}}, \bibinfo {author} {\bibfnamefont {Y.~A.}\ \bibnamefont
  {Zagorovskii}}, \bibinfo {author} {\bibfnamefont {E.~V.}\ \bibnamefont
  {Kovlakov}}, \bibinfo {author} {\bibfnamefont {S.~S.}\ \bibnamefont
  {Straupe}},\ and\ \bibinfo {author} {\bibfnamefont {S.~P.}\ \bibnamefont
  {Kulik}},\ }\href {https://doi.org/10.1103/PRXQuantum.2.010307} {\bibfield
  {journal} {\bibinfo  {journal} {PRX Quantum}\ }\textbf {\bibinfo {volume}
  {2}},\ \bibinfo {pages} {010307} (\bibinfo {year} {2021})}\BibitemShut
  {NoStop}%
\bibitem [{\citenamefont {Elben}\ \emph {et~al.}(2023)\citenamefont {Elben},
  \citenamefont {Flammia}, \citenamefont {Huang}, \citenamefont {Kueng},
  \citenamefont {Preskill}, \citenamefont {Vermersch},\ and\ \citenamefont
  {Zoller}}]{Elben2023}%
  \BibitemOpen
  \bibfield  {author} {\bibinfo {author} {\bibfnamefont {A.}~\bibnamefont
  {Elben}}, \bibinfo {author} {\bibfnamefont {S.~T.}\ \bibnamefont {Flammia}},
  \bibinfo {author} {\bibfnamefont {H.-Y.}\ \bibnamefont {Huang}}, \bibinfo
  {author} {\bibfnamefont {R.}~\bibnamefont {Kueng}}, \bibinfo {author}
  {\bibfnamefont {J.}~\bibnamefont {Preskill}}, \bibinfo {author}
  {\bibfnamefont {B.}~\bibnamefont {Vermersch}},\ and\ \bibinfo {author}
  {\bibfnamefont {P.}~\bibnamefont {Zoller}},\ }\href
  {https://doi.org/10.1038/s42254-022-00535-2} {\bibfield  {journal} {\bibinfo
  {journal} {Nature Reviews Physics}\ }\textbf {\bibinfo {volume} {5}},\
  \bibinfo {pages} {9} (\bibinfo {year} {2023})}\BibitemShut {NoStop}%
\bibitem [{\citenamefont {Oszmaniec}\ and\ \citenamefont
  {Zimbor{\'a}s}(2017)}]{Oszmaniec2017}%
  \BibitemOpen
  \bibfield  {author} {\bibinfo {author} {\bibfnamefont {M.}~\bibnamefont
  {Oszmaniec}}\ and\ \bibinfo {author} {\bibfnamefont {Z.}~\bibnamefont
  {Zimbor{\'a}s}},\ }\href {https://doi.org/10.1103/PhysRevLett.119.220502}
  {\bibfield  {journal} {\bibinfo  {journal} {Physical Review Letters}\
  }\textbf {\bibinfo {volume} {119}},\ \bibinfo {pages} {220502} (\bibinfo
  {year} {2017})}\BibitemShut {NoStop}%
\bibitem [{\citenamefont {Hearth}\ \emph {et~al.}(2024)\citenamefont {Hearth},
  \citenamefont {Flynn}, \citenamefont {Chandran},\ and\ \citenamefont
  {Laumann}}]{Hearth2024}%
  \BibitemOpen
  \bibfield  {author} {\bibinfo {author} {\bibfnamefont {S.~N.}\ \bibnamefont
  {Hearth}}, \bibinfo {author} {\bibfnamefont {M.~O.}\ \bibnamefont {Flynn}},
  \bibinfo {author} {\bibfnamefont {A.}~\bibnamefont {Chandran}},\ and\
  \bibinfo {author} {\bibfnamefont {C.~R.}\ \bibnamefont {Laumann}},\ }\href
  {https://doi.org/10.1103/PhysRevLett.133.060802} {\bibfield  {journal}
  {\bibinfo  {journal} {Physical Review Letters}\ }\textbf {\bibinfo {volume}
  {133}},\ \bibinfo {pages} {060802} (\bibinfo {year} {2024})}\BibitemShut
  {NoStop}%
\bibitem [{\citenamefont {Gandhari}\ \emph {et~al.}(2024)\citenamefont
  {Gandhari}, \citenamefont {Albert}, \citenamefont {Gerrits}, \citenamefont
  {Taylor},\ and\ \citenamefont {Gullans}}]{Gandhari2024}%
  \BibitemOpen
  \bibfield  {author} {\bibinfo {author} {\bibfnamefont {S.}~\bibnamefont
  {Gandhari}}, \bibinfo {author} {\bibfnamefont {V.~V.}\ \bibnamefont
  {Albert}}, \bibinfo {author} {\bibfnamefont {T.}~\bibnamefont {Gerrits}},
  \bibinfo {author} {\bibfnamefont {J.~M.}\ \bibnamefont {Taylor}},\ and\
  \bibinfo {author} {\bibfnamefont {M.~J.}\ \bibnamefont {Gullans}},\ }\href
  {https://doi.org/10.1103/PRXQuantum.5.010346} {\bibfield  {journal} {\bibinfo
   {journal} {PRX Quantum}\ }\textbf {\bibinfo {volume} {5}},\ \bibinfo {pages}
  {010346} (\bibinfo {year} {2024})}\BibitemShut {NoStop}%
\bibitem [{\citenamefont {Conrad}\ \emph {et~al.}(2026)\citenamefont {Conrad},
  \citenamefont {Eisert},\ and\ \citenamefont {Flammia}}]{Conrad2026}%
  \BibitemOpen
  \bibfield  {author} {\bibinfo {author} {\bibfnamefont {J.}~\bibnamefont
  {Conrad}}, \bibinfo {author} {\bibfnamefont {J.}~\bibnamefont {Eisert}},\
  and\ \bibinfo {author} {\bibfnamefont {S.~T.}\ \bibnamefont {Flammia}},\
  }\href {https://doi.org/10.22331/q-2026-01-19-1973} {\bibfield  {journal}
  {\bibinfo  {journal} {Quantum}\ }\textbf {\bibinfo {volume} {10}},\ \bibinfo
  {pages} {1973} (\bibinfo {year} {2026})}\BibitemShut {NoStop}%
\bibitem [{\citenamefont {Harrow}(2013)}]{Harrow2013}%
  \BibitemOpen
  \bibfield  {author} {\bibinfo {author} {\bibfnamefont {A.~W.}\ \bibnamefont
  {Harrow}},\ }\href@noop {} {\bibinfo {title} {The church of the symmetric
  subspace}} (\bibinfo {year} {2013}),\ \Eprint
  {https://arxiv.org/abs/1308.6595} {arXiv:1308.6595} \BibitemShut {NoStop}%
\bibitem [{\citenamefont {Russell}\ \emph {et~al.}(2017)\citenamefont
  {Russell}, \citenamefont {Chakhmakhchyan}, \citenamefont {O'Brien},\ and\
  \citenamefont {Laing}}]{Russell2017}%
  \BibitemOpen
  \bibfield  {author} {\bibinfo {author} {\bibfnamefont {N.~J.}\ \bibnamefont
  {Russell}}, \bibinfo {author} {\bibfnamefont {L.}~\bibnamefont
  {Chakhmakhchyan}}, \bibinfo {author} {\bibfnamefont {J.~L.}\ \bibnamefont
  {O'Brien}},\ and\ \bibinfo {author} {\bibfnamefont {A.}~\bibnamefont
  {Laing}},\ }\href {https://doi.org/10.1088/1367-2630/aa60ed} {\bibfield
  {journal} {\bibinfo  {journal} {New Journal of Physics}\ }\textbf {\bibinfo
  {volume} {19}},\ \bibinfo {pages} {033007} (\bibinfo {year}
  {2017})}\BibitemShut {NoStop}%
\bibitem [{\citenamefont {Hong}\ \emph {et~al.}(1987)\citenamefont {Hong},
  \citenamefont {Ou},\ and\ \citenamefont {Mandel}}]{Hong1987}%
  \BibitemOpen
  \bibfield  {author} {\bibinfo {author} {\bibfnamefont {C.~K.}\ \bibnamefont
  {Hong}}, \bibinfo {author} {\bibfnamefont {Z.~Y.}\ \bibnamefont {Ou}},\ and\
  \bibinfo {author} {\bibfnamefont {L.}~\bibnamefont {Mandel}},\ }\href
  {https://doi.org/10.1103/PhysRevLett.59.2044} {\bibfield  {journal} {\bibinfo
   {journal} {Physical Review Letters}\ }\textbf {\bibinfo {volume} {59}},\
  \bibinfo {pages} {2044} (\bibinfo {year} {1987})}\BibitemShut {NoStop}%
\bibitem [{\citenamefont {Weingarten}(1978)}]{Weingarten1978}%
  \BibitemOpen
  \bibfield  {author} {\bibinfo {author} {\bibfnamefont {D.}~\bibnamefont
  {Weingarten}},\ }\href {https://doi.org/10.1063/1.523807} {\bibfield
  {journal} {\bibinfo  {journal} {Journal of Mathematical Physics}\ }\textbf
  {\bibinfo {volume} {19}},\ \bibinfo {pages} {999} (\bibinfo {year}
  {1978})}\BibitemShut {NoStop}%
\bibitem [{\citenamefont {Collins}(2003)}]{Collins2003}%
  \BibitemOpen
  \bibfield  {author} {\bibinfo {author} {\bibfnamefont {B.}~\bibnamefont
  {Collins}},\ }\href {https://doi.org/10.1155/S107379280320917X} {\bibfield
  {journal} {\bibinfo  {journal} {International Mathematics Research Notices}\
  }\textbf {\bibinfo {volume} {2003}},\ \bibinfo {pages} {953} (\bibinfo {year}
  {2003})}\BibitemShut {NoStop}%
\bibitem [{\citenamefont {Collins}\ and\ \citenamefont
  {{\'S}niady}(2006)}]{Collins2006}%
  \BibitemOpen
  \bibfield  {author} {\bibinfo {author} {\bibfnamefont {B.}~\bibnamefont
  {Collins}}\ and\ \bibinfo {author} {\bibfnamefont {P.}~\bibnamefont
  {{\'S}niady}},\ }\href {https://doi.org/10.1007/s00220-006-1554-3} {\bibfield
   {journal} {\bibinfo  {journal} {Communications in Mathematical Physics}\
  }\textbf {\bibinfo {volume} {264}},\ \bibinfo {pages} {773} (\bibinfo {year}
  {2006})}\BibitemShut {NoStop}%
\bibitem [{\citenamefont {Mele}(2024)}]{Mele2024}%
  \BibitemOpen
  \bibfield  {author} {\bibinfo {author} {\bibfnamefont {A.~A.}\ \bibnamefont
  {Mele}},\ }\href {https://doi.org/10.22331/q-2024-05-08-1340} {\bibfield
  {journal} {\bibinfo  {journal} {Quantum}\ }\textbf {\bibinfo {volume} {8}},\
  \bibinfo {pages} {1340} (\bibinfo {year} {2024})}\BibitemShut {NoStop}%
\bibitem [{\citenamefont {Grinko}\ \emph {et~al.}(2023)\citenamefont {Grinko},
  \citenamefont {Burchardt},\ and\ \citenamefont {Ozols}}]{Grinko2023}%
  \BibitemOpen
  \bibfield  {author} {\bibinfo {author} {\bibfnamefont {D.}~\bibnamefont
  {Grinko}}, \bibinfo {author} {\bibfnamefont {A.}~\bibnamefont {Burchardt}},\
  and\ \bibinfo {author} {\bibfnamefont {M.}~\bibnamefont {Ozols}},\
  }\href@noop {} {\bibinfo {title} {Gelfand-tsetlin basis for partially
  transposed permutations, with applications to quantum information}} (\bibinfo
  {year} {2023}),\ \Eprint {https://arxiv.org/abs/2310.02252}
  {arXiv:2310.02252} \BibitemShut {NoStop}%
\bibitem [{\citenamefont {Studzi{\'n}ski}\ \emph {et~al.}(2025)\citenamefont
  {Studzi{\'n}ski}, \citenamefont {M{\l}ynik}, \citenamefont {Mozrzymas},
  \citenamefont {Horodecki},\ and\ \citenamefont {Grinko}}]{Studzinski2025}%
  \BibitemOpen
  \bibfield  {author} {\bibinfo {author} {\bibfnamefont {M.}~\bibnamefont
  {Studzi{\'n}ski}}, \bibinfo {author} {\bibfnamefont {T.}~\bibnamefont
  {M{\l}ynik}}, \bibinfo {author} {\bibfnamefont {M.}~\bibnamefont
  {Mozrzymas}}, \bibinfo {author} {\bibfnamefont {M.}~\bibnamefont
  {Horodecki}},\ and\ \bibinfo {author} {\bibfnamefont {D.}~\bibnamefont
  {Grinko}},\ }\href@noop {} {\bibinfo {title} {Group-adapted irreducible
  matrix units for the walled brauer algebra}} (\bibinfo {year} {2025}),\
  \Eprint {https://arxiv.org/abs/2501.13067} {arXiv:2501.13067} \BibitemShut
  {NoStop}%
\bibitem [{\citenamefont {Arienzo}\ \emph {et~al.}(2025)\citenamefont
  {Arienzo}, \citenamefont {Grinko}, \citenamefont {Kliesch},\ and\
  \citenamefont {Heinrich}}]{Arienzo2025}%
  \BibitemOpen
  \bibfield  {author} {\bibinfo {author} {\bibfnamefont {M.}~\bibnamefont
  {Arienzo}}, \bibinfo {author} {\bibfnamefont {D.}~\bibnamefont {Grinko}},
  \bibinfo {author} {\bibfnamefont {M.}~\bibnamefont {Kliesch}},\ and\ \bibinfo
  {author} {\bibfnamefont {M.}~\bibnamefont {Heinrich}},\ }\href
  {https://doi.org/10.1103/PRXQuantum.6.020305} {\bibfield  {journal} {\bibinfo
   {journal} {PRX Quantum}\ }\textbf {\bibinfo {volume} {6}},\ \bibinfo {pages}
  {020305} (\bibinfo {year} {2025})}\BibitemShut {NoStop}%
\bibitem [{\citenamefont {Wilkens}\ \emph {et~al.}(2024)\citenamefont
  {Wilkens}, \citenamefont {Ioannou}, \citenamefont {Derbyshire}, \citenamefont
  {Eisert}, \citenamefont {Hangleiter}, \citenamefont {Roth},\ and\
  \citenamefont {Haferkamp}}]{Wilkens2024}%
  \BibitemOpen
  \bibfield  {author} {\bibinfo {author} {\bibfnamefont {J.}~\bibnamefont
  {Wilkens}}, \bibinfo {author} {\bibfnamefont {M.}~\bibnamefont {Ioannou}},
  \bibinfo {author} {\bibfnamefont {E.}~\bibnamefont {Derbyshire}}, \bibinfo
  {author} {\bibfnamefont {J.}~\bibnamefont {Eisert}}, \bibinfo {author}
  {\bibfnamefont {D.}~\bibnamefont {Hangleiter}}, \bibinfo {author}
  {\bibfnamefont {I.}~\bibnamefont {Roth}},\ and\ \bibinfo {author}
  {\bibfnamefont {J.}~\bibnamefont {Haferkamp}},\ }\href@noop {} {\bibinfo
  {title} {Benchmarking bosonic and fermionic dynamics}} (\bibinfo {year}
  {2024}),\ \Eprint {https://arxiv.org/abs/2408.11105} {arXiv:2408.11105}
  \BibitemShut {NoStop}%
\bibitem [{\citenamefont {Amaro-Alcal{\'a}}(2026)}]{AmaroAlcala2026}%
  \BibitemOpen
  \bibfield  {author} {\bibinfo {author} {\bibfnamefont {D.}~\bibnamefont
  {Amaro-Alcal{\'a}}},\ }\href {https://doi.org/10.1103/xmlq-vssg} {\bibfield
  {journal} {\bibinfo  {journal} {Physical Review A}\ }\textbf {\bibinfo
  {volume} {113}},\ \bibinfo {pages} {052602} (\bibinfo {year}
  {2026})}\BibitemShut {NoStop}%
\bibitem [{\citenamefont {Thomas}\ \emph {et~al.}(2026)\citenamefont {Thomas},
  \citenamefont {Chabaud},\ and\ \citenamefont {Emeriau}}]{Thomas2026}%
  \BibitemOpen
  \bibfield  {author} {\bibinfo {author} {\bibfnamefont {H.}~\bibnamefont
  {Thomas}}, \bibinfo {author} {\bibfnamefont {U.}~\bibnamefont {Chabaud}},\
  and\ \bibinfo {author} {\bibfnamefont {P.-E.}\ \bibnamefont {Emeriau}},\
  }\href {https://doi.org/10.1103/d6k4-4xrz} {\bibfield  {journal} {\bibinfo
  {journal} {PRX Quantum}\ }\textbf {\bibinfo {volume} {7}},\ \bibinfo {pages}
  {043038} (\bibinfo {year} {2026})},\ \Eprint
  {https://arxiv.org/abs/2510.07240} {arXiv:2510.07240} \BibitemShut {NoStop}%
\bibitem [{\citenamefont {Maring}\ \emph {et~al.}(2024)\citenamefont {Maring},
  \citenamefont {Fyrillas}, \citenamefont {Pont}, \citenamefont {Ivanov},
  \citenamefont {Stepanov}, \citenamefont {Margaria}, \citenamefont {Hease},
  \citenamefont {Pishchagin}, \citenamefont {Lema{\^\i}tre}, \citenamefont
  {Sagnes}, \citenamefont {Au}, \citenamefont {Boissier}, \citenamefont
  {Bertasi}, \citenamefont {Baert}, \citenamefont {Valdivia}, \citenamefont
  {Billard}, \citenamefont {Acar}, \citenamefont {Brieussel}, \citenamefont
  {Mezher}, \citenamefont {Wein}, \citenamefont {Salavrakos}, \citenamefont
  {Sinnott}, \citenamefont {Fioretto}, \citenamefont {Emeriau}, \citenamefont
  {Belabas}, \citenamefont {Mansfield}, \citenamefont {Senellart},
  \citenamefont {Senellart},\ and\ \citenamefont {Somaschi}}]{Maring2024}%
  \BibitemOpen
  \bibfield  {author} {\bibinfo {author} {\bibfnamefont {N.}~\bibnamefont
  {Maring}}, \bibinfo {author} {\bibfnamefont {A.}~\bibnamefont {Fyrillas}},
  \bibinfo {author} {\bibfnamefont {M.}~\bibnamefont {Pont}}, \bibinfo {author}
  {\bibfnamefont {E.}~\bibnamefont {Ivanov}}, \bibinfo {author} {\bibfnamefont
  {P.}~\bibnamefont {Stepanov}}, \bibinfo {author} {\bibfnamefont
  {N.}~\bibnamefont {Margaria}}, \bibinfo {author} {\bibfnamefont
  {W.}~\bibnamefont {Hease}}, \bibinfo {author} {\bibfnamefont
  {A.}~\bibnamefont {Pishchagin}}, \bibinfo {author} {\bibfnamefont
  {A.}~\bibnamefont {Lema{\^\i}tre}}, \bibinfo {author} {\bibfnamefont
  {I.}~\bibnamefont {Sagnes}}, \bibinfo {author} {\bibfnamefont {T.~H.}\
  \bibnamefont {Au}}, \bibinfo {author} {\bibfnamefont {S.}~\bibnamefont
  {Boissier}}, \bibinfo {author} {\bibfnamefont {E.}~\bibnamefont {Bertasi}},
  \bibinfo {author} {\bibfnamefont {A.}~\bibnamefont {Baert}}, \bibinfo
  {author} {\bibfnamefont {M.}~\bibnamefont {Valdivia}}, \bibinfo {author}
  {\bibfnamefont {M.}~\bibnamefont {Billard}}, \bibinfo {author} {\bibfnamefont
  {O.}~\bibnamefont {Acar}}, \bibinfo {author} {\bibfnamefont {A.}~\bibnamefont
  {Brieussel}}, \bibinfo {author} {\bibfnamefont {R.}~\bibnamefont {Mezher}},
  \bibinfo {author} {\bibfnamefont {S.~C.}\ \bibnamefont {Wein}}, \bibinfo
  {author} {\bibfnamefont {A.}~\bibnamefont {Salavrakos}}, \bibinfo {author}
  {\bibfnamefont {P.}~\bibnamefont {Sinnott}}, \bibinfo {author} {\bibfnamefont
  {D.~A.}\ \bibnamefont {Fioretto}}, \bibinfo {author} {\bibfnamefont {P.-E.}\
  \bibnamefont {Emeriau}}, \bibinfo {author} {\bibfnamefont {N.}~\bibnamefont
  {Belabas}}, \bibinfo {author} {\bibfnamefont {S.}~\bibnamefont {Mansfield}},
  \bibinfo {author} {\bibfnamefont {P.}~\bibnamefont {Senellart}}, \bibinfo
  {author} {\bibfnamefont {J.}~\bibnamefont {Senellart}},\ and\ \bibinfo
  {author} {\bibfnamefont {N.}~\bibnamefont {Somaschi}},\ }\href
  {https://doi.org/10.1038/s41566-024-01403-4} {\bibfield  {journal} {\bibinfo
  {journal} {Nature Photonics}\ }\textbf {\bibinfo {volume} {18}},\ \bibinfo
  {pages} {603} (\bibinfo {year} {2024})}\BibitemShut {NoStop}%
\bibitem [{\citenamefont {Taballione}\ \emph {et~al.}(2023)\citenamefont
  {Taballione}, \citenamefont {Correa~Anguita}, \citenamefont {de~Goede},
  \citenamefont {Venderbosch}, \citenamefont {Kassenberg}, \citenamefont
  {Snijders}, \citenamefont {Kannan}, \citenamefont {Vleeshouwers},
  \citenamefont {Smith}, \citenamefont {Epping}, \citenamefont {van~der Meer},
  \citenamefont {Pinkse}, \citenamefont {van~den Vlekkert},\ and\ \citenamefont
  {Renema}}]{Taballione2023}%
  \BibitemOpen
  \bibfield  {author} {\bibinfo {author} {\bibfnamefont {C.}~\bibnamefont
  {Taballione}}, \bibinfo {author} {\bibfnamefont {M.}~\bibnamefont
  {Correa~Anguita}}, \bibinfo {author} {\bibfnamefont {M.}~\bibnamefont
  {de~Goede}}, \bibinfo {author} {\bibfnamefont {P.}~\bibnamefont
  {Venderbosch}}, \bibinfo {author} {\bibfnamefont {B.}~\bibnamefont
  {Kassenberg}}, \bibinfo {author} {\bibfnamefont {H.}~\bibnamefont
  {Snijders}}, \bibinfo {author} {\bibfnamefont {N.}~\bibnamefont {Kannan}},
  \bibinfo {author} {\bibfnamefont {W.~L.}\ \bibnamefont {Vleeshouwers}},
  \bibinfo {author} {\bibfnamefont {D.}~\bibnamefont {Smith}}, \bibinfo
  {author} {\bibfnamefont {J.~P.}\ \bibnamefont {Epping}}, \bibinfo {author}
  {\bibfnamefont {R.}~\bibnamefont {van~der Meer}}, \bibinfo {author}
  {\bibfnamefont {P.~W.~H.}\ \bibnamefont {Pinkse}}, \bibinfo {author}
  {\bibfnamefont {H.}~\bibnamefont {van~den Vlekkert}},\ and\ \bibinfo {author}
  {\bibfnamefont {J.~J.}\ \bibnamefont {Renema}},\ }\href
  {https://doi.org/10.22331/q-2023-08-01-1071} {\bibfield  {journal} {\bibinfo
  {journal} {Quantum}\ }\textbf {\bibinfo {volume} {7}},\ \bibinfo {pages}
  {1071} (\bibinfo {year} {2023})},\ \bibinfo {note}
  {arXiv:2203.01801}\BibitemShut {NoStop}%
\bibitem [{\citenamefont {Alex}\ \emph {et~al.}(2011)\citenamefont {Alex},
  \citenamefont {Kalus}, \citenamefont {Huckleberry},\ and\ \citenamefont {von
  Delft}}]{Alex2011}%
  \BibitemOpen
  \bibfield  {author} {\bibinfo {author} {\bibfnamefont {A.}~\bibnamefont
  {Alex}}, \bibinfo {author} {\bibfnamefont {M.}~\bibnamefont {Kalus}},
  \bibinfo {author} {\bibfnamefont {A.}~\bibnamefont {Huckleberry}},\ and\
  \bibinfo {author} {\bibfnamefont {J.}~\bibnamefont {von Delft}},\ }\href
  {https://doi.org/10.1063/1.3521562} {\bibfield  {journal} {\bibinfo
  {journal} {Journal of Mathematical Physics}\ }\textbf {\bibinfo {volume}
  {52}},\ \bibinfo {pages} {023507} (\bibinfo {year} {2011})}\BibitemShut
  {NoStop}%
\bibitem [{\citenamefont {Sauvage}\ and\ \citenamefont
  {Larocca}(2024)}]{Sauvage2024}%
  \BibitemOpen
  \bibfield  {author} {\bibinfo {author} {\bibfnamefont {F.}~\bibnamefont
  {Sauvage}}\ and\ \bibinfo {author} {\bibfnamefont {M.}~\bibnamefont
  {Larocca}},\ }\href@noop {} {\bibinfo {title} {Classical shadows with
  symmetries}} (\bibinfo {year} {2024}),\ \Eprint
  {https://arxiv.org/abs/2408.05279} {arXiv:2408.05279} \BibitemShut {NoStop}%
\bibitem [{\citenamefont {West}\ \emph {et~al.}(2026)\citenamefont {West},
  \citenamefont {Sauvage}, \citenamefont {Sen}, \citenamefont {Forestano},
  \citenamefont {Wierichs}, \citenamefont {Killoran}, \citenamefont {Grinko},
  \citenamefont {Cerezo},\ and\ \citenamefont {Larocca}}]{West2026}%
  \BibitemOpen
  \bibfield  {author} {\bibinfo {author} {\bibfnamefont {M.}~\bibnamefont
  {West}}, \bibinfo {author} {\bibfnamefont {F.}~\bibnamefont {Sauvage}},
  \bibinfo {author} {\bibfnamefont {A.}~\bibnamefont {Sen}}, \bibinfo {author}
  {\bibfnamefont {R.}~\bibnamefont {Forestano}}, \bibinfo {author}
  {\bibfnamefont {D.}~\bibnamefont {Wierichs}}, \bibinfo {author}
  {\bibfnamefont {N.}~\bibnamefont {Killoran}}, \bibinfo {author}
  {\bibfnamefont {D.}~\bibnamefont {Grinko}}, \bibinfo {author} {\bibfnamefont
  {M.}~\bibnamefont {Cerezo}},\ and\ \bibinfo {author} {\bibfnamefont
  {M.}~\bibnamefont {Larocca}},\ }\href@noop {} {\bibinfo {title} {Classical
  shadows with arbitrary group representations}} (\bibinfo {year} {2026}),\
  \Eprint {https://arxiv.org/abs/2604.01429} {arXiv:2604.01429} \BibitemShut
  {NoStop}%
\bibitem [{\citenamefont {Helsen}\ \emph {et~al.}(2022)\citenamefont {Helsen},
  \citenamefont {Roth}, \citenamefont {Onorati}, \citenamefont {Werner},\ and\
  \citenamefont {Eisert}}]{Helsen2022}%
  \BibitemOpen
  \bibfield  {author} {\bibinfo {author} {\bibfnamefont {J.}~\bibnamefont
  {Helsen}}, \bibinfo {author} {\bibfnamefont {I.}~\bibnamefont {Roth}},
  \bibinfo {author} {\bibfnamefont {E.}~\bibnamefont {Onorati}}, \bibinfo
  {author} {\bibfnamefont {A.~H.}\ \bibnamefont {Werner}},\ and\ \bibinfo
  {author} {\bibfnamefont {J.}~\bibnamefont {Eisert}},\ }\href
  {https://doi.org/10.1103/PRXQuantum.3.020357} {\bibfield  {journal} {\bibinfo
   {journal} {PRX Quantum}\ }\textbf {\bibinfo {volume} {3}},\ \bibinfo {pages}
  {020357} (\bibinfo {year} {2022})},\ \Eprint
  {https://arxiv.org/abs/2010.07974} {arXiv:2010.07974} \BibitemShut {NoStop}%
\bibitem [{\citenamefont {Helsen}\ \emph {et~al.}(2023)\citenamefont {Helsen},
  \citenamefont {Ioannou}, \citenamefont {Kitzinger}, \citenamefont {Onorati},
  \citenamefont {Werner}, \citenamefont {Eisert},\ and\ \citenamefont
  {Roth}}]{Helsen2023}%
  \BibitemOpen
  \bibfield  {author} {\bibinfo {author} {\bibfnamefont {J.}~\bibnamefont
  {Helsen}}, \bibinfo {author} {\bibfnamefont {M.}~\bibnamefont {Ioannou}},
  \bibinfo {author} {\bibfnamefont {J.}~\bibnamefont {Kitzinger}}, \bibinfo
  {author} {\bibfnamefont {E.}~\bibnamefont {Onorati}}, \bibinfo {author}
  {\bibfnamefont {A.~H.}\ \bibnamefont {Werner}}, \bibinfo {author}
  {\bibfnamefont {J.}~\bibnamefont {Eisert}},\ and\ \bibinfo {author}
  {\bibfnamefont {I.}~\bibnamefont {Roth}},\ }\href
  {https://doi.org/10.1038/s41467-023-39382-9} {\bibfield  {journal} {\bibinfo
  {journal} {Nature Communications}\ }\textbf {\bibinfo {volume} {14}},\
  \bibinfo {pages} {5039} (\bibinfo {year} {2023})},\ \Eprint
  {https://arxiv.org/abs/2110.13178} {arXiv:2110.13178} \BibitemShut {NoStop}%
\bibitem [{\citenamefont {Kolarovszki}\ \emph {et~al.}(2026)\citenamefont
  {Kolarovszki}, \citenamefont {Kaposi}, \citenamefont {Zimbor{\'a}s},\ and\
  \citenamefont {Oszmaniec}}]{Kolarovszki2026}%
  \BibitemOpen
  \bibfield  {author} {\bibinfo {author} {\bibfnamefont {Z.}~\bibnamefont
  {Kolarovszki}}, \bibinfo {author} {\bibfnamefont {{\'A}.}~\bibnamefont
  {Kaposi}}, \bibinfo {author} {\bibfnamefont {Z.}~\bibnamefont
  {Zimbor{\'a}s}},\ and\ \bibinfo {author} {\bibfnamefont {M.}~\bibnamefont
  {Oszmaniec}},\ }\href@noop {} {\bibinfo {title} {General framework for
  anticoncentration and linear cross-entropy benchmarking in photonic quantum
  advantage experiments}} (\bibinfo {year} {2026}),\ \Eprint
  {https://arxiv.org/abs/2604.15258} {arXiv:2604.15258} \BibitemShut {NoStop}%
\bibitem [{\citenamefont {Mhiri}\ \emph {et~al.}(2026)\citenamefont {Mhiri},
  \citenamefont {Thomas}, \citenamefont {Monbroussou}, \citenamefont {Chabaud},
  \citenamefont {Holmes},\ and\ \citenamefont {Kashefi}}]{Mhiri2026}%
  \BibitemOpen
  \bibfield  {author} {\bibinfo {author} {\bibfnamefont {H.}~\bibnamefont
  {Mhiri}}, \bibinfo {author} {\bibfnamefont {H.}~\bibnamefont {Thomas}},
  \bibinfo {author} {\bibfnamefont {L.}~\bibnamefont {Monbroussou}}, \bibinfo
  {author} {\bibfnamefont {U.}~\bibnamefont {Chabaud}}, \bibinfo {author}
  {\bibfnamefont {Z.}~\bibnamefont {Holmes}},\ and\ \bibinfo {author}
  {\bibfnamefont {E.}~\bibnamefont {Kashefi}},\ }\href@noop {} {\bibinfo
  {title} {Boson sampling beyond the dilute regime: second moments and
  anti-concentration}} (\bibinfo {year} {2026}),\ \Eprint
  {https://arxiv.org/abs/2604.14323} {arXiv:2604.14323} \BibitemShut {NoStop}%
\bibitem [{\citenamefont {Monbroussou}\ \emph {et~al.}(2026)\citenamefont
  {Monbroussou}, \citenamefont {Thomas}, \citenamefont {Mhiri}, \citenamefont
  {Holmes},\ and\ \citenamefont {Kashefi}}]{Monbroussou2026}%
  \BibitemOpen
  \bibfield  {author} {\bibinfo {author} {\bibfnamefont {L.}~\bibnamefont
  {Monbroussou}}, \bibinfo {author} {\bibfnamefont {H.}~\bibnamefont {Thomas}},
  \bibinfo {author} {\bibfnamefont {H.}~\bibnamefont {Mhiri}}, \bibinfo
  {author} {\bibfnamefont {Z.}~\bibnamefont {Holmes}},\ and\ \bibinfo {author}
  {\bibfnamefont {E.}~\bibnamefont {Kashefi}},\ }\href@noop {} {\bibinfo
  {title} {Classical simulation and model concentration in passive linear
  optics}} (\bibinfo {year} {2026}),\ \Eprint
  {https://arxiv.org/abs/2607.24728} {arXiv:2607.24728} \BibitemShut {NoStop}%
\bibitem [{\citenamefont {Baumann}\ \emph
  {et~al.}(2026{\natexlab{a}})\citenamefont {Baumann}, \citenamefont {Kis},
  \citenamefont {Koltai},\ and\ \citenamefont {Vattay}}]{HardwareHorizon2026}%
  \BibitemOpen
  \bibfield  {author} {\bibinfo {author} {\bibfnamefont {A.}~\bibnamefont
  {Baumann}}, \bibinfo {author} {\bibfnamefont {Z.}~\bibnamefont {Kis}},
  \bibinfo {author} {\bibfnamefont {J.}~\bibnamefont {Koltai}},\ and\ \bibinfo
  {author} {\bibfnamefont {G.}~\bibnamefont {Vattay}},\ }\href
  {https://doi.org/10.1103/3gsc-krrq} {\bibfield  {journal} {\bibinfo
  {journal} {Physical Review A}\ }\textbf {\bibinfo {volume} {114}},\ \bibinfo
  {pages} {023709} (\bibinfo {year} {2026}{\natexlab{a}})}\BibitemShut
  {NoStop}%
\bibitem [{\citenamefont {Teofilovic}\ \emph {et~al.}(2024)\citenamefont
  {Teofilovic}, \citenamefont {Cem}, \citenamefont {Sanchez-Jacome},
  \citenamefont {P{\'e}rez-L{\'o}pez},\ and\ \citenamefont
  {Da~Ros}}]{Teofilovic2024}%
  \BibitemOpen
  \bibfield  {author} {\bibinfo {author} {\bibfnamefont {I.}~\bibnamefont
  {Teofilovic}}, \bibinfo {author} {\bibfnamefont {A.}~\bibnamefont {Cem}},
  \bibinfo {author} {\bibfnamefont {D.}~\bibnamefont {Sanchez-Jacome}},
  \bibinfo {author} {\bibfnamefont {D.}~\bibnamefont {P{\'e}rez-L{\'o}pez}},\
  and\ \bibinfo {author} {\bibfnamefont {F.}~\bibnamefont {Da~Ros}},\ }\href
  {https://doi.org/10.1109/JLT.2024.3430504} {\bibfield  {journal} {\bibinfo
  {journal} {Journal of Lightwave Technology}\ }\textbf {\bibinfo {volume}
  {42}},\ \bibinfo {pages} {7816} (\bibinfo {year} {2024})},\ \Eprint
  {https://arxiv.org/abs/2404.10589} {arXiv:2404.10589 [physics.optics]}
  \BibitemShut {NoStop}%
\bibitem [{\citenamefont {Kondratyev}\ \emph {et~al.}(2026)\citenamefont
  {Kondratyev}, \citenamefont {Urusova}, \citenamefont {Argenchiev},
  \citenamefont {Klushnikov}, \citenamefont {Kuzmin}, \citenamefont {Skryabin},
  \citenamefont {Golikov}, \citenamefont {Kovalyuk}, \citenamefont {Goltsman},
  \citenamefont {Dyakonov}, \citenamefont {Straupe},\ and\ \citenamefont
  {Kulik}}]{Kondratyev2026}%
  \BibitemOpen
  \bibfield  {author} {\bibinfo {author} {\bibfnamefont {I.~V.}\ \bibnamefont
  {Kondratyev}}, \bibinfo {author} {\bibfnamefont {K.~N.}\ \bibnamefont
  {Urusova}}, \bibinfo {author} {\bibfnamefont {A.~S.}\ \bibnamefont
  {Argenchiev}}, \bibinfo {author} {\bibfnamefont {N.~S.}\ \bibnamefont
  {Klushnikov}}, \bibinfo {author} {\bibfnamefont {S.~S.}\ \bibnamefont
  {Kuzmin}}, \bibinfo {author} {\bibfnamefont {N.~N.}\ \bibnamefont
  {Skryabin}}, \bibinfo {author} {\bibfnamefont {A.~D.}\ \bibnamefont
  {Golikov}}, \bibinfo {author} {\bibfnamefont {V.~V.}\ \bibnamefont
  {Kovalyuk}}, \bibinfo {author} {\bibfnamefont {G.~N.}\ \bibnamefont
  {Goltsman}}, \bibinfo {author} {\bibfnamefont {I.~V.}\ \bibnamefont
  {Dyakonov}}, \bibinfo {author} {\bibfnamefont {S.~S.}\ \bibnamefont
  {Straupe}},\ and\ \bibinfo {author} {\bibfnamefont {S.~P.}\ \bibnamefont
  {Kulik}},\ }\href {https://doi.org/10.1103/btbd-w8fk} {\bibfield  {journal}
  {\bibinfo  {journal} {Physical Review Applied}\ }\textbf {\bibinfo {volume}
  {25}},\ \bibinfo {pages} {034072} (\bibinfo {year} {2026})},\ \Eprint
  {https://arxiv.org/abs/2508.15741} {arXiv:2508.15741} \BibitemShut {NoStop}%
\bibitem [{\citenamefont {Koh}\ and\ \citenamefont {Grewal}(2022)}]{Koh2022}%
  \BibitemOpen
  \bibfield  {author} {\bibinfo {author} {\bibfnamefont {D.~E.}\ \bibnamefont
  {Koh}}\ and\ \bibinfo {author} {\bibfnamefont {S.}~\bibnamefont {Grewal}},\
  }\href {https://doi.org/10.22331/q-2022-08-16-776} {\bibfield  {journal}
  {\bibinfo  {journal} {Quantum}\ }\textbf {\bibinfo {volume} {6}},\ \bibinfo
  {pages} {776} (\bibinfo {year} {2022})}\BibitemShut {NoStop}%
\bibitem [{\citenamefont {Chen}\ \emph {et~al.}(2021)\citenamefont {Chen},
  \citenamefont {Yu}, \citenamefont {Zeng},\ and\ \citenamefont
  {Flammia}}]{Chen2021}%
  \BibitemOpen
  \bibfield  {author} {\bibinfo {author} {\bibfnamefont {S.}~\bibnamefont
  {Chen}}, \bibinfo {author} {\bibfnamefont {W.}~\bibnamefont {Yu}}, \bibinfo
  {author} {\bibfnamefont {P.}~\bibnamefont {Zeng}},\ and\ \bibinfo {author}
  {\bibfnamefont {S.~T.}\ \bibnamefont {Flammia}},\ }\href
  {https://doi.org/10.1103/PRXQuantum.2.030348} {\bibfield  {journal} {\bibinfo
   {journal} {PRX Quantum}\ }\textbf {\bibinfo {volume} {2}},\ \bibinfo {pages}
  {030348} (\bibinfo {year} {2021})}\BibitemShut {NoStop}%
\bibitem [{\citenamefont {Liao}\ and\ \citenamefont
  {Galitski}(2022)}]{Liao2022}%
  \BibitemOpen
  \bibfield  {author} {\bibinfo {author} {\bibfnamefont {Y.}~\bibnamefont
  {Liao}}\ and\ \bibinfo {author} {\bibfnamefont {V.}~\bibnamefont
  {Galitski}},\ }\href {https://doi.org/10.3390/e24060823} {\bibfield
  {journal} {\bibinfo  {journal} {Entropy}\ }\textbf {\bibinfo {volume} {24}},\
  \bibinfo {pages} {823} (\bibinfo {year} {2022})}\BibitemShut {NoStop}%
\bibitem [{\citenamefont {Turkeshi}\ and\ \citenamefont
  {Sierant}(2024)}]{Turkeshi2024}%
  \BibitemOpen
  \bibfield  {author} {\bibinfo {author} {\bibfnamefont {X.}~\bibnamefont
  {Turkeshi}}\ and\ \bibinfo {author} {\bibfnamefont {P.}~\bibnamefont
  {Sierant}},\ }\href {https://doi.org/10.3390/e26060471} {\bibfield  {journal}
  {\bibinfo  {journal} {Entropy}\ }\textbf {\bibinfo {volume} {26}},\ \bibinfo
  {pages} {471} (\bibinfo {year} {2024})}\BibitemShut {NoStop}%
\bibitem [{\citenamefont {Brieger}\ \emph {et~al.}(2025)\citenamefont
  {Brieger}, \citenamefont {Heinrich}, \citenamefont {Roth},\ and\
  \citenamefont {Kliesch}}]{Brieger2025}%
  \BibitemOpen
  \bibfield  {author} {\bibinfo {author} {\bibfnamefont {R.}~\bibnamefont
  {Brieger}}, \bibinfo {author} {\bibfnamefont {M.}~\bibnamefont {Heinrich}},
  \bibinfo {author} {\bibfnamefont {I.}~\bibnamefont {Roth}},\ and\ \bibinfo
  {author} {\bibfnamefont {M.}~\bibnamefont {Kliesch}},\ }\href
  {https://doi.org/10.1103/PhysRevLett.134.090801} {\bibfield  {journal}
  {\bibinfo  {journal} {Physical Review Letters}\ }\textbf {\bibinfo {volume}
  {134}},\ \bibinfo {pages} {090801} (\bibinfo {year} {2025})},\ \Eprint
  {https://arxiv.org/abs/2310.19947} {arXiv:2310.19947 [quant-ph]} \BibitemShut
  {NoStop}%
\bibitem [{\citenamefont {Leverrier}\ and\ \citenamefont
  {Garc{\'\i}a-Patr{\'o}n}(2015)}]{Leverrier2015}%
  \BibitemOpen
  \bibfield  {author} {\bibinfo {author} {\bibfnamefont {A.}~\bibnamefont
  {Leverrier}}\ and\ \bibinfo {author} {\bibfnamefont {R.}~\bibnamefont
  {Garc{\'\i}a-Patr{\'o}n}},\ }\href {https://doi.org/10.26421/QIC15.5-6-8}
  {\bibfield  {journal} {\bibinfo  {journal} {Quantum Information and
  Computation}\ }\textbf {\bibinfo {volume} {15}},\ \bibinfo {pages} {489}
  (\bibinfo {year} {2015})},\ \Eprint {https://arxiv.org/abs/1309.4687}
  {arXiv:1309.4687 [quant-ph]} \BibitemShut {NoStop}%
\bibitem [{\citenamefont {Singh}\ \emph {et~al.}(2026)\citenamefont {Singh},
  \citenamefont {Marshman}, \citenamefont {Walk}, \citenamefont {Eisert},
  \citenamefont {Ralph},\ and\ \citenamefont {Lund}}]{Singh2026}%
  \BibitemOpen
  \bibfield  {author} {\bibinfo {author} {\bibfnamefont {D.}~\bibnamefont
  {Singh}}, \bibinfo {author} {\bibfnamefont {R.~J.}\ \bibnamefont {Marshman}},
  \bibinfo {author} {\bibfnamefont {N.}~\bibnamefont {Walk}}, \bibinfo {author}
  {\bibfnamefont {J.}~\bibnamefont {Eisert}}, \bibinfo {author} {\bibfnamefont
  {T.~C.}\ \bibnamefont {Ralph}},\ and\ \bibinfo {author} {\bibfnamefont
  {A.~P.}\ \bibnamefont {Lund}},\ }\href {https://doi.org/10.1103/1cmc-njt9}
  {\bibfield  {journal} {\bibinfo  {journal} {Physical Review A}\ }\textbf
  {\bibinfo {volume} {114}},\ \bibinfo {pages} {032621} (\bibinfo {year}
  {2026})},\ \Eprint {https://arxiv.org/abs/2505.00102} {arXiv:2505.00102
  [quant-ph]} \BibitemShut {NoStop}%
\bibitem [{\citenamefont {Baumann}\ \emph
  {et~al.}(2026{\natexlab{b}})\citenamefont {Baumann}, \citenamefont {Kis},
  \citenamefont {Koltai},\ and\ \citenamefont {Vattay}}]{Baumann2026TwoPhoton}%
  \BibitemOpen
  \bibfield  {author} {\bibinfo {author} {\bibfnamefont {A.}~\bibnamefont
  {Baumann}}, \bibinfo {author} {\bibfnamefont {Z.}~\bibnamefont {Kis}},
  \bibinfo {author} {\bibfnamefont {J.}~\bibnamefont {Koltai}},\ and\ \bibinfo
  {author} {\bibfnamefont {G.}~\bibnamefont {Vattay}},\ }\href@noop {}
  {\bibinfo {title} {Multiphoton interference and internal phase references in
  classical shadow tomography of noisy linear-optical networks}} (\bibinfo
  {year} {2026}{\natexlab{b}}),\ \Eprint {https://arxiv.org/abs/2611.35360}
  {arXiv:2611.35360 [quant-ph]} \BibitemShut {NoStop}%
\bibitem [{\citenamefont {Arkhipov}\ and\ \citenamefont
  {Kuperberg}(2012)}]{Arkhipov2012}%
  \BibitemOpen
  \bibfield  {author} {\bibinfo {author} {\bibfnamefont {A.}~\bibnamefont
  {Arkhipov}}\ and\ \bibinfo {author} {\bibfnamefont {G.}~\bibnamefont
  {Kuperberg}},\ }\href {https://doi.org/10.2140/gtm.2012.18.1} {\bibfield
  {journal} {\bibinfo  {journal} {Geometry \& Topology Monographs}\ }\textbf
  {\bibinfo {volume} {18}},\ \bibinfo {pages} {1} (\bibinfo {year}
  {2012})}\BibitemShut {NoStop}%
\bibitem [{\citenamefont {Mehta}(2004)}]{Mehta2004}%
  \BibitemOpen
  \bibfield  {author} {\bibinfo {author} {\bibfnamefont {M.~L.}\ \bibnamefont
  {Mehta}},\ }\href@noop {} {\emph {\bibinfo {title} {Random Matrices}}},\
  \bibinfo {edition} {3rd}\ ed.,\ \bibinfo {series} {Pure and Applied
  Mathematics}, Vol.\ \bibinfo {volume} {142}\ (\bibinfo  {publisher} {Elsevier
  / Academic Press},\ \bibinfo {address} {Amsterdam},\ \bibinfo {year}
  {2004})\BibitemShut {NoStop}%
\bibitem [{\citenamefont {Gorini}\ \emph {et~al.}(1976)\citenamefont {Gorini},
  \citenamefont {Kossakowski},\ and\ \citenamefont {Sudarshan}}]{GKS1976}%
  \BibitemOpen
  \bibfield  {author} {\bibinfo {author} {\bibfnamefont {V.}~\bibnamefont
  {Gorini}}, \bibinfo {author} {\bibfnamefont {A.}~\bibnamefont
  {Kossakowski}},\ and\ \bibinfo {author} {\bibfnamefont {E.~C.~G.}\
  \bibnamefont {Sudarshan}},\ }\href {https://doi.org/10.1063/1.522979}
  {\bibfield  {journal} {\bibinfo  {journal} {Journal of Mathematical Physics}\
  }\textbf {\bibinfo {volume} {17}},\ \bibinfo {pages} {821} (\bibinfo {year}
  {1976})}\BibitemShut {NoStop}%
\bibitem [{\citenamefont {Lindblad}(1976)}]{Lindblad1976}%
  \BibitemOpen
  \bibfield  {author} {\bibinfo {author} {\bibfnamefont {G.}~\bibnamefont
  {Lindblad}},\ }\href {https://doi.org/10.1007/BF01608499} {\bibfield
  {journal} {\bibinfo  {journal} {Communications in Mathematical Physics}\
  }\textbf {\bibinfo {volume} {48}},\ \bibinfo {pages} {119} (\bibinfo {year}
  {1976})}\BibitemShut {NoStop}%
\bibitem [{Sup()}]{SuppMatNM}%
  \BibitemOpen
  \href@noop {} {}\bibinfo {note} {See Supplemental Material at [URL will be
  inserted by publisher] for extended $n=5$ rational catalogs, recovery of all
  26 two-photon equivalence classes, representative $n=3$ forward/inverse/noise
  tables, the single-pass Horner inversion algorithm, $(n=3, M=4,5)$ matrix
  atlases, and $(n=3, M=4)$ density-matrix reconstruction
  heatmaps.}\BibitemShut {Stop}%
\bibitem [{\citenamefont {Fulton}\ and\ \citenamefont
  {Harris}(1991)}]{Fulton1991}%
  \BibitemOpen
  \bibfield  {author} {\bibinfo {author} {\bibfnamefont {W.}~\bibnamefont
  {Fulton}}\ and\ \bibinfo {author} {\bibfnamefont {J.}~\bibnamefont
  {Harris}},\ }\href@noop {} {\emph {\bibinfo {title} {Representation Theory: A
  First Course}}},\ \bibinfo {series} {Graduate Texts in Mathematics}, Vol.\
  \bibinfo {volume} {129}\ (\bibinfo  {publisher} {Springer},\ \bibinfo
  {address} {New York},\ \bibinfo {year} {1991})\BibitemShut {NoStop}%
\bibitem [{\citenamefont {Goodman}\ and\ \citenamefont
  {Wallach}(2009)}]{Goodman2009}%
  \BibitemOpen
  \bibfield  {author} {\bibinfo {author} {\bibfnamefont {R.}~\bibnamefont
  {Goodman}}\ and\ \bibinfo {author} {\bibfnamefont {N.~R.}\ \bibnamefont
  {Wallach}},\ }\href@noop {} {\emph {\bibinfo {title} {Symmetry,
  Representations, and Invariants}}},\ \bibinfo {series} {Graduate Texts in
  Mathematics}, Vol.\ \bibinfo {volume} {255}\ (\bibinfo  {publisher}
  {Springer},\ \bibinfo {address} {New York},\ \bibinfo {year}
  {2009})\BibitemShut {NoStop}%
\bibitem [{\citenamefont {L{\"o}wdin}(1964)}]{Lowdin1964}%
  \BibitemOpen
  \bibfield  {author} {\bibinfo {author} {\bibfnamefont {P.-O.}\ \bibnamefont
  {L{\"o}wdin}},\ }\href {https://doi.org/10.1103/RevModPhys.36.966} {\bibfield
   {journal} {\bibinfo  {journal} {Reviews of Modern Physics}\ }\textbf
  {\bibinfo {volume} {36}},\ \bibinfo {pages} {966} (\bibinfo {year}
  {1964})}\BibitemShut {NoStop}%
\bibitem [{\citenamefont {Bailey}(1935)}]{Bailey1935}%
  \BibitemOpen
  \bibfield  {author} {\bibinfo {author} {\bibfnamefont {W.~N.}\ \bibnamefont
  {Bailey}},\ }\href@noop {} {\emph {\bibinfo {title} {Generalized
  Hypergeometric Series}}},\ \bibinfo {series} {Cambridge Tracts in Mathematics
  and Mathematical Physics}, Vol.~\bibinfo {volume} {32}\ (\bibinfo
  {publisher} {Cambridge University Press},\ \bibinfo {address} {Cambridge},\
  \bibinfo {year} {1935})\BibitemShut {NoStop}%
\bibitem [{\citenamefont {Andrews}\ \emph {et~al.}(1999)\citenamefont
  {Andrews}, \citenamefont {Askey},\ and\ \citenamefont {Roy}}]{Andrews1999}%
  \BibitemOpen
  \bibfield  {author} {\bibinfo {author} {\bibfnamefont {G.~E.}\ \bibnamefont
  {Andrews}}, \bibinfo {author} {\bibfnamefont {R.}~\bibnamefont {Askey}},\
  and\ \bibinfo {author} {\bibfnamefont {R.}~\bibnamefont {Roy}},\ }\href@noop
  {} {\emph {\bibinfo {title} {Special Functions}}},\ \bibinfo {series}
  {Encyclopedia of Mathematics and its Applications}, Vol.~\bibinfo {volume}
  {71}\ (\bibinfo  {publisher} {Cambridge University Press},\ \bibinfo
  {address} {Cambridge},\ \bibinfo {year} {1999})\BibitemShut {NoStop}%
\bibitem [{\citenamefont {Glauber}(1963)}]{Glauber1963}%
  \BibitemOpen
  \bibfield  {author} {\bibinfo {author} {\bibfnamefont {R.~J.}\ \bibnamefont
  {Glauber}},\ }\href {https://doi.org/10.1103/PhysRev.130.2529} {\bibfield
  {journal} {\bibinfo  {journal} {Physical Review}\ }\textbf {\bibinfo {volume}
  {130}},\ \bibinfo {pages} {2529} (\bibinfo {year} {1963})}\BibitemShut
  {NoStop}%
\end{thebibliography}%

\clearpage
\onecolumngrid

\makeatletter
\let\@hangfrom@section\saved@hangfrom@section
\let\@sectioncntformat\saved@sectioncntformat
\@removefromreset{equation}{section}
\def\theequation@prefix{}
\makeatother

\setcounter{equation}{0}
\setcounter{figure}{0}
\setcounter{table}{0}
\setcounter{section}{0}
\renewcommand{\theequation}{S\arabic{equation}}
\renewcommand{\thefigure}{S\arabic{figure}}
\renewcommand{\thetable}{S\arabic{table}}
\renewcommand{\thesection}{S-\Roman{section}}
\renewcommand{\theHsection}{S\arabic{section}}
\renewcommand{\theHequation}{S\arabic{equation}}
\renewcommand{\theHfigure}{S\arabic{figure}}
\renewcommand{\theHtable}{S\arabic{table}}

\begin{center}
\textbf{\large Supplemental Material for: Multiphoton classical shadow tomography in noisy linear-optical networks: Adjoint-tower inversion and coherent crosstalk}\\[0.8em]
Attila Baumann,$^{1}$ Zsolt Kis,$^{2}$ J\'anos Koltai,$^{1}$ and G\'abor Vattay$^{1,*}$\\[0.3em]
\textit{$^{1}$Institute for Physics and Astronomy, E\"otv\"os Lor\'and University, P\'azm\'any P\'eter s\'et\'any 1/A, Budapest 1117, Hungary}\\
\textit{$^{2}$Institute for Solid State Physics and Optics, HUN-REN Wigner Research Centre for Physics, Konkoly-Thege Mikl\'os \'ut 29-33, Budapest 1121, Hungary}
\end{center}
\vspace{0.5em}
\hrule
\vspace{1.2em}

\section{Extended Rational Catalogs, Recovery of Two-Photon Equivalence Classes, and Single-Pass Horner Algorithm}
\label{sec:supp_catalogs}

In Sec.~\ref{sec:shadow_protocol} and Sec.~\ref{sec:coherent_noise} of the main text, the ideal forward shadow superoperator $\mathbf{S}_n^{(0), K}$, its exact inverse $(\mathbf{S}_n^{(0), K})^{-1}$, and its quadratic $\mathrm{GUE}(M)$ noise correction $\mathbf{S}_n^{(2), K} = -\mathbf{S}_n^{(0), K} \mathcal{D}_n$ are expressed for arbitrary $(n, M, K)$ in the adjoint-tower basis $Q_r = \Phi_r^\dagger \circ \Phi_r$ with normalized coefficients $\tilde{\gamma}_r^K$, $\tilde{\beta}_r^K$, and $\tilde{\eta}_r^K = r(M+r-1)\tilde{\gamma}_r^K - (n-r)^2 \tilde{\gamma}_{r+1}^K$. To extend Table~\ref{tab:gamma_beta_catalog} and Table~\ref{tab:eta_catalog} of the main text to $n=5$ photons (PNR detection), Proposition~\ref{prop:pnr_dougall} and Proposition~\ref{prop:bidiagonal_S2} yield the exact factored rational expressions:
\begin{align}
    \tilde{\gamma}_0^{\mathrm{PNR}}(5,M) &= \tilde{\gamma}_5^{\mathrm{PNR}}(5,M) = \frac{120}{M(M+1)(M+2)(M+3)(M+9)}, \nonumber \\
    \tilde{\gamma}_1^{\mathrm{PNR}}(5,M) &= \tilde{\gamma}_4^{\mathrm{PNR}}(5,M) = \frac{24(M-1)}{M(M+1)(M+2)(M+3)(M+7)(M+9)}, \nonumber \\
    \tilde{\gamma}_2^{\mathrm{PNR}}(5,M) &= \tilde{\gamma}_3^{\mathrm{PNR}}(5,M) = \frac{12(M-1)}{M(M+2)(M+3)(M+5)(M+7)(M+9)},
    \label{eq:supp_n5_gamma}
\end{align}
for the palindromic forward weights,
\begin{align}
    \tilde{\beta}_0^{\mathrm{PNR}}(5,M) &= -\frac{(M-9)(M-7)(M-5)(M-3)}{(M+1)(M+3)(M+5)(M+7)}, &
    \tilde{\beta}_1^{\mathrm{PNR}}(5,M) &= \frac{(M-7)(M-5)(M-3)(M-1)}{5(M+3)(M+5)(M+7)}, \nonumber \\
    \tilde{\beta}_2^{\mathrm{PNR}}(5,M) &= -\frac{M(M-5)(M-3)(M-1)}{20(M+5)(M+7)}, &
    \tilde{\beta}_3^{\mathrm{PNR}}(5,M) &= \frac{M(M-3)(M-1)(M+1)}{60(M+7)}, \nonumber \\
    \tilde{\beta}_4^{\mathrm{PNR}}(5,M) &= -\frac{M(M-1)(M+1)(M+2)}{120}, &
    \tilde{\beta}_5^{\mathrm{PNR}}(5,M) &= \frac{M(M+1)(M+2)(M+3)(M+9)}{120},
    \label{eq:supp_n5_beta}
\end{align}
for the completely linearly factored inverse weights (exhibiting structural zeros at $M \in \{3, 5, 7, 9\}$ along $\tilde{\beta}_0^{\mathrm{PNR}}$, in exact agreement with Eq.~\eqref{eq:pnr_zero_set}), and
\begin{align}
    \tilde{\eta}_0^{\mathrm{PNR}}(5,M) &= -\frac{600(M-1)}{M(M+1)(M+2)(M+3)(M+7)(M+9)}, \nonumber \\
    \tilde{\eta}_1^{\mathrm{PNR}}(5,M) &= \frac{24(M-1)(M^2-3M-8)}{M(M+1)(M+2)(M+3)(M+5)(M+7)(M+9)}, \nonumber \\
    \tilde{\eta}_2^{\mathrm{PNR}}(5,M) &= \frac{12(M-1)(2M-7)}{M(M+2)(M+3)(M+5)(M+7)(M+9)}, \nonumber \\
    \tilde{\eta}_3^{\mathrm{PNR}}(5,M) &= \frac{12(M-1)(3M^2+M-34)}{M(M+1)(M+2)(M+3)(M+5)(M+7)(M+9)}, \nonumber \\
    \tilde{\eta}_4^{\mathrm{PNR}}(5,M) &= \frac{24(4M^2+3M-47)}{M(M+1)(M+2)(M+3)(M+7)(M+9)}, \nonumber \\
    \tilde{\eta}_5^{\mathrm{PNR}}(5,M) &= \frac{600(M+4)}{M(M+1)(M+2)(M+3)(M+9)},
    \label{eq:supp_n5_eta}
\end{align}
for the quadratic GUE noise weights.

\paragraph*{Recovery of the two-photon equivalence classes.}
Specializing Theorem~\ref{thm:main_superoperators}(3) and Proposition~\ref{prop:bidiagonal_S2} to $n=2$ recovers all 26 non-zero transition equivalence classes of the two-photon catalog~\cite{Baumann2026TwoPhoton} directly from the overlap contractions $C_r(\vec{\mu},\vec{\nu};\vec{\alpha},\vec{\beta})$ ($r \in \{0,1,2\}$). Whenever $\vec{\Delta}(\alpha,\beta) = \vec{\Delta}(\mu,\nu)$, $C_0 = 1$, $C_2 = \delta_{\vec{\alpha},\vec{\mu}}\delta_{\vec{\beta},\vec{\nu}}$, and $C_1$ counts weighted single-photon mode overlaps. Substituting $\tilde{\gamma}_r^{\mathrm{PNR}}(2,M) = (\frac{2}{M(M+3)}, \frac{M-1}{M(M+1)(M+3)}, \frac{2}{M(M+3)})$ and $\tilde{\eta}_r^{\mathrm{PNR}}(2,M) = (-\frac{4(M-1)}{M(M+1)(M+3)}, \frac{M^2-3M-2}{M(M+1)(M+3)}, \frac{4(M+1)}{M(M+3)})$ into $\sum_r \tilde{\gamma}_r C_r$ and $-\sum_r \tilde{\eta}_r C_r$ reproduces every entry of the 10 Weingarten integral groups $\mathcal{O}_1$--$\mathcal{O}_{10}$: for instance, $(i,i)\to(i,i) \mid (i,i)\to(i,i)$ ($\mathcal{O}_1$) has $(C_0, C_1, C_2) = (1, 4, 1)$, giving $S^{(0)} = \frac{8}{(M+1)(M+3)}$ and $S^{(2)} = -\frac{8(M-1)}{(M+1)(M+3)}$; $(i,i)\to(i,j) \mid (i,k)\to(j,k)$ ($\mathcal{O}_7$) has $(C_0, C_1, C_2) = (0, \sqrt{2}, 0)$, giving $S^{(0)} = \frac{\sqrt{2}(M-1)}{M(M+1)(M+3)}$ and $S^{(2)} = -\frac{\sqrt{2}(M^2-3M-2)}{M(M+1)(M+3)}$; and $(i,j)\to(i,j) \mid (i,k)\to(i,k)$ ($\mathcal{O}_8$, population) has $(C_0, C_1, C_2) = (1, 1, 0)$, giving $S^{(0)} = \frac{3M+1}{M(M+1)(M+3)}$ and $S^{(2)} = -\frac{M^2-7M+2}{M(M+1)(M+3)}$.

\begin{table}[htbp]
\centering
\caption{Nine representative exact rational $n=3$ global Haar-$\mathcal{U}(M)$ PNR forward ($\mathbf{S}_3^{(0)}$), inverse ($(\mathbf{S}_3^{(0)})^{-1}$), and quadratic $\mathrm{GUE}(M)$ noise ($\mathbf{S}_3^{(2)}$) matrix elements across all four imbalance ranks $r_\Delta \in \{0,1,2,3\}$, evaluated from Eqs.~\eqref{eq:S0_fock_elements}--\eqref{eq:S0inv_fock_elements} and Eq.~\eqref{eq:S2_Qr_expansion}. Trailing zero modes are omitted. Here $A_0(M) \equiv M^5 + M^4 + 23M^3 - 13M^2 + 72M - 36$, $B_0(M) \equiv M^5 + 7M^4 + 29M^3 + 17M^2 + 66M - 72$, $C_0(M) \equiv M^4 + 11M^2 - 24M + 36$, and $A_1(M) \equiv M^4 + 3M^3 + 17M^2 + 9M + 18$. Rows 3 and 9 are $\beta \leftrightarrow \mu$ swap partners sharing identical forward entry $\frac{6}{M(M+1)(M+5)}$ while inverting inequivalently.}
\label{tab:supp_n3_rep}
\footnotesize
\setlength{\tabcolsep}{2.2pt}
\renewcommand{\arraystretch}{1.45}
\begin{ruledtabular}
\begin{tabular}{cccccc}
$r_\Delta$ & Type & $\vec{\alpha} \to \vec{\beta} \mid \vec{\mu} \to \vec{\nu}$ & Forward $\mathbf{S}_3^{(0),\mathrm{PNR}}$ & Inverse $(\mathbf{S}_3^{(0),\mathrm{PNR}})^{-1}$ & Noise $\mathbf{S}_3^{(2),\mathrm{PNR}}$ \\
\hline
$0$ & Diag & $(3) \to (3) \mid (3) \to (3)$ & $\displaystyle \frac{48}{(M+1)(M+3)(M+5)}$ & $\displaystyle \frac{A_0(M)}{6(M+1)(M+3)}$ & $\displaystyle -\frac{72(M-1)}{(M+1)(M+3)(M+5)}$ \\
$0$ & Diag & $(1,1,1) \to (1,1,1) \mid (1,1,1) \to (1,1,1)$ & $\displaystyle \frac{24}{M(M+3)(M+5)}$ & $\displaystyle \frac{B_0(M)}{6(M+1)(M+3)}$ & $\displaystyle -\frac{12(3M^2+2M+7)}{M(M+1)(M+3)(M+5)}$ \\
$0$ & Off  & $(3,0) \to (3,0) \mid (0,3) \to (0,3)$ & $\displaystyle \frac{6}{M(M+1)(M+5)}$ & $\displaystyle -\frac{(M-5)(M-3)}{(M+1)(M+3)}$ & $\displaystyle \frac{18(M-1)}{M(M+1)(M+3)(M+5)}$ \\
$0$ & Off  & $(2,1,0) \to (2,1,0) \mid (1,1,1) \to (1,1,1)$ & $\displaystyle \frac{8(2M+1)}{M(M+1)(M+3)(M+5)}$ & $\displaystyle -\frac{C_0(M)}{3(M+1)(M+3)}$ & $\displaystyle -\frac{2(7M^2-30M-1)}{M(M+1)(M+3)(M+5)}$ \\
$1$ & Diag & $(3,0) \to (2,1) \mid (3,0) \to (2,1)$ & $\displaystyle \frac{24}{(M+1)(M+3)(M+5)}$ & $\displaystyle \frac{A_1(M)}{6(M+3)}$ & $\displaystyle -\frac{24(2M+1)}{(M+1)(M+3)(M+5)}$ \\
$1$ & Off  & $(3,0,0) \to (2,1,0) \mid (1,1,1) \to (0,2,1)$ & $\displaystyle \frac{2\sqrt{6}(M-1)}{M(M+1)(M+3)(M+5)}$ & $\displaystyle \frac{\sqrt{6}(M-3)(M-1)}{3(M+3)}$ & $\displaystyle -\frac{2\sqrt{6}(M-4)(M-1)}{M(M+1)(M+3)(M+5)}$ \\
$2$ & Diag & $(3,0) \to (1,2) \mid (3,0) \to (1,2)$ & $\displaystyle \frac{12}{M(M+3)(M+5)}$ & $\displaystyle \frac{M(M^2+3M+8)}{6}$ & $\displaystyle -\frac{6(5M+7)}{M(M+3)(M+5)}$ \\
$2$ & Off  & $(3,0,0) \to (1,2,0) \mid (2,0,1) \to (0,2,1)$ & $\displaystyle \frac{2\sqrt{3}(M-1)}{M(M+1)(M+3)(M+5)}$ & $\displaystyle -\frac{\sqrt{3}M(M-1)}{6}$ & $\displaystyle -\frac{2\sqrt{3}(2M^2-3M-11)}{M(M+1)(M+3)(M+5)}$ \\
$3$ & $1{\times}1$ & $(3,0) \to (0,3) \mid (3,0) \to (0,3)$ & $\displaystyle \frac{6}{M(M+1)(M+5)}$ & $\displaystyle \frac{M(M+1)(M+5)}{6}$ & $\displaystyle -\frac{18(M+2)}{M(M+1)(M+5)}$ \\
\end{tabular}
\end{ruledtabular}
\end{table}

Table~\ref{tab:supp_n3_rep} presents nine representative exact rational $n=3$ PNR forward, inverse, and quadratic-noise matrix elements across all four imbalance ranks $r_\Delta \in \{0,1,2,3\}$. Notice in row 3 the structural zero of $\mathbf{S}_3^{(0),-1}$ at $M=3$ and $M=5$, and in row 6 the $\sqrt{6}$ bosonic stimulation factor paired with the $(M-4)$ sign-flip factor in $\mathbf{S}_3^{(2)}$.

\paragraph*{Single-pass Horner inversion and calibration algorithm.}
To evaluate $\sum_{r=0}^n \beta_r Q_r(X)$ for any input operator $X \in \mathcal{L}(\mathcal{H}_{\text{sym}}^{(n)})$---where $\beta_r \equiv \binom{n}{r}^2 w_r$ with $w_r = \tilde{\beta}_r^K$ (ideal), $\tilde{\beta}_r^K + \sigma^2 \tilde{\xi}_r^K$ (Geometric), $\tilde{\beta}_r^{K,\mathrm{op}}(\sigma)$ (Quadratic Operator), or $\tilde{\beta}_r^{K,\mathrm{exact}}(\sigma)$ (All-Orders GUE)---without building dense Liouville matrices, execute the following two-sweep recursion:
\begin{enumerate}
    \item \textbf{Downward partial-trace sweep:} Initialize $X_n \leftarrow X$. For $m = n, n-1, \dots, 1$, compute $X_{m-1} \leftarrow T_m(X_m) = \frac{1}{m}\sum_{p=1}^M a_p X_m a_p^\dagger$ on $\mathcal{L}(\mathcal{H}_{\text{sym}}^{(m-1)})$.
    \item \textbf{Upward Horner accumulation:} Initialize $Y_0 \leftarrow \beta_0 X_0$. For $m = 1, 2, \dots, n$, compute $Y_m \leftarrow \beta_m X_m + T_m^\dagger(Y_{m-1}) = \beta_m X_m + \frac{1}{m}\sum_{p=1}^M a_p^\dagger Y_{m-1} a_p$. Return $Y_n$.
\end{enumerate}
By linearity of $T_m^\dagger$, $Y_n = \sum_{r=0}^n \beta_r T_n^\dagger \cdots T_{r+1}^\dagger(X_r) = \sum_{r=0}^n \beta_r \Phi_r^\dagger(\Phi_r(X)) = \sum_{r=0}^n \beta_r Q_r(X)$ in exactly $n$ downward steps and $n$ upward steps, taking $c_{\mathrm{dense}} D_n^2$ operations with $c_{\mathrm{dense}} = \Theta(1 + \frac{n^2}{M+n})$ on dense operators and $n D_n + \mathcal{O}(M\Pi_\kappa)$ operations per Fock snapshot $\ket{\kappa}\bra{\kappa}$.

\section{Matrix Atlases of the Forward, Inverse, and Noise Superoperators}
\label{sec:supp_matrix_atlases}

\begin{figure}[htbp]
    \centering
    \includegraphics[width=\linewidth]{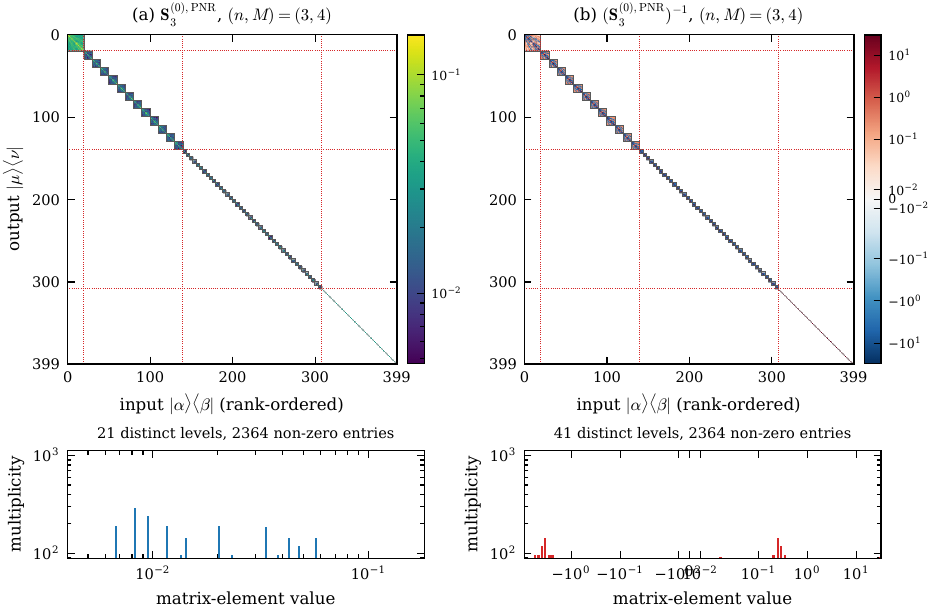}
    \caption{\textbf{Global forward and inverse PNR superoperators for $(n,M) = (3,4)$.} (a) $\mathbf{S}_3^{(0),\mathrm{PNR}}$ and (b) $(\mathbf{S}_3^{(0),\mathrm{PNR}})^{-1}$ at full $400 \times 400$ resolution, rank-ordered as in Fig.~\ref{fig:global_inverse_matrix}, with the $147$ superselection blocks outlined ($1\times 20^2 + 12\times 10^2 + 42\times 4^2 + 92\times 1^2$) and the $r_\Delta$ boundaries dotted. Lower panels: level spectra (distinct matrix-element values and their multiplicities), showing $21$ strictly positive forward levels and $41$ signed inverse levels among the $2{,}364$ non-zero entries.}
    \label{fig:supp_global_34}
\end{figure}

\begin{figure}[htbp]
    \centering
    \includegraphics[width=\linewidth]{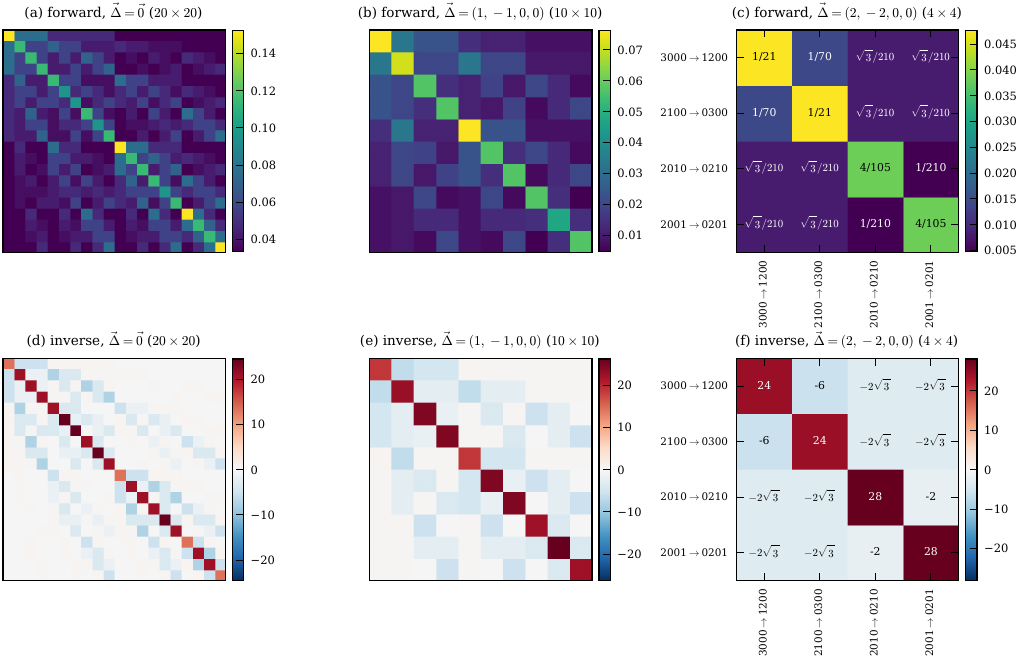}
    \caption{\textbf{Isolated forward and inverse PNR sub-blocks for $(n,M) = (3,4)$.} Top row: forward blocks $\mathbf{S}_{3,\vec{\Delta}}^{(0),\mathrm{PNR}}$; bottom row: exact inverses $(\mathbf{S}_{3,\vec{\Delta}}^{(0),\mathrm{PNR}})^{-1}$, for (a,d) the $20\times 20$ Population block ($r_\Delta=0$), (b,e) the $10\times 10$ block $\vec{\Delta}=(+1,-1,0,0)$ ($r_\Delta=1$), and (c,f) the $4\times 4$ block $\vec{\Delta}=(+2,-2,0,0)$ ($r_\Delta=2$), whose annotated exact entries $\{\frac{1}{21}, \frac{4}{105}, \frac{1}{70}, \frac{\sqrt{3}}{210}, \frac{1}{210}\}$ invert to $\{28, 24, -2, -2\sqrt{3}, -6\}$. Tick labels $\alpha \to \beta$ denote the transition $\ket{\alpha}\bra{\beta}$.}
    \label{fig:supp_isolated_34}
\end{figure}

\begin{figure}[htbp]
    \centering
    \includegraphics[width=\linewidth]{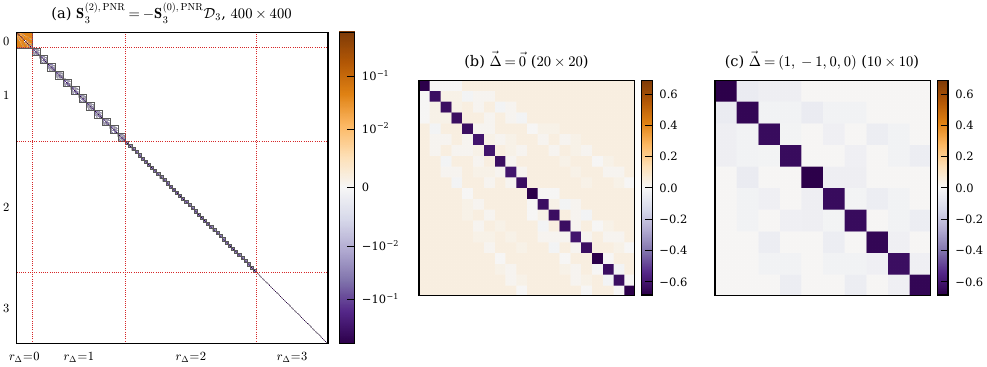}
    \caption{\textbf{Quadratic $\mathrm{GUE}(4)$ noise correction superoperator $\mathbf{S}_3^{(2),\mathrm{PNR}}$ for $(n,M) = (3,4)$.} (a) Full $400\times 400$ tensor $\mathbf{S}_3^{(2),\mathrm{PNR}} = -\mathbf{S}_3^{(0),\mathrm{PNR}}\mathcal{D}_3$ (symmetric-logarithmic scale; $17$ distinct levels among $1{,}836$ non-zero entries), rank-ordered as in Fig.~\ref{fig:global_inverse_matrix}; (b) its $20\times 20$ Population block and (c) the $10\times 10$ block $\vec{\Delta} = (+1,-1,0,0)$. Every entry outside the $U(1)^4$ superselection blocks vanishes identically, confirming exact confinement of the coherent noise within each sector.}
    \label{fig:supp_S2_34}
\end{figure}

\begin{figure}[htbp]
    \centering
    \includegraphics[width=0.92\linewidth]{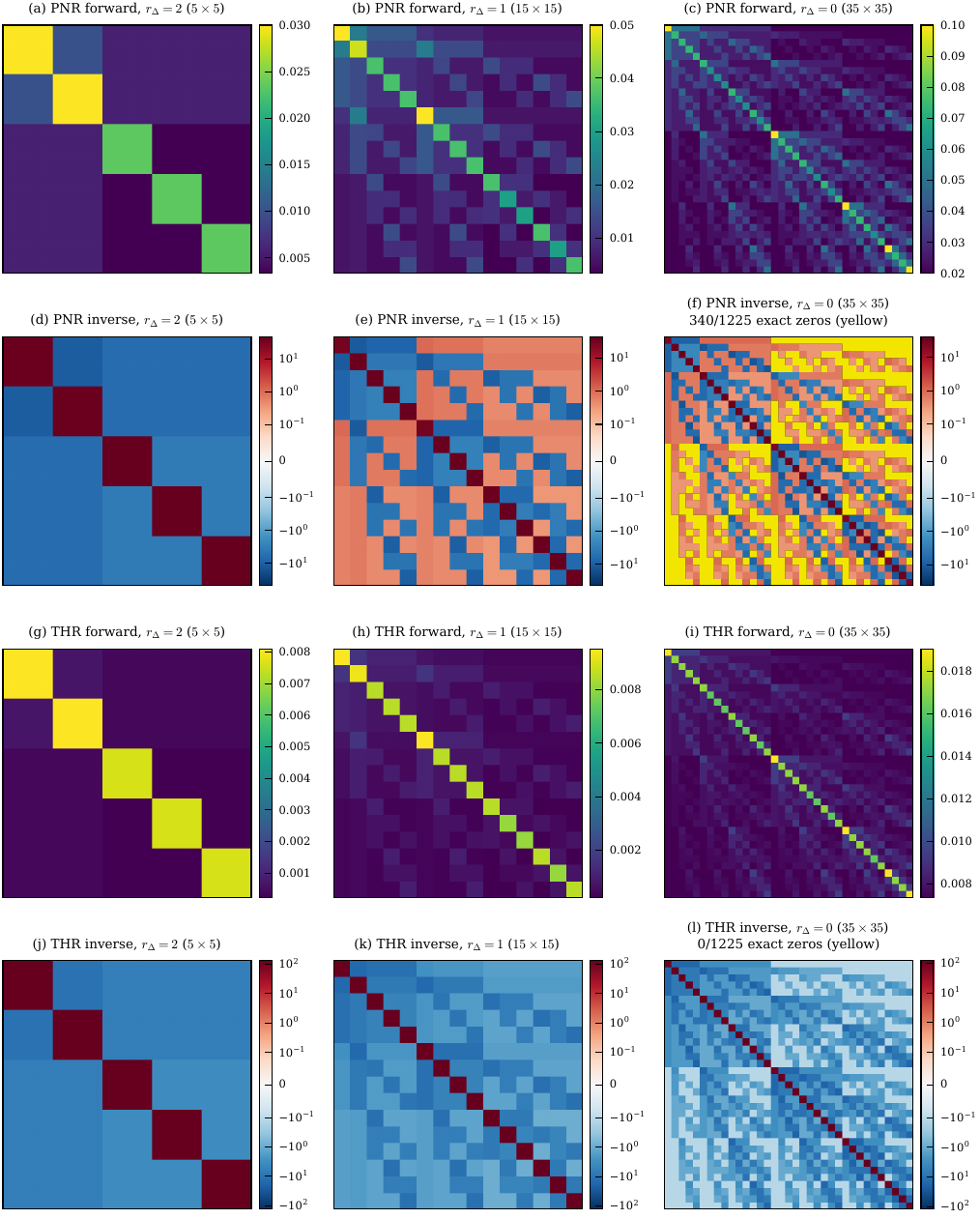}
    \caption{\textbf{PNR versus collision-free click-threshold superoperators at $(n,M) = (3,5)$.} Rows: PNR forward, PNR inverse, THR forward, THR inverse; columns: the $5\times 5$ block $\vec{\Delta} = (+2,-2,0,0,0)$ ($r_\Delta = 2$), the $15\times 15$ block $\vec{\Delta} = (+1,-1,0,0,0)$ ($r_\Delta = 1$), and the $35\times 35$ Population block ($r_\Delta = 0$). Exact zeros of the inverses are shown in yellow: the PNR inverse Population block (f) contains $340/1{,}225$ ($27.8\%$) structural zeros forced by $\tilde{\beta}_0^{\mathrm{PNR}}(3,5) = 0$ (all pairs of disjoint populations), whereas the THR inverse (l) has none.}
    \label{fig:supp_isolated_35_pnr_thr}
\end{figure}

To visualize the block-diagonal superselection geometry for $n=3$ photons, the rank-4 superoperators $\mathbf{S}_3^{(0), K}$, $(\mathbf{S}_3^{(0), K})^{-1}$, and $\mathbf{S}_3^{(2), K}$ are flattened into $D_3^2 \times D_3^2$ matrices by mapping ket--bra transitions $\ket{\alpha}\bra{\beta}$ ordered by imbalance rank $r_\Delta \in \{0,1,2,3\}$. At $(n,M) = (3,4)$ ($D_3 = 20$), the $400 \times 400$ space splits into one $20 \times 20$ Population block ($r_\Delta = 0$), twelve $10 \times 10$ rank-1 co-coherent blocks ($r_\Delta = 1$), forty-two $4 \times 4$ rank-2 coherence blocks ($r_\Delta = 2$), and ninety-two $1 \times 1$ Lonely blocks ($r_\Delta = 3$), containing only $2{,}364$ non-zero entries out of $160{,}000$ ($98.52\%$ sparse). At $(n,M) = (3,5)$ ($D_3 = 35$), where both PNR and non-degenerate collision-free threshold (THR) detectors are invertible, the $1{,}225 \times 1{,}225$ space splits into $471$ blocks ($8{,}815$ non-zero entries out of $1{,}500{,}625$), with the $35 \times 35$ PNR inverse population block displaying $340/1{,}225$ ($27.8\%$) exact structural zeros forced by $\tilde{\beta}_0^{\mathrm{PNR}}(3,5) = 0$ whereas the THR inverse block has $0\%$ structural zeros. Figures~\ref{fig:supp_global_34}--\ref{fig:supp_isolated_35_pnr_thr} display the corresponding matrix atlases, computed with the one-pass Horner recursion and cross-checked entry by entry against the catalog~\eqref{eq:S0inv_fock_elements} (Sec.~\ref{subsec:simulation_architecture}).

\clearpage

\section{Complete Density-Matrix Reconstruction Heatmaps \texorpdfstring{($(n,M) = (3,4)$)}{((n,M) = (3,4))}}
\label{sec:supp_heatmaps}

\begin{figure}[htbp]
    \centering
    \includegraphics[width=0.68\linewidth]{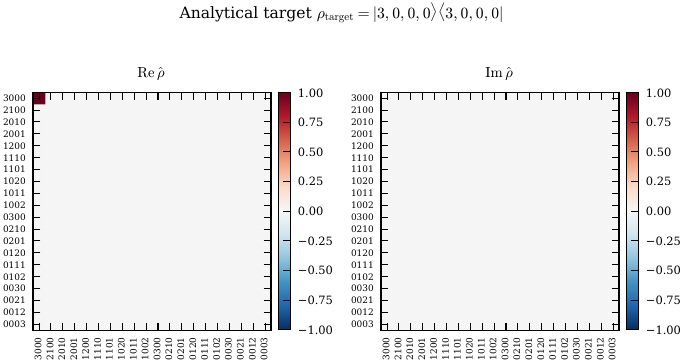}
    \caption{\textbf{Analytical target state ($(n,M) = (3,4)$).} Real and imaginary parts of $\rho_{\mathrm{target}} = \ket{3,0,0,0}\bra{3,0,0,0}$ in the $20$-dimensional three-photon Fock basis (tick labels list the mode occupations).}
    \label{fig:supp_heatmap_target}
\end{figure}

\begin{figure}[htbp]
    \centering
    \includegraphics[width=\linewidth]{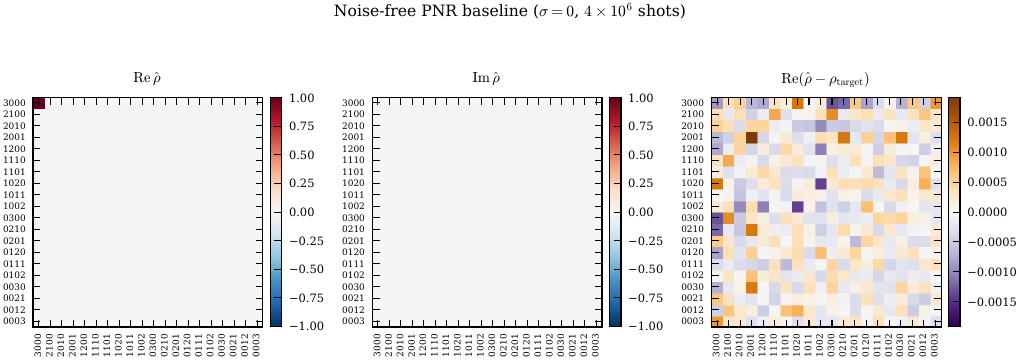}
    \caption{\textbf{Noise-free PNR baseline ($\sigma = 0$, $(n,M) = (3,4)$).} Ensemble average of $\hat{\rho}_{\mathrm{raw}}$ over $R = 4$ trajectories of $N = 10^6$ shots: (left) real part, (middle) imaginary part, (right) deviation from the target. The deviations are purely statistical (maximum $2.3\times10^{-3}$, root-mean-square $6.0\times10^{-4}$, consistent with the predicted $[1.279/(4\times10^{6})]^{1/2} = 5.7\times10^{-4}$), confirming unbiased convergence to $\rho_{\mathrm{target}}$.}
    \label{fig:supp_heatmap_raw_00}
\end{figure}

\begin{figure}[htbp]
    \centering
    \includegraphics[width=\linewidth]{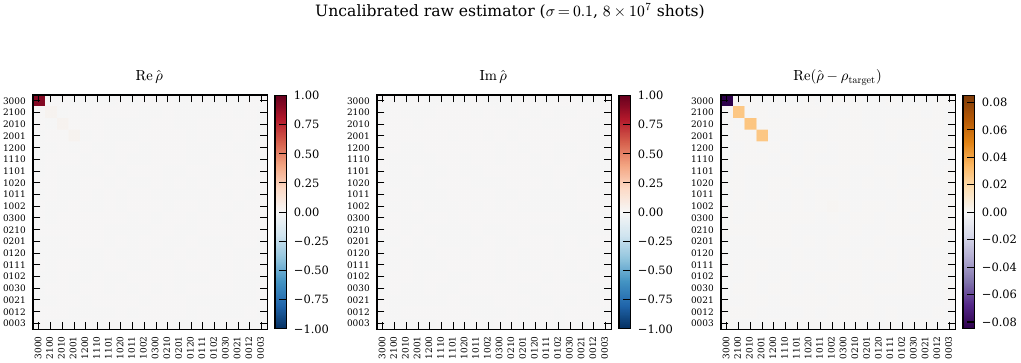}
    \caption{\textbf{Uncalibrated raw estimator under coherent noise ($\sigma = 0.1$, $(n,M) = (3,4)$).} Panels as in Fig.~\ref{fig:supp_heatmap_raw_00}, averaged over $R = 4$ trajectories of $N = 2\times10^7$ shots. The deviation map exhibits the predicted crosstalk bias: $\langle 3,0,0,0|\hat{\rho}_{\mathrm{raw}}|3,0,0,0\rangle = 0.9151$ (all orders: $0.9149$; leading order: $0.91$) and a mean leakage of $0.0272$ (all orders: $0.0273$; leading order: $0.03$) into each of $\ket{2,1,0,0}$, $\ket{2,0,1,0}$, $\ket{2,0,0,1}$ within $\vec{\Delta} = \vec{0}$.}
    \label{fig:supp_heatmap_raw_01}
\end{figure}

\begin{figure}[htbp]
    \centering
    \includegraphics[width=\linewidth]{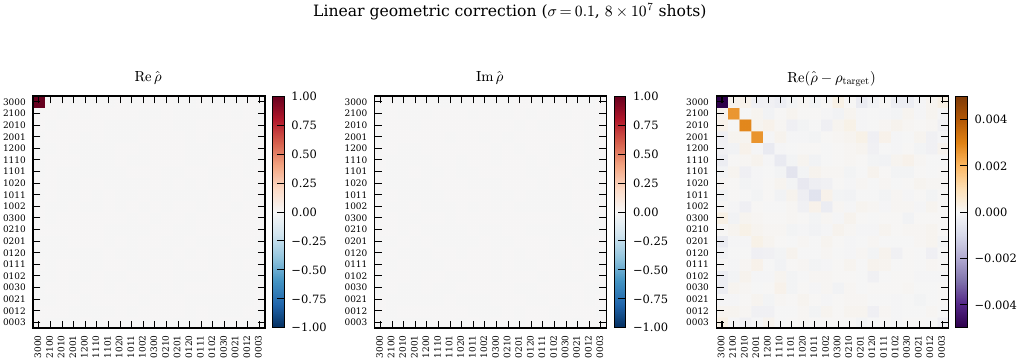}
    \caption{\textbf{Linear Geometric Correction ($\sigma = 0.1$, $(n,M) = (3,4)$).} $\hat{\rho}^{(\mathrm{geom})}$ [Eq.~\eqref{eq:geom_horner}] evaluated on the same shots as Fig.~\ref{fig:supp_heatmap_raw_01}: the $\mathcal{O}(\sigma^2)$ intra-block leakage is removed, with $\langle 3,0,0,0|\hat{\rho}^{(\mathrm{geom})}|3,0,0,0\rangle = 0.9950$ (prediction $0.9948$) and a mean residual of $0.0027$ (prediction $0.0028$) on the adjacent states, reflecting the $\mathcal{O}(\sigma^4)$ multi-step remainder.}
    \label{fig:supp_heatmap_geom}
\end{figure}

\begin{figure}[htbp]
    \centering
    \includegraphics[width=\linewidth]{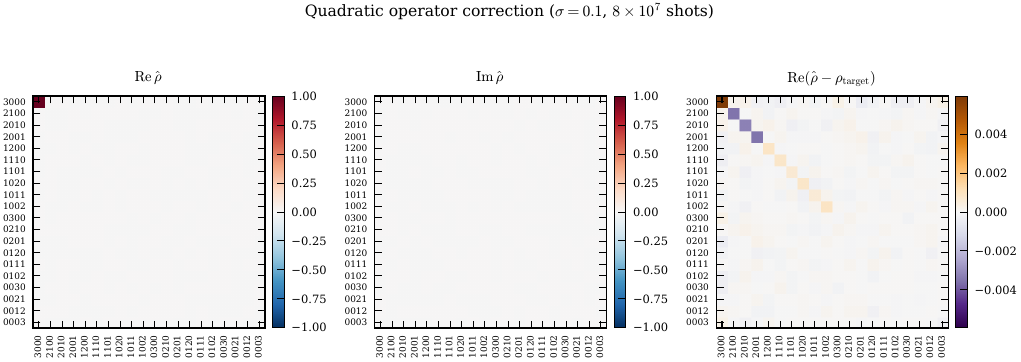}
    \caption{\textbf{Quadratic Operator Correction ($\sigma = 0.1$, $(n,M) = (3,4)$).} $\hat{\rho}^{(\mathrm{op})}$ [Eq.~\eqref{eq:op_horner}] on the same shots: $\langle 3,0,0,0|\hat{\rho}^{(\mathrm{op})}|3,0,0,0\rangle = 1.0059$ (prediction $1.0057$) and a mean residual of $-0.0034$ (prediction $-0.0033$) on the adjacent states; the Neumann resummation slightly over-corrects at $\sigma^2\Lambda_3 = 0.18$ (Sec.~\ref{subsec:collision_benchmark_n3}).}
    \label{fig:supp_heatmap_op}
\end{figure}

\begin{figure}[htbp]
    \centering
    \includegraphics[width=\linewidth]{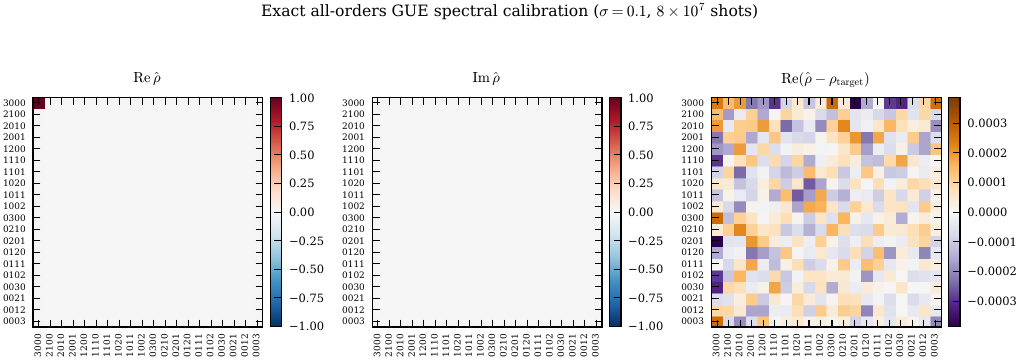}
    \caption{\textbf{Exact All-Orders GUE Spectral Calibration ($\sigma = 0.1$, $(n,M) = (3,4)$).} $\hat{\rho}^{(\mathrm{exact})}$ [Eq.~\eqref{eq:exact_gue_horner}] on the same shots: $\langle 3,0,0,0|\hat{\rho}^{(\mathrm{exact})}|3,0,0,0\rangle = 1.0002$, with residual deviations (maximum $4.8\times10^{-4}$, root-mean-square $1.5\times10^{-4}$) that are purely statistical, confirming removal of both Markovian and non-Markovian quasistatic-GUE bias to all orders in $\sigma$.}
    \label{fig:supp_heatmap_exact}
\end{figure}

In Sec.~\ref{sec:numerical_verification} of the main text, we benchmark the reconstruction estimators on an $M=4$ interferometer ($D_3 = 20$) initialized in the pure three-photon collision state $\ket{\psi_1} = \ket{3,0,0,0}$ under coherent $\mathrm{GUE}(4)$ perturbations of amplitude $\sigma = 0.1$. By Eq.~\eqref{eq:D3_on_3000}, the uncalibrated estimator $\hat{\rho}_{\mathrm{raw}}$ suffers, at leading order, an expected diagonal drop of $-3(M-1)\sigma^2 = -0.09$ on $\ket{3,0,0,0}\bra{3,0,0,0}$ (to $0.910$) while leaking $+3\sigma^2 = +0.03$ of spurious population exclusively into the three adjacent states $\ket{2,1,0,0}\bra{2,1,0,0}$, $\ket{2,0,1,0}\bra{2,0,1,0}$, and $\ket{2,0,0,1}\bra{2,0,0,1}$ inside the $\vec{\Delta} = \vec{0}$ block. Figures~\ref{fig:supp_heatmap_target}--\ref{fig:supp_heatmap_exact} show the ensemble-averaged reconstructions---real part, imaginary part, and deviation from the target---for all six benchmark conditions: (i) analytical target $\rho_{\mathrm{target}}$, (ii) noise-free baseline ($\sigma = 0$; $R = 4$ trajectories of $N = 10^6$ shots), (iii) uncalibrated raw estimator, (iv) Linear Geometric Correction $\hat{\rho}^{(\mathrm{geom})}$, (v) Quadratic Operator Correction $\hat{\rho}^{(\mathrm{op})}$, and (vi) Exact All-Orders GUE Spectral Calibration $\hat{\rho}^{(\mathrm{exact})}$, where (iii)--(vi) are computed from the same $R = 4$ trajectories of $N = 2 \times 10^7$ shots at $\sigma = 0.1$ ($8\times10^{7}$ shots in total). To all orders, the raw estimator converges to $\langle 3,0,0,0|\mathcal{E}_\sigma(\rho_1)|3,0,0,0\rangle = 0.9149$ with $0.0273$ leaked into each adjacent state (Sec.~\ref{subsec:collision_benchmark_n3}); the Monte Carlo averages are $0.9151$ and $0.0272$, respectively.

\end{document}